\documentclass[a4paper,11pt]{article}
\usepackage{jheppub}
\usepackage{iftex}
\ifPDFTeX
  \usepackage[utf8]{inputenc}
\fi
\usepackage[T1]{fontenc}
\usepackage[english]{babel}
\usepackage{amsmath,amssymb,mathtools,bm,braket}
\usepackage{microtype,array,booktabs,graphicx,float,placeins}
\usepackage{tikz}
\definecolor{UnifiedBraneWebBlue}{RGB}{50,85,210}
\usetikzlibrary{arrows.meta,positioning,calc}
\usepackage[nameinlink]{cleveref}
\graphicspath{{figures/}{../figures/}}
\hypersetup{colorlinks=true,linkcolor=blue,citecolor=red,urlcolor=blue,filecolor=cyan,
 hypertexnames=false,pdftitle={Reflected Multi-Entropy in AdS/BCFT}}
\numberwithin{equation}{section}
\newcommand{\pone}{p_1}
\newcommand{\ptwo}{p_2}
\newcommand{\tpone}{\widetilde p_1}
\newcommand{\tptwo}{\widetilde p_2}
\newcommand{\pprime}{p'}
\newcommand{\yQ}{y}
\newcommand{\yQone}{y_1}
\newcommand{\yQtwo}{y_2}

\newcommand{\cW}{\mathcal W}

\newcommand{\arccosh}{\operatorname{arccosh}}

\newcommand{\hpone}{\hat p_1}
\newcommand{\hptwo}{\hat p_2}
\hypersetup{pdfauthor={Debarshi Basu, Qiang Wen and Mingshuai Xu}}
\title{Reflected Multi-Entropy in AdS/BCFT}
\author[a]{Debarshi Basu}
\author[a]{, Qiang Wen}
\author[a]{and Mingshuai Xu}
\affiliation[a]{School of Physics and Shing-Tung Yau Center, Southeast University, Nanjing, China}
\emailAdd{debarshi.128@gmail.com, wenqiang@seu.edu.cn, xumingshuai@seu.edu.cn}
\abstract{
Reflected multi-entropy probes multipartite correlations in mixed states through canonical purification. Its holographic description involves a minimal brane web
inside the entanglement wedge. We study the tripartite reflected multi-entropy in holographic boundary conformal field theories (BCFTs) through the AdS$_3$/BCFT$_2$ correspondence. 
The bulk brane web can terminate on both the Ryu--Takayanagi (RT) surface and the end-of-the-world (EOW) brane. In the vacuum state, we classify five candidate web topologies
for adjacent subsystems and four for disjoint subsystems
with a connected entanglement wedge. We determine their lengths, analyze geometric admissibility and obtain the resulting phase structure. On the field-theory side, we evaluate the corresponding semiclassical replica channels using a perturbative monodromy method adapted to the ordered replica limits. The BCFT calculations reproduce the bulk results, including the boundary-entropy contributions. We then extend the analysis to the thermofield-double state of two BCFTs. Within the class of left--right symmetric webs,
we analyze nine candidate topologies and find agreement
with the corresponding BCFT channels. A connected double-Y web crossing the Einstein--Rosen bridge
can become dominant during the evolution.
In the connected-wedge regime studied here, the reflected
multi-entropy evolves through competing web configurations
before saturating, even though the RT surface remains
time independent.}
\begin{document}
\maketitle
\raggedbottom
\section{Introduction}\label{sec:introduction}

Quantum entanglement has become a central organizing principle of the holographic correspondence. The Ryu--Takayanagi formula and its covariant extension relate boundary entanglement entropy to the area of a bulk extremal surface \cite{Ryu:2006bv,Ryu:2006ef,Hubeny:2007xt}. This relation has been derived from the gravitational path integral \cite{Lewkowycz:2013nqa} and extended to incorporate bulk quantum corrections and quantum extremal surfaces \cite{Faulkner:2013ana,Engelhardt:2014gca}. These developments have provided insights into the reconstruction of bulk operators within the entanglement wedge \cite{Dong:2016eik} and the recovery of the Page curve of black-hole radiation through entanglement islands \cite{Penington:2019npb,Almheiri:2019psf,Almheiri:2019hni}.

Entanglement entropy characterizes bipartite entanglement in a pure state, but bipartite entropies do not fully capture the richer structure of multipartite entanglement \cite{Balasubramanian:2014hda,Nezami:2016zni}. Multi-entropy provides a way to probe this structure by extending the replica construction to multipartite pure states \cite{Gadde:2022cqi,Gadde:2023zzj}. It treats the parties symmetrically and reduces to entanglement entropy for two parties. Its proposed holographic dual is the area of a minimal brane web, divided by $4G_N$, that partitions the bulk into chambers homologous to the boundary regions \cite{Gadde:2022cqi,Gadde:2023zzj}. This prescription provides a geometric framework for studying multipartite entanglement beyond bipartite entropies.

Multi-entropy is defined for pure states, whereas a collection of subsystems generally has a mixed state after its complement is traced out. To extend the construction to multipartite mixed states, Yuan, Li and Zhou introduced reflected multi-entropy \cite{Yuan:2024yfg}. It is the multi-entropy among the grouped parties $A_aA_a^\star$ in the canonical purification of $\rho_{A_1\cdots A_q}$. Holographically, the canonical purification is represented by two copies of the entanglement wedge glued along the RT surface \cite{Dutta:2019gen}. The proposed reflected multi-entropy is then twice the area of a minimal brane web within a single copy of the wedge, divided by $4G_N$, and the web may terminate on the RT surface \cite{Yuan:2024yfg}. Calculations of replica twist correlators in two-dimensional CFTs have supported this prescription at zero and finite temperature \cite{Yuan:2024yfg}. Compared with the multi-entropy, the reflected multi-entropy involves two replica indices: $m$ for the canonical purification and $n$ for the multipartite contraction, which must be continued in a definite order. Its CFT evaluation involves higher-point twist correlators with nested fusion channels, whose semiclassical conformal blocks are not fixed by conformal symmetry. It is therefore important to test the holographic prescription in settings with richer bulk geometry and less symmetry.

Boundary conformal field theories (BCFTs) provide a natural arena for such a test. 
A conformal boundary condition preserves half of the conformal symmetry and is characterized by the boundary entropy $\log g_b$ \cite{Cardy:1984bb,Cardy:1991tv,McAvity:1995zd,Affleck:1991tk,Cardy:2004hm}. In the AdS/BCFT correspondence, the bulk dual of a holographic BCFT is an asymptotically AdS spacetime truncated by an end-of-the-world (EOW) brane that obeys a Neumann boundary condition \cite{Takayanagi:2011zk,Fujita:2011fp}. This construction builds on the earlier Karch--Randall setups \cite{Karch:2000ct,Karch:2000gx}, and the brane tension sets the holographic boundary entropy \cite{Takayanagi:2011zk,Azeyanagi:2007qj}. AdS/BCFT has become a standard laboratory for black-hole information. BCFT states with EOW branes model black-hole microstates and evaporating black holes \cite{Cooper:2018cmb,Rozali:2019day,Sully:2020pza}. In the braneworld, or doubly holographic, description, RT surfaces that end on the brane reproduce the island formula \cite{Almheiri:2019yqk,Chen:2020uac,Geng:2020qvw,Geng:2020fxl,Deng:2020ent,Suzuki:2022xwv,Geng:2024xpj}. 

Entanglement entropy and Page curves in these settings have been studied for communicating braneworld black holes \cite{Geng:2021iyq} and for BCFTs on black-hole backgrounds \cite{Geng:2021PhaseStructure,Geng:2022dua}. The reflected entropy and its holographic dual, the entanglement wedge cross-section (EWCS), have been studied extensively in BCFTs and in the associated black-hole and braneworld models \cite{Kusuki:2022bic,Li:2020ceg,Basu:2023jtf,Basu:2024xjq,Basu:2025sqk,Dey:2025dlj,Basu:2026emp}. In AdS/BCFT, the EWCS may end on the EOW brane, and the boundary entropy then contributes to the reflected entropy.

In our previous work \cite{Basu:2026yir}, we extended the minimal brane-web prescription for multi-entropy to AdS/BCFT, with the homology condition imposed relative to the EOW brane, and compared the resulting web lengths with BCFT replica correlators. Multi-entropy is defined for pure states. Reflected multi-entropy extends this analysis to the multipartite structure of mixed states. Its bulk dual is a web inside the entanglement wedge that can end on both the RT surface and the EOW brane, so the competing web configurations are shaped both by the entanglement wedge and by the boundary condition. This raises several questions. Can the reflected multi-entropy undergo phase transitions while the RT surface of the combined region, and hence its entanglement wedge, remains unchanged? How does the boundary entropy enter the different web configurations, and how does the brane tension affect their competition? Can a web that crosses the Einstein--Rosen bridge dominate in the eternal black hole dual to the thermofield-double (TFD) state of two BCFTs? Recent work has shown that multi-entropy-type quantities can probe the growth of the Einstein--Rosen bridge after the bipartite entropies saturate \cite{Basu:2026yir,Anegawa:2026yee,Anegawa:2026hjf}. Finally, how are these features encoded in the semiclassical channels of the BCFT replica correlators? Answering these questions tests the proposed holographic prescription in a setting with richer geometry and less symmetry, and identifies the information that the reflected multi-entropy captures beyond the entanglement entropy of the combined region.

In this paper, we study the tripartite reflected multi-entropy in AdS$_3$/BCFT$_2$, both in the vacuum state and in the TFD state of two BCFTs. On the gravity side, we construct the candidate brane webs, compute their lengths and determine their geometric admissibility. On the field-theory side, we express the replica partition functions as BCFT twist correlators, map them to chiral correlators with the doubling trick, and evaluate the semiclassical blocks of the nested OPE channels suggested by the web topologies. These blocks involve up to eight insertions and two replica indices, and they are not fixed by conformal symmetry. We compute them with a two-parameter perturbative monodromy method, which expands the accessory parameters in the conformal dimensions of the two types of twist operators. Expanding first in the dimension that vanishes as $n\to1$, at fixed dimension of the $m$-dependent twists, implements the ordered limits $n\to1$ followed by $m\to1$. The same framework handles all the channels considered here, from the doubled six- and eight-point correlators of the vacuum configurations to the eight-point correlators of the TFD state. For the connected double-Y channel in the TFD state, we express the block through a stationary potential.

Our main results are as follows.
\begin{itemize}
\item \emph{Vacuum phase structure.} For three adjacent subsystems and for three disjoint subsystems with a connected entanglement wedge, we find five and four candidate webs, respectively. Their competition produces phase transitions of the reflected multi-entropy while the RT surface of the combined region stays fixed. Each web segment that ends on the EOW brane contributes $2\log g_b$, so configurations with brane-anchored segments are suppressed as the brane tension increases, and the phase diagrams change accordingly.
\item \emph{BCFT channels and boundary entropy.} Each web corresponds to a semiclassical channel of the BCFT replica correlator. On the BCFT side, the boundary-entropy terms, $0$, $2$ or $4$ times $\log g_b$ in the vacuum, arise from the one-point coefficients of the fused twist operators. Every channel reproduces the corresponding bulk web length, including these terms.
\item \emph{Time dependence in the TFD state.} Assuming left--right symmetric saddles, we analyze nine candidate webs for reflection-symmetric subsystems on the two boundaries. Although the RT surface is time independent in the connected-wedge regime, the reflected multi-entropy evolves through changes in the dominant web before saturating at a value that contains $4\log g_b$. For the subsystems we consider, a connected double-Y web whose internal edge crosses the Einstein--Rosen bridge dominates at intermediate times once the brane tension exceeds a threshold. The corresponding BCFT channels agree with the bulk results, analytically for the factorized and nested channels and numerically for the double-Y phase.
\item \emph{Counting of web topologies.} We count the candidate web topologies in closed form. For adjacent and disjoint parties, the counts follow from Catalan and quartic Fuss--Catalan generating functions, respectively, and they reproduce the five adjacent and four disjoint vacuum candidates. For the TFD configuration, exhaustive enumeration gives $49$ irreducible topologies, of which nine are left--right symmetric.
\end{itemize}

The rest of the paper is organized as follows. Section~\ref{sec:review} reviews the relevant definitions and the AdS/BCFT setup. Section~\ref{sec:zero} presents the bulk calculations in the vacuum state. Section~\ref{sec:monodromy} develops the perturbative monodromy framework, which is applied to the vacuum BCFT channels in Sec.~\ref{sec:bcft}. Section~\ref{Sec TFD RME} extends the analysis to the TFD state, and Sec.~\ref{sec:discussion} discusses the results and open questions. Appendix~\ref{app:geodesics} collects the geodesic lengths, Appendix~\ref{appendix mono remaining} the monodromy calculations for the remaining channels, and Appendix~\ref{app:counting} the counting of web topologies.

\section{Review}\label{sec:review}

\subsection{Multi-entropy}\label{sec:review-multi}

\subsubsection{Definition}\label{multi-entropy definition}
\begin{figure}[H]
 \centering
 \begin{minipage}[c]{0.30\linewidth}
  \centering
  \includegraphics[width=\linewidth]{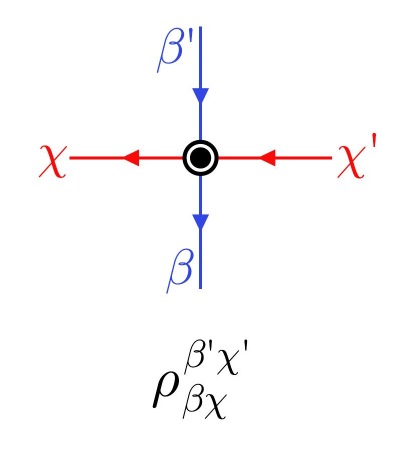}
 \end{minipage}
 \begin{minipage}[c]{0.41\linewidth}
  \centering
  \includegraphics[width=\linewidth]{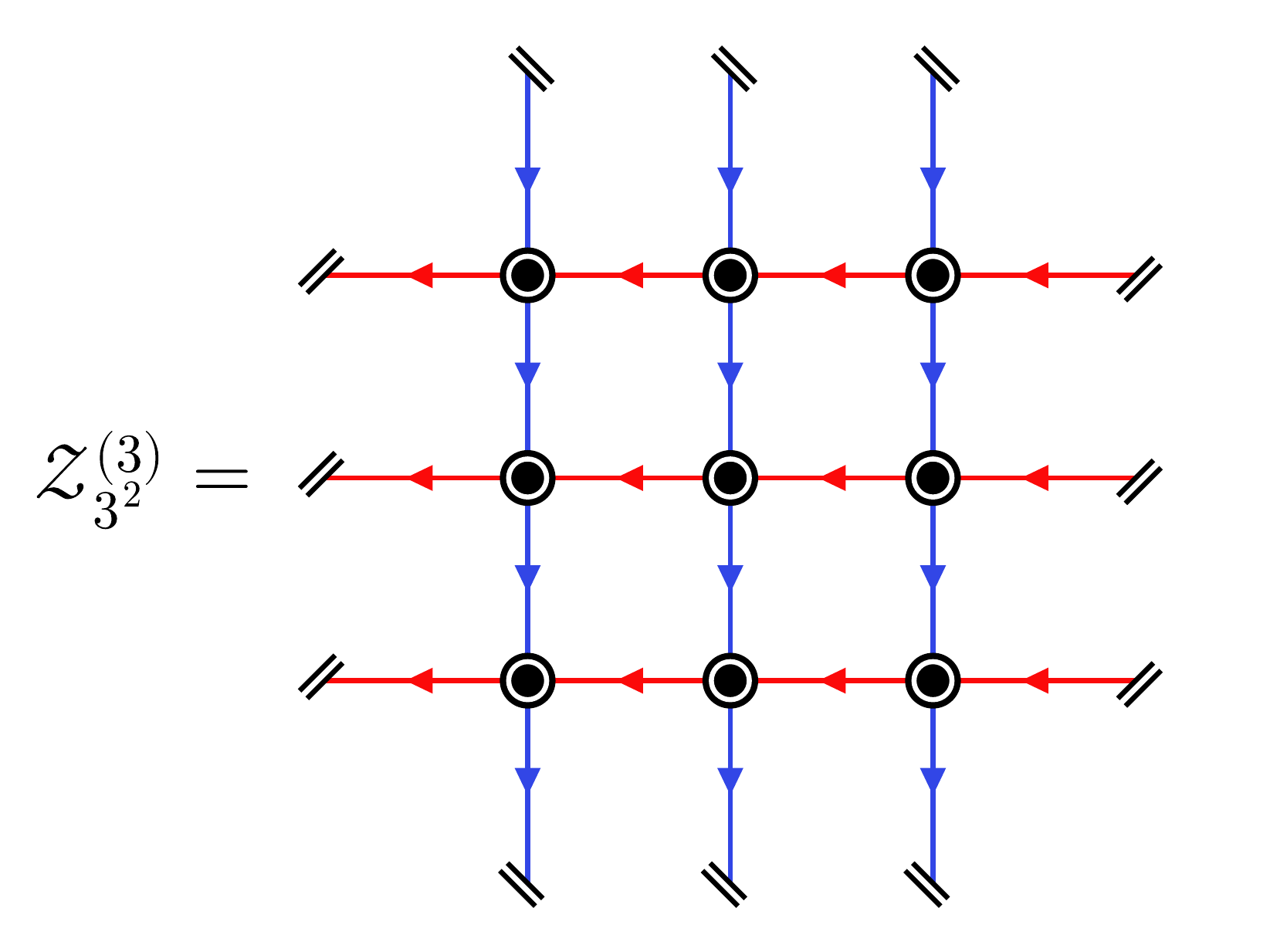}
 \end{minipage}
 \caption{Graphical notation for the tripartite replica invariant for $q=3$ and $n=3$. The left panel represents $\rho_{A_2A_3}$, with blue legs carrying the $A_2$ indices $(\beta,\beta')$ and red legs carrying the $A_3$ indices $(\chi,\chi')$. The right panel assembles nine copies of this tensor into a periodic $3\times3$ lattice. Cyclically contracting the two index families along independent lattice directions produces $Z_{3^2}^{(3)}$, with the colors tracking the corresponding subsystem contractions. The figure is adapted from Ref.~\cite{Yuan:2025dgx}.}
 \label{fig:review-replica-grid}
\end{figure}

Multi-entropy characterizes multipartite entanglement in a $q$-partite pure state and is defined by generalizing the bipartite replica trick \cite{Holzhey:1994we,Calabrese:2004eu} to $q$ parties \cite{Gadde:2022cqi,Gadde:2023zzj}; see also Refs.~\cite{Penington:2022dhr,Gadde:2024taa} for closely related replica constructions. To be specific, consider a $q$-partite pure state,
\begin{equation}
	\ket{\Psi} = \sum_{\alpha_1}^{d_1} \cdots \sum_{\alpha_q}^{d_q} \psi_{\alpha_1 \cdots \alpha_q} |\alpha_1\rangle \otimes \cdots \otimes |\alpha_q\rangle \in \otimes_{a=1}^{q} \mathcal{H}_a,
\end{equation}
where $\{\ket{\alpha_a}\}$ is a basis of the Hilbert space $\mathcal H_a$ associated with $A_a$. Tracing out $A_1$ gives a density matrix on the remaining parties,
\begin{equation}\label{eq:multi-rho}
 \rho=\rho_{A_2\cdots A_q}=\operatorname{Tr}_{A_1}\ket{\Psi}\bra{\Psi},
 \qquad
 \rho_{\alpha_2\cdots \alpha_q}^{\beta_2\cdots \beta_q}
 =\psi_{\alpha_1 \alpha_2\cdots \alpha_q}
 \bar\psi^{\alpha_1 \beta_2\cdots \beta_q}.
\end{equation}
As in the bipartite replica trick, we take $n^{q-1}$ copies of $\rho$ and label each copy by a $(q-1)$-dimensional vector
\begin{equation}
  \bm{i}=(i_2,\ldots,i_q)\in\mathbb Z_n^{q-1}.
\end{equation}
The replica invariant, i.e. the partition function, is defined by contracting the replicas as follows:
\begin{equation}\label{eq:multi-contraction}
	\begin{aligned}
		Z_{n^{q-1}}^{(q)} =\prod_{\bm{i}\in \mathbb Z_{n}^{q-1}}\rho_{\alpha_2^{\left(\bm{i}\right)}\cdots \alpha_q^{\left(\bm{i}\right)}}^{\alpha_2^{\left(\sigma_{2}\cdot \bm{i}\right)}\cdots \alpha_q^{\left(\sigma_q\cdot \bm{i}\right)}}
		=&\prod_{\bm{i}\in \mathbb Z_{n}^{q-1}}\left(\psi_{\alpha_1^{(\bm{i})} \alpha_2^{(\bm{i})}\cdots \alpha_q^{(\bm{i})}} \bar{\psi}^{\alpha_1^{(\bm{i})} \alpha_2^{(\sigma_{2}\cdot \bm{i})}\cdots \alpha_q^{(\sigma_{q}\cdot \bm{i})}}\right),
	\end{aligned}
\end{equation}
where $\sigma_a$ is a shift along the replica direction associated with $A_a$, i.e.
\begin{equation}\label{eq:multi-replica-shift}
 \sigma_a\cdot(i_2,\ldots,i_a,\ldots,i_q)
 =(i_2,\ldots,i_a+1,\ldots,i_q),
  \quad a=2,\ldots,q,
\end{equation}
with replica indices understood modulo $n$. Figure~\ref{fig:review-replica-grid} illustrates the replica construction of $Z_{n^{q-1}}^{\left(q\right)}$ for $q=3$ and $n=3$.

The Rényi multi-entropy is defined as follows, and the multi-entropy is obtained by analytically continuing to $n=1$:
\begin{equation}\label{definition multi-entropy}
S_n^{(q)}(A_1:\cdots:A_q)
=\frac{1}{(1-n)}\frac{1}{n^{q-2}}
\log\left[Z_{n^{q-1}}^{(q)}/\left(Z_1^{(q)}\right)^{n^{q-1}}
\right],
\quad
S^{(q)}=\lim_{n\to1}S_n^{(q)}.
\end{equation}
The R\'enyi multi-entropy $S_n^{(q)}$ is symmetric under permutations of the parties and reduces to the standard R\'enyi entropy for $q=2$.

The multi-entropy can be computed in a two-dimensional CFT. To be specific, the replicated partition function \eqref{eq:multi-contraction} can be represented as a correlation function of twist operators \cite{Calabrese:2004eu,Lunin:2000yv,Cardy:2007mb} inserted at the interfaces $x_i$ between the subsystems \cite{Gadde:2022cqi,Gadde:2023zzj,Harper:2024ker}:
\begin{equation}\label{part function replica}
	Z_{n^{q-1}}^{\left(q\right)}=\left\langle\sigma_{g_1}\left(x_1\right)\cdots \sigma_{g_{N}}\left(x_{N}\right)\right\rangle_{\text{CFT}^{\otimes n^{q-1}}},\qquad \prod_i g_i =\mathrm{id}.
\end{equation}
The conformal dimension of the twist operators reads \cite{Gadde:2022cqi,Harper:2024ker}:
\begin{equation}\label{eq:multi-twist-dim}
\Delta_n^{(q)}=\frac{c}{12}n^{q-2}\left(n-\frac1n\right).
\end{equation}

\subsubsection{Holographic prescription}

In AdS/CFT correspondence, the holographic dual of multi-entropy is the minimal brane-web \cite{Gadde:2022cqi,Gadde:2023zzj}, i.e.
\begin{equation}\label{eq:ordinary-web}
	S^{(q)}=\min_{\cW}\frac{\text{Area}\left(\mathcal{W}\right)}{4G_N},
\end{equation}
where the brane-web should satisfy the homology condition:

\textit{The brane web $\mathcal W$ should divide the bulk Cauchy
slice $\mathcal M$ into chambers $\mathcal C_a$, each
homologous to the corresponding boundary region $A_a$.}

\begin{figure}[H]
 \centering
 \includegraphics[width=0.4\linewidth]{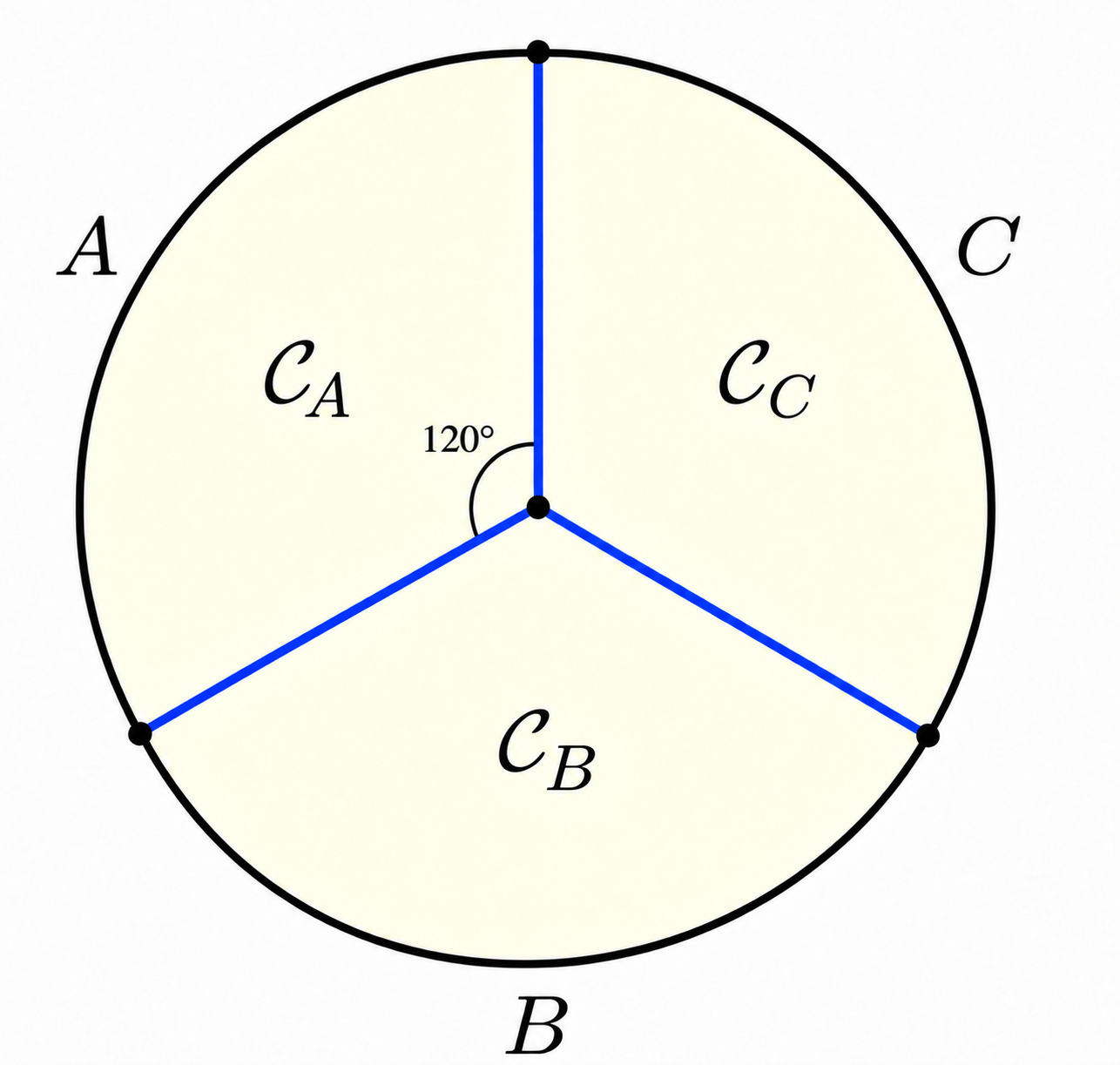}
 \caption{The tripartite minimal brane web on a constant-time slice of global AdS$_3$. The blue geodesic segments of the minimal brane web meet at a trivalent junction with angles of $2\pi/3$.}
 \label{fig:review-brane-web}
\end{figure}

The tripartite minimal brane-web in global AdS$_3$ is shown in Fig.~\ref{fig:review-brane-web}; see Refs.~\cite{Harper:2024ker,Anegawa:2025prn} for the geometry of such trivalent geodesic networks.

\subsection{Reflected multi-entropy}\label{sec:review-reflected}

\subsubsection{Definition}

Reflected entropy characterizes the bipartite correlation between $A$ and $B$ in a mixed state $\rho_{AB}$ through the entanglement entropy between $AA^\star$ and $BB^\star$ in its canonical purification \cite{Dutta:2019gen}. Its multipartite generalization, reflected multi-entropy, characterizes correlations among the subsystems $A_1,\ldots,A_q$ in a mixed state
$\rho_{A_1\cdots A_q}$ by evaluating the multi-entropy of its canonical purification \cite{Yuan:2024yfg}. To be specific, consider the spectral decomposition of $\rho_{A_1\cdots A_q}$,
\begin{equation}
  \rho_{A_1\cdots A_q}
  = \sum_{\alpha} p_{\alpha}
    \ket{\phi_{\alpha}}
   \bra{\phi_{\alpha}},
\end{equation}
where $\{\ket{\phi_{\alpha}}\}$ is a basis of the Hilbert space $\otimes_{a=1}^{q} \mathcal{H}_a$. The canonical purification of $\rho_{A_1\cdots A_q}$ is
\begin{equation}\label{can-pur-1}
  \ket{\sqrt{\rho_{A_1\cdots A_q}}}=\sum_{\alpha}\sqrt{p_\alpha} \ket{\phi_{\alpha}}\otimes \ket{\phi_{\alpha}^\star}\in \otimes_{a=1}^{q}\left(\mathcal{H}_a \otimes \mathcal{H}_a^\star \right) ,
\end{equation}
where $A_a^\star$ is
the auxiliary CPT conjugate of the subsystem $A_a$ with the Hilbert space $\mathcal{H}_a^\star$.  Tracing over these auxiliary subsystems
recovers the original density matrix:
\begin{equation}
  \rho_{A_1\cdots A_q}
  = \operatorname{Tr}_{A_1^\star\cdots A_q^\star}
    \left(
      \ket{\sqrt{\rho_{A_1\cdots A_q}}}
      \bra{\sqrt{\rho_{A_1\cdots A_q}}}
    \right).
\end{equation}
Grouping each subsystem $A_a$ with its auxiliary subsystem $A_a^\star$, we define the reflected multi-entropy as
\begin{equation}\label{eq:canonical-definition}
  S_R^{(q)}(A_1:\cdots:A_q)
  =
  S^{(q)}(A_1A_1^\star:\cdots:A_qA_q^\star)
  _{\ket{\sqrt{\rho_{A_1\cdots A_q}}}}.
\end{equation}
For $q=2$, this definition reproduces the standard reflected entropy. For a pure state, it reduces to twice the ordinary multi-entropy, i.e.
$S_R^{(q)}=2S^{(q)}$.

\subsubsection{Replica construction}\label{Sec.Ref replica con}

The replica construction of reflected multi-entropy combines the replica implementation of canonical purification used in reflected entropy with the multipartite replica contractions of multi-entropy.
Following the replica implementation of canonical purification \cite{Dutta:2019gen}, we construct $\rho_{A_1\cdots A_q}^{m}$ by sequentially gluing $m\in 2\mathbb{Z}^+$ copies of the density matrix:
\begin{equation}\label{rhoAqm}
  \rho_{A_1\cdots A_q}^m=\sum_{\alpha}p_{\alpha}^m
    \ket{\phi_{\alpha}}
   \bra{\phi_{\alpha}}.
\end{equation}
Accordingly, the unnormalized canonical
purification of $\rho_{A_1\cdots A_q}^m$ is given by
\begin{equation}\label{can pur m}
  \ket{\rho_{A_1\cdots A_q}^{m/2}}=\sum_{\alpha}p_\alpha^{m/2} \ket{\phi_{\alpha}}\otimes \ket{\phi_{\alpha}^\star}.
\end{equation}
\begin{figure}[htbp]
 \centering
 \includegraphics[width=.96\linewidth]{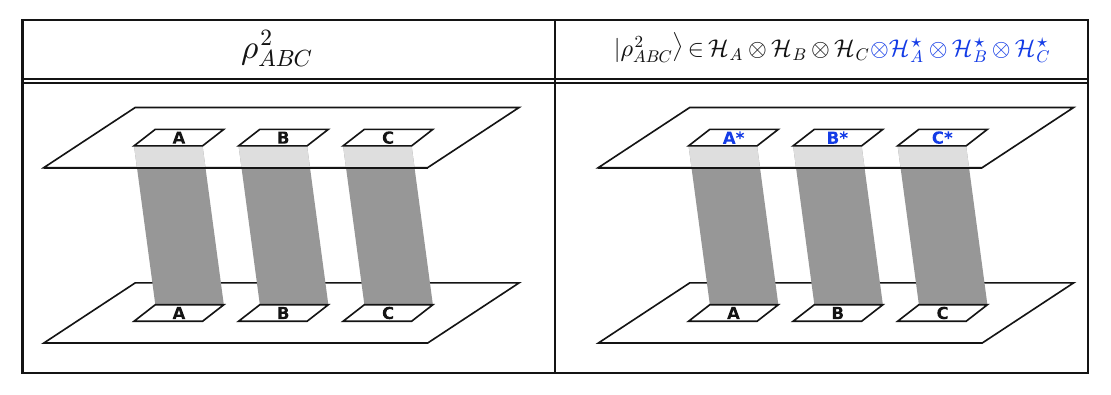}
 \caption{ Replica manifolds of $\rho_{ABC}^{2}$ and $\ket{\rho_{ABC}^{2}}$. The figure is adapted from Ref.~\cite{Jeong:2019xdr}.}
 \label{fig:reflected-purification}
\end{figure}
Replacing $m$ by $m/2$ in Eq.~\eqref{rhoAqm} and vectorizing the resulting operator gives the purification \eqref{can pur m}. Under this map, each bra $\bra{\phi_\alpha}$ is replaced by the conjugate ket $\ket{\phi_\alpha^\star}$. Figure~\ref{fig:reflected-purification} illustrates this construction for $q=3$ and $m=4$.

\begin{figure}[htbp]
 \centering
 \includegraphics[width=.86\linewidth]{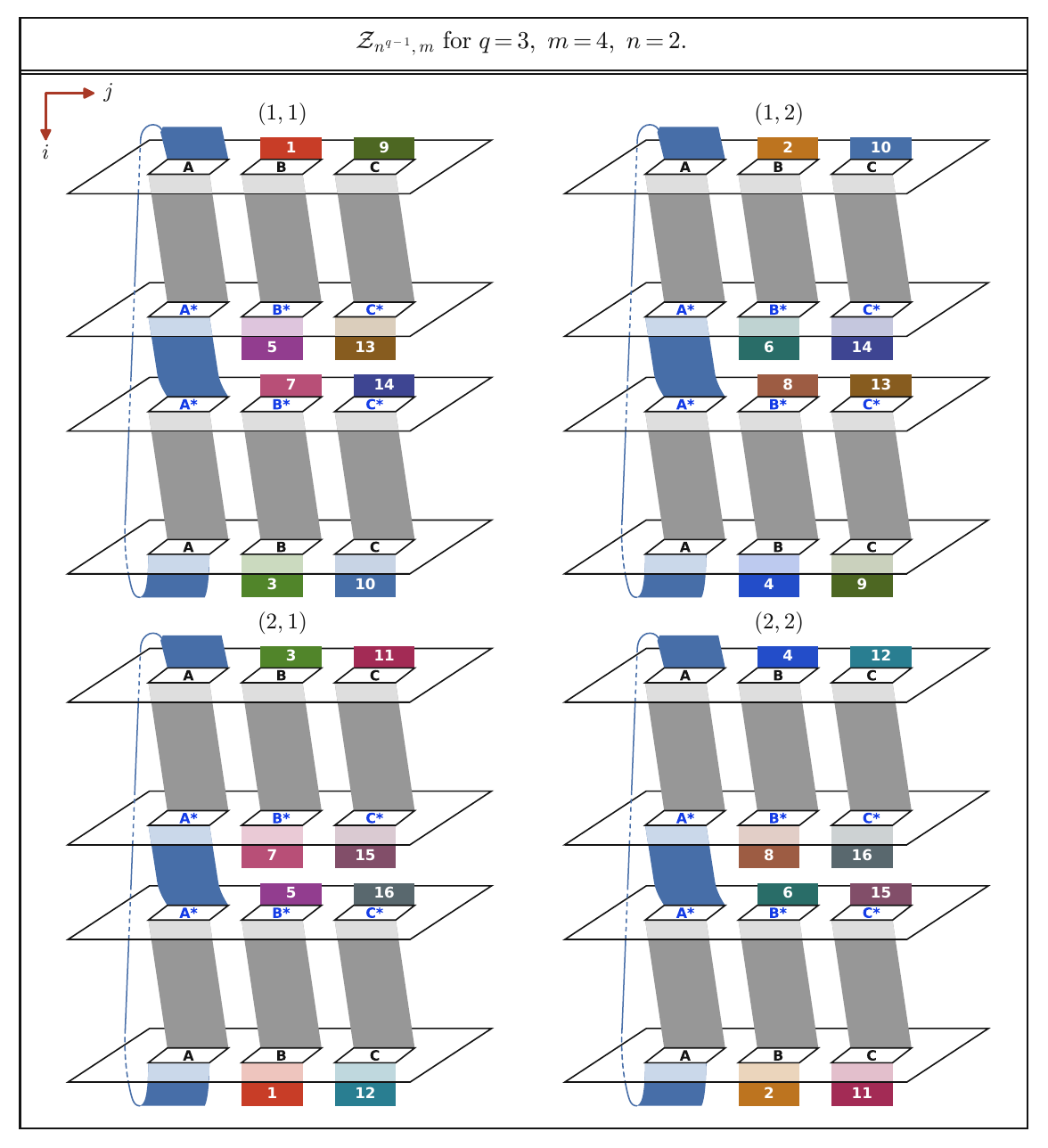}
 \caption{Replica manifold of $Z_{2^2,4}^{(3)}$. Colored panels carrying the same numerical label are glued together.
}
 \label{fig:reflected-replica}
\end{figure}

Following the replica construction reviewed in Sec.~\ref{multi-entropy definition}, we first trace out $A_1A_1^\star$ to obtain the density matrix on the remaining grouped subsystems:
\begin{equation}
 \rho_{A_2A_2^\star\cdots A_q A_q^\star}^{\left(m\right)}
 =\operatorname{Tr}_{A_1 A_1^*}
 \left(\ket{\rho_{A_1\cdots A_q}^{m/2}}\bra{\rho_{A_1\cdots A_q}^{m/2}}\right).
\end{equation}
\begin{figure}[htbp]
  \centering
  \includegraphics[width=.90\linewidth]{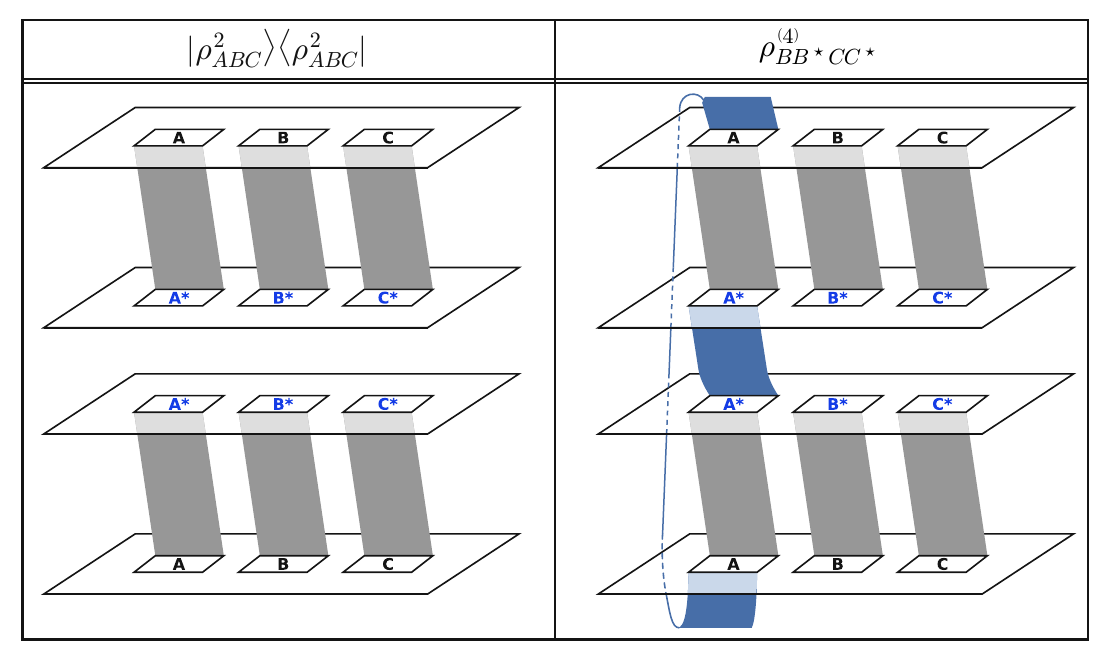}
  \caption{Replica manifolds of
  $\ket{\rho_{ABC}^{2}}\bra{\rho_{ABC}^{2}}$
and $\rho_{BB^\star CC^\star}^{\left(4\right)}$.
Note that the positions of the starred subsystems in the bra $\bra{\rho_{ABC}^{2}}$ are reversed relative to those in the ket $\ket{\rho_{ABC}^{2}}$ shown in Fig.~\ref{fig:reflected-purification}.}
 \label{fig:reflected-reduction}
\end{figure}
Figure~\ref{fig:reflected-reduction} illustrates the replica construction of $\rho_{A_2A_2^\star\cdots A_q A_q^\star}^{\left(m\right)}$ for $q=3$ and $m=4$. We then take $n^{q-1}$ copies of $\rho_{A_2A_2^\star\cdots A_qA_q^\star}^{(m)}$ and contract their indices along the replica directions associated with the grouped subsystems $A_aA_a^\star$. This gives the replicated partition function $Z_{n^{q-1},m}^{(q)}$, involving $mn^{q-1}$ copies of the original density matrix. Figure~\ref{fig:reflected-replica} illustrates the construction for $q=3, m=4$, and $n=2$. Using Eq.~\eqref{definition multi-entropy}, the Rényi multi-entropy among the grouped subsystems $A_1A_1^\star,\ldots,A_qA_q^\star$ in the canonical purification given by Eq.~\eqref{can pur m} is
\begin{equation}
	S_n^{\left(q\right)}\left(A_1A_1^\star:\cdots\mathrel{:}A_qA_q^\star\right)_{\ket{\rho_{A_1\cdots A_q}^{m/2}}}=\frac{1}{1-n}\frac{1}{n^{q-2}}\log\left[Z_{n^{q-1},m}^{\left(q\right)}/\left(Z_{1,m}^{\left(q\right)}\right)^{n^{q-1}}\right],
\end{equation}
The reflected multi-entropy is then obtained by analytically
continuing the replica indices in the order $n\to1$ at fixed $m$,
followed by $m\to1$:
\begin{equation}\label{eq:normalized-ratio}
  S_R^{\left(q\right)}=\lim_{m\rightarrow 1}\lim_{n\rightarrow 1} S_n^{\left(q\right)}\left(A_1A_1^\star:\cdots\mathrel{:}A_qA_q^\star\right)_{\ket{\rho_{A_1\cdots A_q}^{m/2}}}.
\end{equation}

In a two-dimensional CFT, consider $q$ non-adjacent intervals $A_1,\ldots,A_q$. The replicated partition function $Z_{n^{q-1},m}^{(q)}$ can be represented as a correlation function of twist operators inserted at their endpoints \cite{Yuan:2024yfg}:
\begin{equation}\label{reflected part function replica}
	Z_{n^{q-1},m}^{\left(q\right)}=\left\langle\sigma_{g_{A_1}}\left(z_1\right)\sigma_{g_{A_1}^{-1}}\left(z_2\right)\cdots \sigma_{g_{A_q}}\left(z_{2q-1}\right)\sigma_{g_{A_q}^{-1}}\left(z_{2q}\right)\right\rangle_{\text{CFT}^{\otimes m\, n^{q-1}}},
\end{equation}
where $z_{2a-1}$ and $z_{2a}$ are the endpoints of $A_a$. The conformal dimension of the twist operators reads \cite{Yuan:2024yfg,Dutta:2019gen}:
\begin{equation}\label{re-multi-twist-dim}
\Delta_{n,m}^{(q)}=\frac{c}{12}\left(m-\frac{1}{m}\right)n^{q-1}.
\end{equation}
When the two intervals $A_a$ and $A_{a+1}$ become
adjacent, the twist operators at $z_{2a}$ and $z_{2a+1}$
fuse into the relative twist
$\sigma_{g_{A_a}^{-1}g_{A_{a+1}}}$ at their shared endpoint,
whose conformal dimension is
\begin{equation}\label{re-multi-twist-adj-dim}
 \Delta_a^{(q)}
 =\frac{c}{6}n^{q-2}\left(n-\frac{1}{n}\right).
\end{equation}

\subsubsection{Holographic prescription}

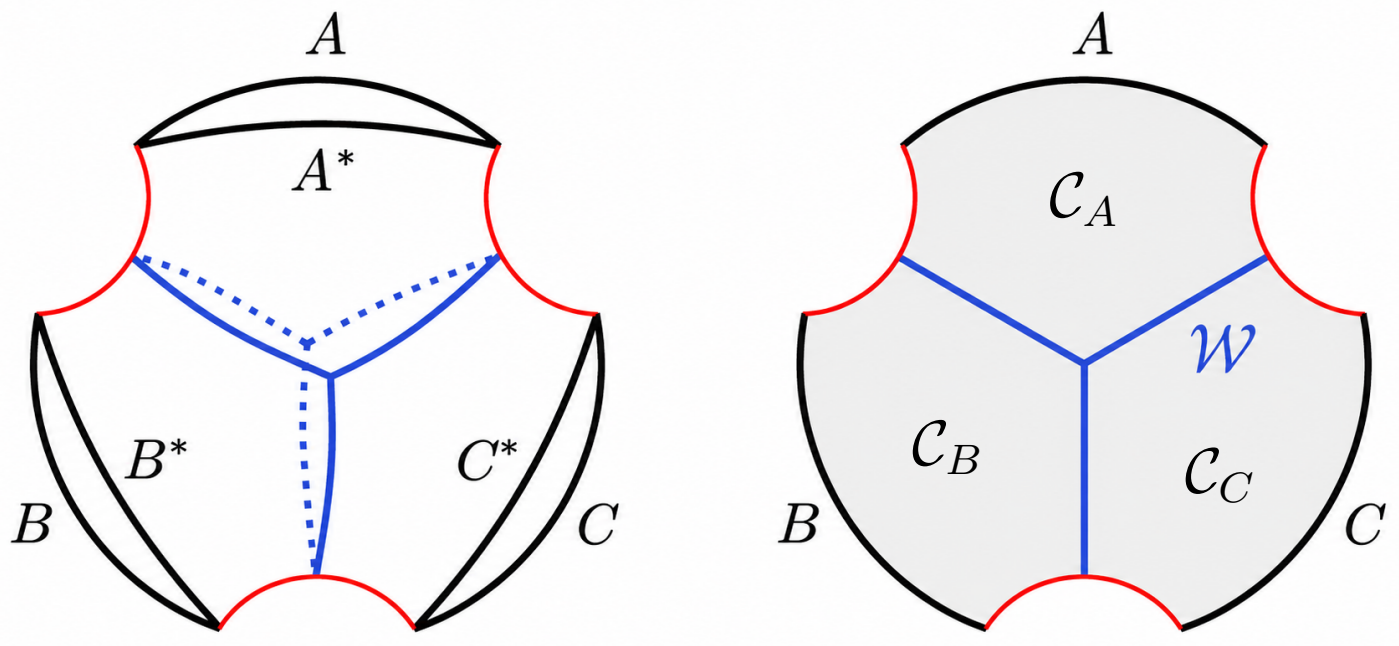
\begin{figure}[htbp]
 \centering
 \begin{tikzpicture}
  \node[anchor=south west,inner sep=0] (geometry) at (0,0)
   {\includegraphics[width=.7\linewidth]{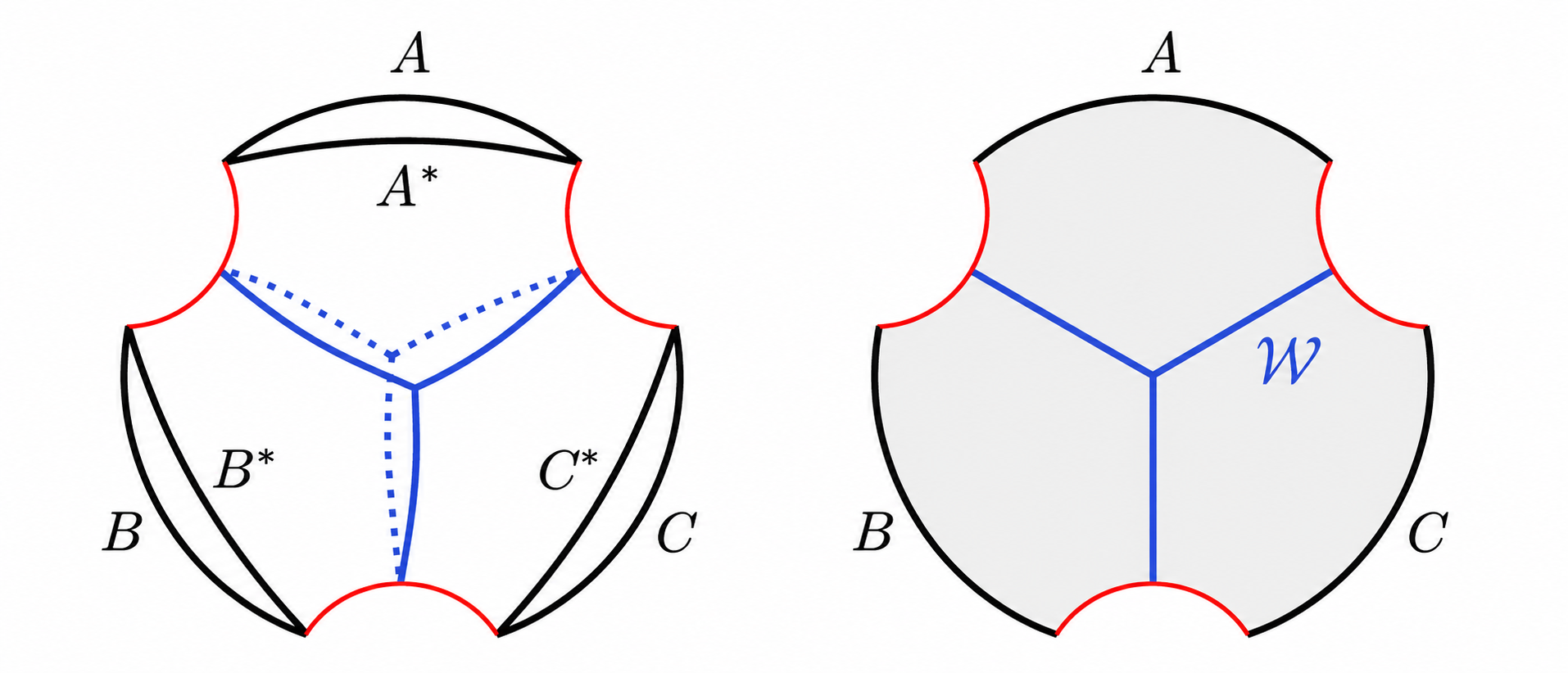}};
  \begin{scope}[x={(geometry.south east)},y={(geometry.north west)}]
   \node[font=\large] at (.735,.68) {$\mathcal C_A$};
   \node[font=\large] at (.650,.32) {$\mathcal C_B$};
   \node[font=\large] at (.820,.28) {$\mathcal C_C$};
  \end{scope}
 \end{tikzpicture}
 \caption{Left panel: the doubled bulk geometry associated with the canonical purification in Eq.~\eqref{can-pur-1}. The red curves represent the RT surfaces along which the two copies are glued. The solid and dashed blue curves represent the minimal web in the two copies, which is dual to $S^{(3)}\left(AA^\star:BB^\star:CC^\star\right)$. Right panel:
 the minimal brane web $\mathcal W$ in a single-copy geometry. It divides the entanglement wedge into chambers $\mathcal C_A, \mathcal C_B$ and $\mathcal C_C$ , which are homologous to the boundary regions $A,B$ and $C$, respectively. Its area determines the reflected multi-entropy $S_R^{(3)}(A:B:C)$ through Eq.~\eqref{eq:holographic_reflected_multi_entropy}.}
 \label{fig:double_geometry}
\end{figure}

The holographic dual of reflected multi-entropy can be constructed by combining the holographic prescription for multi-entropy with the bulk realization of canonical purification \cite{Yuan:2024yfg}. In the holographic setting, the canonical purification \eqref{can-pur-1} is geometrically realized by taking two copies of the entanglement wedge \cite{Dong:2016eik,Czech:2012bh,Wall:2012uf,Headrick:2014cta} of $A_1\cdots A_q$ and gluing them together along the corresponding RT surfaces \cite{Yuan:2024yfg,Dutta:2019gen}. Figure~\ref{fig:double_geometry} illustrates the doubled bulk geometry for $q=3$.

According to the definition \eqref{eq:canonical-definition}, the reflected multi-entropy is determined by the minimal brane web in the doubled geometry. Therefore, in the single-copy description, it is given by twice the area of the minimal brane web divided by $4G_N$, i.e.
\begin{equation}
	\label{eq:holographic_reflected_multi_entropy}
S_R^{(q)}(A_1:A_2:\cdots:A_q)
=
\frac{2}{4G_N}
\min_{\mathcal{W}}
\operatorname{Area}(\mathcal{W}).
\end{equation}
The factor of $2$ accounts for the two copies of the entanglement wedge. The minimization is taken over brane webs $\mathcal W$ satisfying the following homology conditions:
\begin{enumerate}
    \item The web $\mathcal W$ is anchored at interfaces between
adjacent boundary regions and may end on the RT surface
of $A_1\cdots A_q$.
    \item The web $\mathcal{W}$ divides the entanglement wedge into chambers $\mathcal C_a$, each homologous to the corresponding boundary region $A_a$.
\end{enumerate}
For $q=2$, the minimal brane web corresponding to the reflected multi-entropy reduces to the entanglement wedge cross section (EWCS) \cite{Dutta:2019gen,Takayanagi:2017knl,Nguyen:2017yqw}. The  minimal brane web dual to the tripartite reflected multi-entropy $S^{\left(3\right)}_R\left(A:B:C\right)$ in global AdS$_3$ is shown in the right panel of Fig.~\ref{fig:double_geometry}.

\subsection{AdS/BCFT}\label{sec:review-bcft}

A boundary conformal field theory (BCFT) is a conformal field theory with a boundary \cite{Cardy:1984bb,Cardy:2004hm,Cardy:1989ir}. In the AdS$_3$/BCFT$_2$ setup considered here, the bulk geometry
is truncated by an end-of-the-world (EOW) brane $Q$, on which
a Neumann boundary condition is imposed
\cite{Takayanagi:2011zk,Fujita:2011fp}; see Refs.~\cite{Karch:2000ct,Karch:2000gx} for the earlier Karch--Randall constructions and Refs.~\cite{Nozaki:2012qd,Erdmenger:2014xya,Miyaji:2014mca,Erdmenger:2015spo,Kusuki:2022wns,Kanda:2023zse} for further developments. The bulk action is
\begin{equation}\label{eq:ads-bcft-action}
 I=\frac{1}{16\pi G_N}\int_N\!\sqrt{-g}\,(R-2\Lambda)
 +\frac{1}{8\pi G_N}\int_Q\!\sqrt{-h}\,(K-T),
\end{equation}
where $h_{ab}$ is the induced metric on $Q$, $K_{ab}$ is its extrinsic curvature, and $T$ is the brane tension. The Neumann boundary condition on $Q$ gives \cite{Takayanagi:2011zk,Fujita:2011fp}
\begin{equation} \label{eq:neumann-bcft-review}
 K_{ab}-(K-T)h_{ab}=0.
\end{equation}

\subsubsection{Vacuum state}

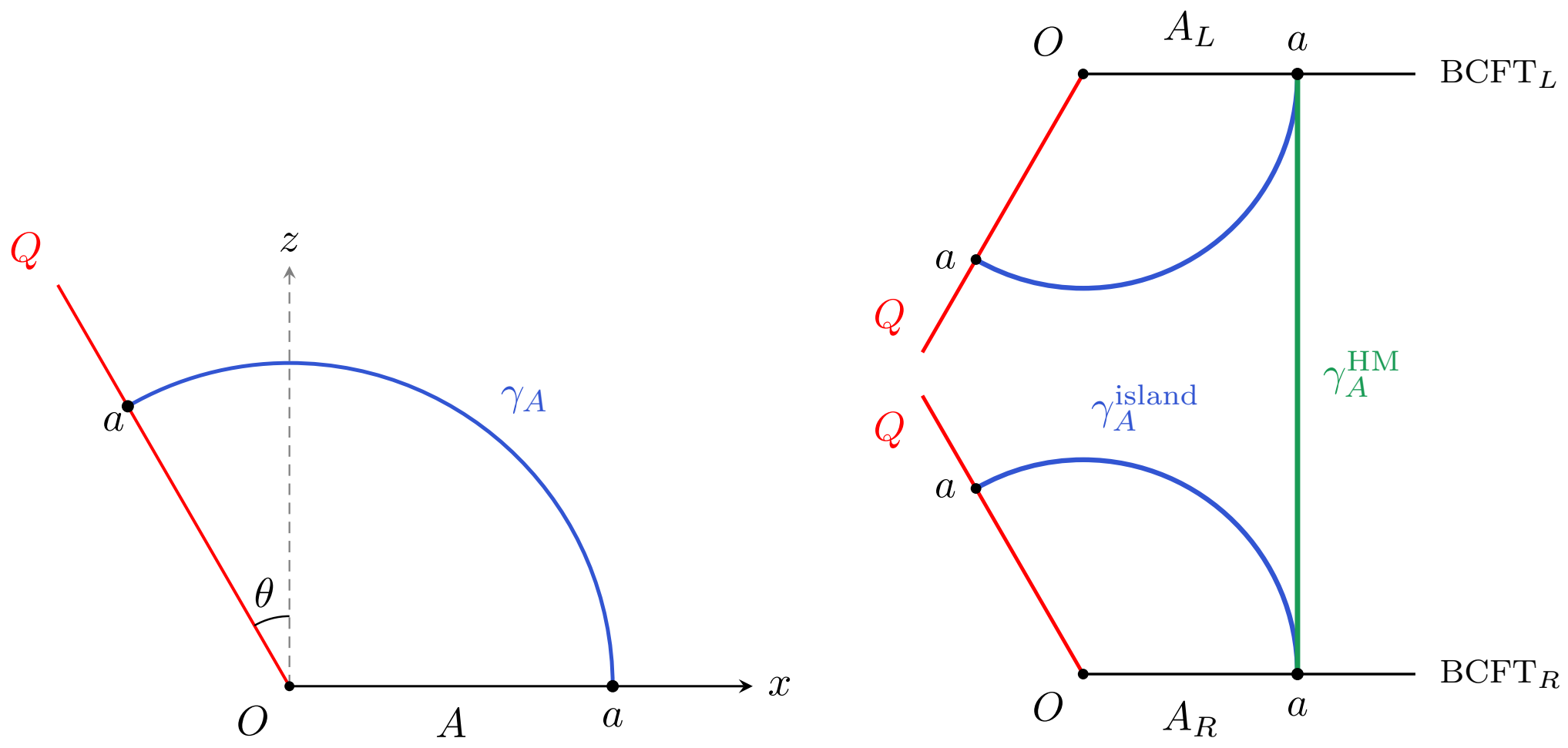
\begin{figure}[ht]
	\centering
	\def\FigThreeOneTheta{30}
	\def\FigThreeOneA{3}
	\begin{minipage}[t]{0.46\linewidth}
		\raggedleft
		\resizebox{\linewidth}{!}{%
\begin{tikzpicture}[x=0.99cm,y=0.99cm,>=stealth]
			\pgfmathsetmacro{\FigThreeOneBraneAngle}{90+\FigThreeOneTheta}
			\draw[->,line width=0.6pt] (0,0) -- ({\FigThreeOneA+1.3},0)
			node[right] {$x$};
			\draw[->,densely dashed,gray,line width=0.45pt]
			(0,0) -- (0,{\FigThreeOneA+0.9})
			node[above,text=black] {$z$};
			\draw[red,line width=0.8pt]
			(0,0) -- (\FigThreeOneBraneAngle:{\FigThreeOneA+1.3})
			node[above left,red] {$Q$};
			\draw[line width=0.5pt] (90:0.65) arc[start angle=90,
			end angle=\FigThreeOneBraneAngle,radius=0.65];
			\node at ({90+0.5*\FigThreeOneTheta}:0.9) {$\theta$};
			\draw[UnifiedBraneWebBlue,line width=1pt] (\FigThreeOneA,0)
			arc[start angle=0,end angle=\FigThreeOneBraneAngle,
			radius=\FigThreeOneA]
			node[pos=0.44,above right] {$\gamma_A$};
			\fill (0,0) circle[radius=1.3pt]
			node[below left=2pt] {$O$};
			\fill (\FigThreeOneA,0) circle[radius=1.6pt]
			node[below=2pt] {$a$};
			\node[below=2pt] at ({0.5*\FigThreeOneA},0) {$A$};
			\fill (\FigThreeOneBraneAngle:\FigThreeOneA)
			circle[radius=1.6pt]
			node[left=2pt,xshift=5pt,yshift=-4pt] {$a$};
		\end{tikzpicture}%
		}
	\end{minipage}%
	\hspace{0.03\linewidth}%
	\begin{minipage}[t]{0.46\linewidth}
		\raggedright
		\begingroup
		\definecolor{TwoSidedRTGreen}{RGB}{25,155,85}
		\begin{tikzpicture}[x=0.92cm,y=0.92cm,>=stealth,
			every node/.style={font=\small}]
			\def\TwoSidedRTTheta{30}
			\def\TwoSidedRTA{2}
			\def\TwoSidedRTComplement{1.10}
			\def\TwoSidedRTHalfGap{2.8}
			\def\TwoSidedRTBraneLength{3.0}
			\pgfmathsetmacro{\TwoSidedRTBraneAngle}{90+\TwoSidedRTTheta}
			\pgfmathsetmacro{\TwoSidedRTUpperBraneAngle}{270-\TwoSidedRTTheta}

			\coordinate (UpperO) at (0,\TwoSidedRTHalfGap);
			\coordinate (LowerO) at (0,-\TwoSidedRTHalfGap);
			\coordinate (UpperA) at (\TwoSidedRTA,\TwoSidedRTHalfGap);
			\coordinate (LowerA) at (\TwoSidedRTA,-\TwoSidedRTHalfGap);

			\draw[line width=0.65pt] (UpperO) --
			({\TwoSidedRTA+\TwoSidedRTComplement},\TwoSidedRTHalfGap)
			node[right=2pt,font=\scriptsize] {$\mathrm{BCFT}_{L}$};
			\draw[line width=0.65pt] (LowerO) --
			({\TwoSidedRTA+\TwoSidedRTComplement},-\TwoSidedRTHalfGap)
			node[right=2pt,font=\scriptsize] {$\mathrm{BCFT}_{R}$};
			\draw[red,line width=0.9pt] (UpperO) -- ++
			(\TwoSidedRTUpperBraneAngle:\TwoSidedRTBraneLength)
			node[above left,text=red] {$Q$};
			\draw[red,line width=0.9pt] (LowerO) -- ++
			(\TwoSidedRTBraneAngle:\TwoSidedRTBraneLength)
			node[below left,text=red] {$Q$};

			\begin{scope}[shift={(0,\TwoSidedRTHalfGap)},yscale=-1]
				\coordinate (UpperQRT) at
				(\TwoSidedRTBraneAngle:\TwoSidedRTA);
				\draw[UnifiedBraneWebBlue,line width=1.2pt]
				(\TwoSidedRTA,0) arc[start angle=0,
				end angle=\TwoSidedRTBraneAngle,
				radius=\TwoSidedRTA];
			\end{scope}
			\begin{scope}[shift={(0,-\TwoSidedRTHalfGap)}]
				\coordinate (LowerQRT) at
				(\TwoSidedRTBraneAngle:\TwoSidedRTA);
				\draw[UnifiedBraneWebBlue,line width=1.2pt]
				(\TwoSidedRTA,0) arc[start angle=0,
				end angle=\TwoSidedRTBraneAngle,
				radius=\TwoSidedRTA];
			\end{scope}

			\draw[TwoSidedRTGreen,line width=1.3pt]
			(UpperA) -- (LowerA);
			\node[above=3pt]
			at ({0.5*\TwoSidedRTA},\TwoSidedRTHalfGap) {$A_L$};
			\node[below=3pt]
			at ({0.5*\TwoSidedRTA},-\TwoSidedRTHalfGap) {$A_R$};
			\node[text=UnifiedBraneWebBlue,above right=1pt]
			at (-0.10,-0.70) {$\gamma_A^{\mathrm{island}}$};
			\node[text=TwoSidedRTGreen,right=5pt,fill=white,inner sep=1pt]
			at (\TwoSidedRTA,0) {$\gamma_A^{\mathrm{HM}}$};

			\fill (UpperO) circle[radius=1.3pt]
			node[above left=1pt] {$O$};
			\fill (LowerO) circle[radius=1.3pt]
			node[below left=1pt] {$O$};
			\fill (UpperA) circle[radius=1.5pt]
			node[above=2pt] {$a$};
			\fill (LowerA) circle[radius=1.5pt]
			node[below=2pt] {$a$};
			\fill (UpperQRT) circle[radius=1.3pt]
			node[left=1pt] {$a$};
			\fill (LowerQRT) circle[radius=1.3pt]
			node[left=1pt] {$a$};
		\end{tikzpicture}
		\endgroup
	\end{minipage}
	\caption{Holographic entanglement entropy in AdS/BCFT. Left: the RT surface $\gamma_A$ (blue) for the interval $A=[0,a]$ in the vacuum state. Right: the two candidate RT surfaces for the two-sided region $A=A_L\cup A_R$ in the TFD state: the disconnected island surfaces (blue) \cite{Rozali:2019day,Sully:2020pza,Almheiri:2019yqk} and the Hartman--Maldacena (HM) surface (green) \cite{Hartman:2013qma}.}
	\label{fig:ads-bcft-review}
\end{figure}

For the vacuum state, we begin with the Poincar\'{e} AdS$_3$ geometry, whose metric can also be written in an AdS$_2$ foliation:
\begin{equation}
	\begin{aligned}
		ds^2=&\:\frac{1}{z^2}\left(-dt^2+dx^2+dz^2\right)\\
		=&\:d\rho^2+\cosh^2\rho
 \frac{-d t^2+dy^2}{y^2}.
	\end{aligned}
\end{equation}
The two coordinate systems are related by
\begin{equation}
 x=-y\tanh\rho,\qquad
 z=y\operatorname{sech}\rho.
\end{equation}
The Neumann boundary condition \eqref{eq:neumann-bcft-review} on $Q$ determines a constant-$\rho$ surface, $\rho=\rho_0$, where $T=\tanh\rho_0$. In this work, we restrict our analysis to positive tension, with $\rho_0>0$. It is also convenient to introduce an angle coordinate $\theta$, defined by $\cos\theta=\operatorname{sech}\rho_0$, so that $Q$ lies along the straight line $x=-z\tan\theta$. The left panel of Fig.~\ref{fig:ads-bcft-review} illustrates this setup.

For the interval $A=[0,a]$, the RT surface meets the EOW brane $Q$ orthogonally, as shown by the blue curve in the left panel of Fig.~\ref{fig:ads-bcft-review}. The holographic entanglement entropy, which agrees with the BCFT result \cite{Calabrese:2004eu,Calabrese:2009qy}, is given by \cite{Takayanagi:2011zk,Fujita:2011fp}
\begin{equation}\label{HEE AdS/BCFT}
  S_A=\frac{1}{4G_N}\left[\log\left(\frac{2a}{\epsilon}\right)+\rho_0\right]=\frac{c}{6}\log\left(\frac{2a}{\epsilon}\right)+\log g_b,
\end{equation}
where we used the Brown--Henneaux relation $c=3/(2G_N)$ \cite{Brown:1986nw} and expressed the boundary entropy as \cite{Affleck:1991tk,Takayanagi:2011zk,Azeyanagi:2007qj}
\begin{equation}\label{eq:boundary-entropy}
	\log g_b=\frac{c}{6}\rho_0.
\end{equation}

\subsubsection{TFD state}\label{sec:review-tfd}

For the thermal state, we begin with the planar BTZ black string geometry \cite{Banados:1992wn,Banados:1992gq}:
\begin{equation}\label{BTZ BH}
 ds^2=\frac{1}{z^2}\left[-h(z)dt^2+\frac{dz^2}{h(z)}+dx^2\right],\qquad
 h(z)=1-\frac{z^2}{z_h^2},
\end{equation}
where $z_h=\beta/(2\pi)$ and $\beta$ is the inverse temperature. The Neumann boundary condition \eqref{eq:neumann-bcft-review} on $Q$ gives \cite{Cooper:2018cmb,Rozali:2019day,Sully:2020pza}
\begin{equation}\label{BTZ EOW}
 z=-\kappa z_h\sinh\!\left(\frac{x}{z_h}\right),\qquad
 \kappa=\frac{\sqrt{1-T^2}}{T}=\frac{1}{\sinh\rho_0}.
\end{equation}
Here, $\rho_0=\operatorname{arctanh}T$ is the same brane parameter used in the vacuum geometry.

The (unnormalized) thermofield-double state \cite{Israel:1976ur,Maldacena:2001kr} of two identical BCFTs is defined as
\begin{equation}
 \ket{\mathrm{TFD}(\beta)}=
 \sum_n e^{-\beta E_n/2}\ket{n}_L\otimes\ket{n}_R,
\end{equation}
where $\ket n_L$ and $\ket n_R$ are energy eigenstates of the two BCFT copies with energy $E_n$. The bulk dual of this TFD state is the eternal two-sided extension of the geometry in Eq.~\eqref{BTZ BH}, with an EOW brane extending through the two-sided geometry. The right panel of Fig.~\ref{fig:ads-bcft-review} illustrates this configuration.

\section{Holographic reflected multi-entropy in the vacuum state}\label{sec:zero}

In our previous work \cite{Basu:2026yir}, we extended the minimal brane-web prescription for holographic multi-entropy, Eq.~\eqref{eq:ordinary-web}, to AdS/BCFT, with the homology constraint imposed relative to the EOW brane $Q$. The resulting holographic multi-entropy was shown to agree with the corresponding field-theory calculations. In this section, we focus on the vacuum state and calculate the holographic reflected multi-entropy for three subsystems in both adjacent and disjoint configurations in AdS/BCFT, using the prescription in Eq.~\eqref{eq:holographic_reflected_multi_entropy} and subject to the same homology constraint. In particular, the brane web can also be anchored on the EOW brane $Q$.

\subsection{Adjacent subsystems}

\begin{figure}[!htbp]
 \centering
 \includegraphics[width=.93\linewidth]{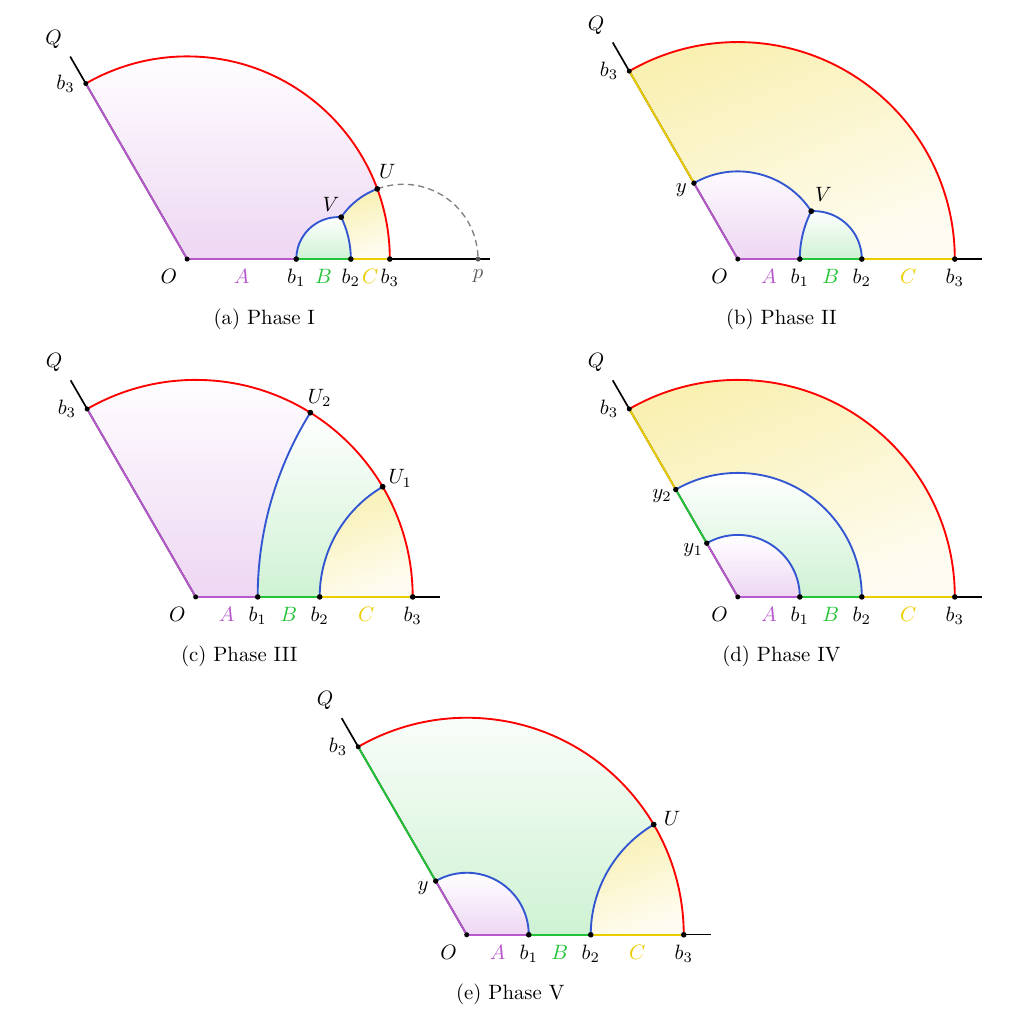}
 \caption{Five candidate brane webs of three adjacent intervals. Blue curves form the web; the red curve is the RT surface of $ABC$. The shaded regions represent the chambers determined by the web and homologous to the boundary regions. In panel (a) the dashed
arc is the auxiliary extension of the segment $UV$ to the asymptotic boundary at $p$. Endpoints on the EOW brane are labeled by their coordinate $y$ along $Q$.}
 \label{fig:adjacent-webs}
\end{figure}

We begin with three adjacent boundary regions,
\begin{equation}\label{eq:q3-partition-b}
 A=[0,b_1],\quad B=[b_1,b_2],\quad C=[b_2,b_3].
\end{equation}
The counting in Appendix~\ref{app:counting} gives five
candidate web topologies for this configuration.
These are shown in Fig.~\ref{fig:adjacent-webs} and
satisfy the homology constraint relative to the EOW brane $Q$.

\paragraph{Phases \uppercase\expandafter{\romannumeral 1} and \uppercase\expandafter{\romannumeral 2}.} Phases~I and II are connected webs, each containing one
trivalent junction. For phase I, we denote the junction
by $V$ and the endpoint on the RT surface by $U$; see panel (a) of Fig.~\ref{fig:adjacent-webs}. We now argue that extremizing the total web length with respect to the positions of $V$ and $U$ is equivalent to imposing the following two geometric conditions:
\begin{equation}\label{eq:adjacent-web-conditions}
\begin{aligned}
 &\text{The web meets the RT surface or the EOW brane}
   \text{ orthogonally.}\\
 &\text{The three segments at each trivalent junction
   meet at angles of }2\pi/3.
\end{aligned}
\end{equation}
At fixed $U$, varying the junction position $V$ gives
the force-balance condition, which requires the three
incident segments to meet at angles of $2\pi/3$
\cite{Gadde:2022cqi,Gadde:2023zzj,Harper:2024ker,Anegawa:2025prn,Iizuka:2026qqg}.
Varying $U$ along the RT surface then requires the
segment $VU$ to meet it orthogonally, as for the EWCS \cite{Takayanagi:2017knl,Nguyen:2017yqw}. By a similar argument, these geometric conditions apply to all stationary web configurations considered in this work.

Now we apply these two geometric conditions to obtain the length of the minimal web in phase I.  We extend the segment $VU$ beyond $U$ to an auxiliary endpoint $p$ on the asymptotic boundary; see panel (a) of Fig.~\ref{fig:adjacent-webs}. The resulting auxiliary web, with boundary endpoints $b_1$, $b_2$ and $p$, is the standard tripartite web associated with the three boundary regions $[b_1,b_2]$, $[b_2,p]$ and $(-\infty,b_1]\cup[p,\infty)$ in AdS/CFT. The coordinates of the junction $V$ are given in Ref.~\cite{Basu:2026yir}:
\begin{equation}\label{junction coord adj 1}
	\begin{aligned}
		x_V =&\,
\frac{
(b_1^2+b_2\,p)(b_2+p)+b_1(b_2^2-6b_2\,p+p^2)
}{
2(b_1^2+b_2^2+p^2-b_1b_2-b_2\,p-b_1\,p)
}\,,
\\
z_V =&\,
\frac{
\sqrt{3}(b_2-b_1)(p-b_2)(p-b_1)
}{
2(b_1^2+b_2^2+p^2-b_1b_2-b_2\,p-b_1\,p)
}\, ,
	\end{aligned}
\end{equation}
The total length of this auxiliary tripartite web is given in Ref.~\cite{Basu:2026yir}:
\begin{equation}\label{tripartite web AdS/CFT}
	\begin{aligned}
		\mathcal{L}_{\text{tri-web}}\left(b_1,b_2,p\right)=&\,\mathcal{L}\left(b_1,V\right)+\mathcal{L}\left(b_2,V\right)+\mathcal{L}\left(p,V\right)\\
		=&\, \log\left[\frac{8}{3\sqrt{3}}\frac{\left(p-b_1\right)\left(p-b_2\right)\left(b_2-b_1\right)}{\epsilon^3}\right],
	\end{aligned}
\end{equation}
where we have introduced the holographic cutoff $z=\epsilon$. The endpoint coordinates of $U$ are given in Eq.~\eqref{eq:appB-pU-result}, and the length of the orthogonal segment $pU$ is given in Eq.~\eqref{LpU}.
Requiring $U$ to lie on the geodesic through $V$ and $p$
gives
\begin{equation}
 \left(x_U-\frac{\pprime+p}{2}\right)^2+z_U^2
 =\frac{(\pprime-p)^2}{4},
 \quad
 \pprime=\frac{2b_1b_2-(b_1+b_2)p}{b_1+b_2-2p},
\end{equation}
where $\pprime$ is the other boundary endpoint of the geodesic through $V$ and $p$. Substituting the coordinates of $U$ from Eq.~\eqref{eq:appB-pU-result} into this relation and
eliminating $\pprime$, we obtain
\begin{equation}\label{solution p reflected case 1}
	p=\frac{b_1 b_2+b_3^2+\sqrt{\left(b_3^2-b_1^2\right)\left(b_3^2-b_2^2\right)}}{b_1+b_2}> b_3.
\end{equation}

Subtracting the length of the auxiliary segment $pU$
from the tripartite-web length in
Eq.~\eqref{tripartite web AdS/CFT}, we obtain the total length of the minimal web in phase I:
\begin{equation}\label{eq:adjacent-L1-eliminated}
	\begin{aligned}
		\mathcal{L}_{\text{tot-I}}=&\,\mathcal{L}\left(b_1,V\right)+\mathcal{L}\left(b_2,V\right)+\mathcal{L}\left(V,U\right)\\
		=&\,\mathcal{L}_{\text{tri-web}}\left(b_1,b_2,p\right)-\mathcal{L}\left(p,U\right)\\
		=&\,\log\left[
 \frac{4({b_2}-{b_1})}{3\sqrt3{b_3}\epsilon^2}
 \left(b_3^2-b_1b_2+\sqrt{(b_3^2-b_1^2)(b_3^2-b_2^2)}\right)
 \right],
	\end{aligned}
\end{equation}
where we have used Eqs.~\eqref{tripartite web AdS/CFT}, \eqref{LpU} and \eqref{solution p reflected case 1}.
Using the holographic prescription
\eqref{eq:holographic_reflected_multi_entropy},
the reflected multi-entropy in phase I is
\begin{equation}\label{bulk phase adj 1}
	\begin{aligned}
		S_{R,\text{I}}^{\left(3\right)}\left(A:B:C\right)=&\,\frac{\mathcal{L}_{\text{tot-I}}}{2G_N} \\
		=&\,\frac{c}{3}\log\left[
 \frac{4({b_2}-{b_1})}{3\sqrt3{b_3}\epsilon^2}
 \left(b_3^2-b_1b_2+\sqrt{(b_3^2-b_1^2)(b_3^2-b_2^2)}\right)
 \right].
	\end{aligned}
\end{equation}

In phase II, the minimal brane web has the same geometry
as the connected tripartite web computing the ordinary
multi-entropy of the three boundary regions $A$, $B$
and $[b_2,\infty)$. Therefore,
\begin{equation}\label{bulk phase adj 2}
	\begin{aligned}
		S_{R,\text{II}}^{\left(3\right)}\left(A:B:C\right)=&\, 2S_{\text{con}}^{\left(3\right)}\left(A:B:[b_2,\infty)\right)\\
		=\,&\frac{c}{3}\log\left[\frac{4\left(b_2-b_1\right)^2}{3\sqrt{3}\epsilon^2}\frac{\sqrt{b_2}+\sqrt{b_1}}{\sqrt{b_2}-\sqrt{b_1}}\right]+2\log g_b,
	\end{aligned}
\end{equation}
where the factor of $2$ follows from
Eq.~\eqref{eq:holographic_reflected_multi_entropy},
and we have used the expression of $S_{\text{con}}^{\left(3\right)}\left(A:B:[b_2,\infty)\right)$ derived in Ref.~\cite{Basu:2026yir}. Furthermore, the coordinates of the junction $V$ are given in Ref.~\cite{Basu:2026yir},
\begin{equation}\label{junction coord adj 2}
    x_V=-\frac{\sqrt{b_1b_2}\left(b_1+b_2-4\sqrt{b_1b_2}\right)}
    {2\left(b_1+b_2-\sqrt{b_1b_2}\right)}\, ,\quad z_V=\sqrt{b_1b_2-x_V^2}\,.
\end{equation}

\paragraph{Phases \uppercase\expandafter{\romannumeral 3},  \uppercase\expandafter{\romannumeral 4} and \uppercase\expandafter{\romannumeral 5}.}  In these phases the tripartite web factorizes into two independent boundary-to-brane (or RT surface) geodesics. In phase \uppercase\expandafter{\romannumeral 3}, both geodesics terminate orthogonally
on the RT surface. Therefore,
\begin{equation}\label{bulk phase adj 3}
	S_{R,\text{\uppercase\expandafter{\romannumeral 3}}}^{\left(3\right)}\left(A:B:C\right)
		=\frac{c}{3}\log\left[\frac{\left(b_3^2-b_1^2\right)\left(b_3^2-b_2^2\right)}{b_3^2\epsilon^2}\right],
\end{equation}
where we have used Eq.~\eqref{Lb2U}.

For phase IV, both geodesics terminate orthogonally on the EOW brane. Therefore,
\begin{equation}
	\begin{aligned}\label{bulk phase adj 4}
		S_{R,\text{\uppercase\expandafter{\romannumeral 4}}}^{\left(3\right)}\left(A:B:C\right)=\frac{c}{3}\log\left(\frac{4b_1b_2}{\epsilon^2}\right)+4\log g_b,
	\end{aligned}
\end{equation}
where we have used Eq.~\eqref{HEE AdS/BCFT}.

In phase V, the geodesics from $b_1$ and $b_2$ terminate orthogonally on the EOW brane and the RT surface, respectively. Therefore,
\begin{equation}\label{bulk phase adj 5}
		S_{R,\text{\uppercase\expandafter{\romannumeral 5}}}^{\left(3\right)}\left(A:B:C\right)
		=\frac{c}{3}\log\left(\frac{2b_1}{\epsilon}\right)+2\log g_b+\frac{c}{3}\log\left(\frac{b_3^2-b_2^2}{b_3\epsilon}\right),
\end{equation}
where we have used Eqs.~\eqref{HEE AdS/BCFT} and \eqref{Lb2U}.

\begin{figure}[H]
 \centering
 \includegraphics[width=.68\linewidth]{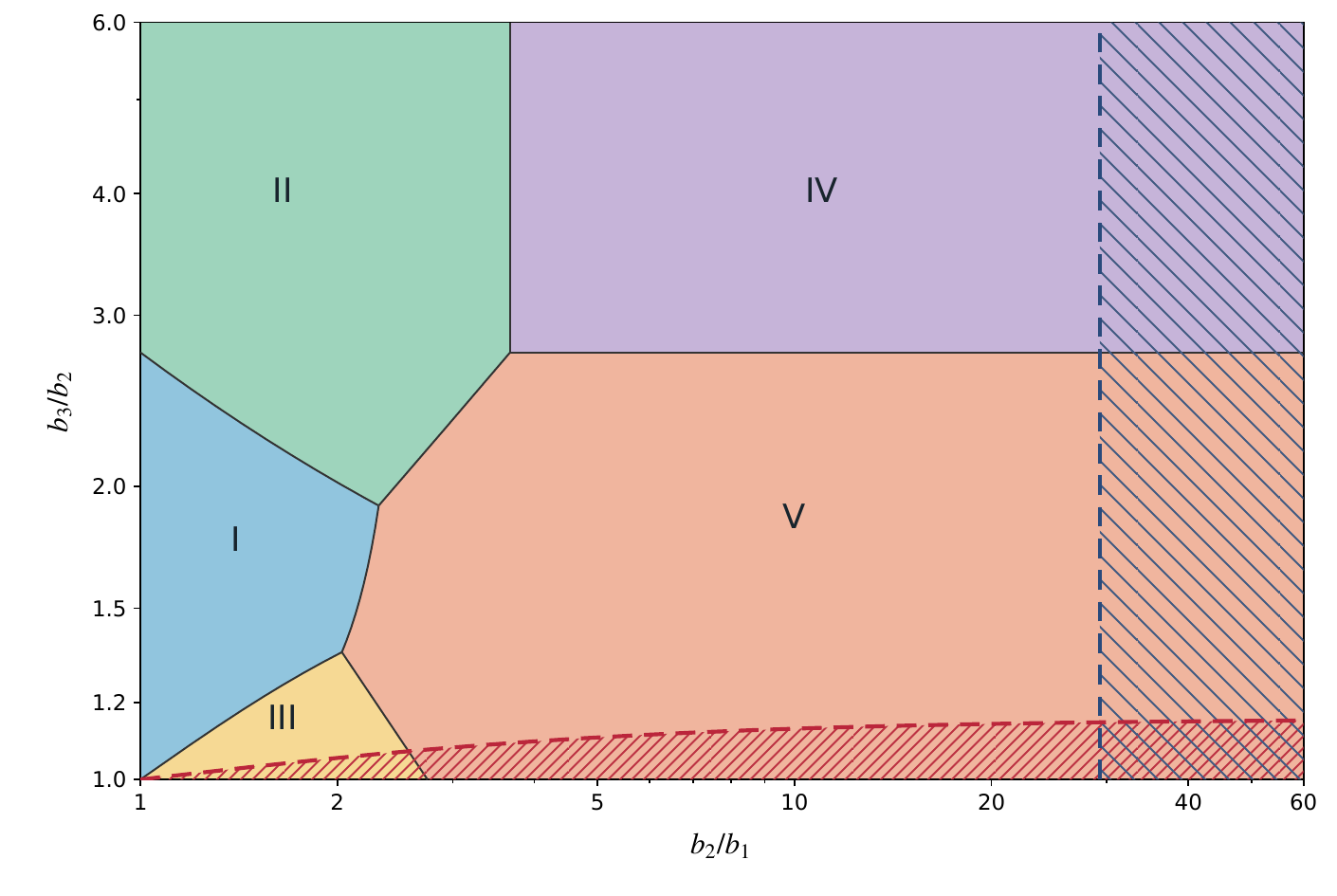}
 \caption{Phase diagram of the reflected multi-entropy for the adjacent configuration \eqref{eq:q3-partition-b}, with $\theta=10^\circ$. The red and blue dashed lines mark the geometric admissibility boundaries of phases I and II, respectively, where the trivalent junction reaches the RT surface or the EOW brane. The corresponding hatched regions are geometrically inadmissible for these candidates. Both geometric boundaries lie outside their respective dominant phase regions.}
 \label{fig:adjacent-phase-diagram}
\end{figure}

\paragraph{Geometric admissibility.} The expressions in Eqs.~\eqref{bulk phase adj 1}
and \eqref{bulk phase adj 2} represent the
physical saddles of phases~I and~II only when the corresponding brane webs
are geometrically admissible. In particular, the junction
$V$ in each phase must lie strictly inside the entanglement
wedge of $ABC$, requiring
\begin{equation}\label{Geometric admissibility adj ineq}
	x_V+z_V\tan\theta>0,\quad x_V^2+z_V^2<b_3^2.
\end{equation}
For phase~I, the junction coordinates are obtained
by substituting Eq.~\eqref{solution p reflected case 1}
into Eq.~\eqref{junction coord adj 1}. The first inequality in
Eq.~\eqref{Geometric admissibility adj ineq}
is automatically satisfied, while the second reduces to
\begin{equation}\label{geo adm adj 1}
	2b_3\left(b_2-b_1\right)<\sqrt{3}\left(b_3^2-b_1b_2\right)\Leftrightarrow b_3>\frac{1}{\sqrt{3}}\left(b_2-b_1+\sqrt{b_1^2+b_1b_2+b_2^2}
\right).
\end{equation}
For phase II, the junction coordinates are given
in Eq.~\eqref{junction coord adj 2}.
Since $x_V^2+z_V^2=b_1b_2<b_3^2$, the second
inequality in
Eq.~\eqref{Geometric admissibility adj ineq}
is automatically satisfied.
The first inequality reduces to \cite{Basu:2026yir}
\begin{equation}\label{geo adm adj 2}
 4\sqrt{b_2/b_1}-1-b_2/b_1+\sqrt3\,(b_2/b_1-1)\sinh\rho_0> 0.
\end{equation}
If condition~\eqref{geo adm adj 1} is violated,
the phase-I expression in Eq.~\eqref{bulk phase adj 1}
is larger than the phase-\uppercase\expandafter{\romannumeral 3} expression in
Eq.~\eqref{bulk phase adj 3}.
Similarly, if condition~\eqref{geo adm adj 2}
is violated, the phase-II expression in
Eq.~\eqref{bulk phase adj 2} is larger than the
phase-IV expression in Eq.~\eqref{bulk phase adj 4}.
Both competing configurations are always geometrically
admissible. Consequently, these inadmissible continuations never determine the minimum, and the physical reflected
multi-entropy is obtained by taking the minimum
of the five candidate expressions:
\begin{equation}
	S_{R}^{\left(3\right)}=\min\{S_{R,\text{I}}^{\left(3\right)},S_{R,\text{\uppercase\expandafter{\romannumeral 2}}}^{\left(3\right)},S_{R,\text{\uppercase\expandafter{\romannumeral 3}}}^{\left(3\right)},S_{R,\text{\uppercase\expandafter{\romannumeral 4}}}^{\left(3\right)},S_{R,\text{\uppercase\expandafter{\romannumeral 5}}}^{\left(3\right)}\}.
\end{equation}
The resulting phase diagram is shown in Fig.~\ref{fig:adjacent-phase-diagram}, together with the geometric admissibility boundaries of phases I and II given by Eqs.~\eqref{geo adm adj 1} and \eqref{geo adm adj 2}.

\subsection{Disjoint subsystems}\label{HRME disjoint}

\begin{figure}[H]
 \centering
 \includegraphics[width=\linewidth]{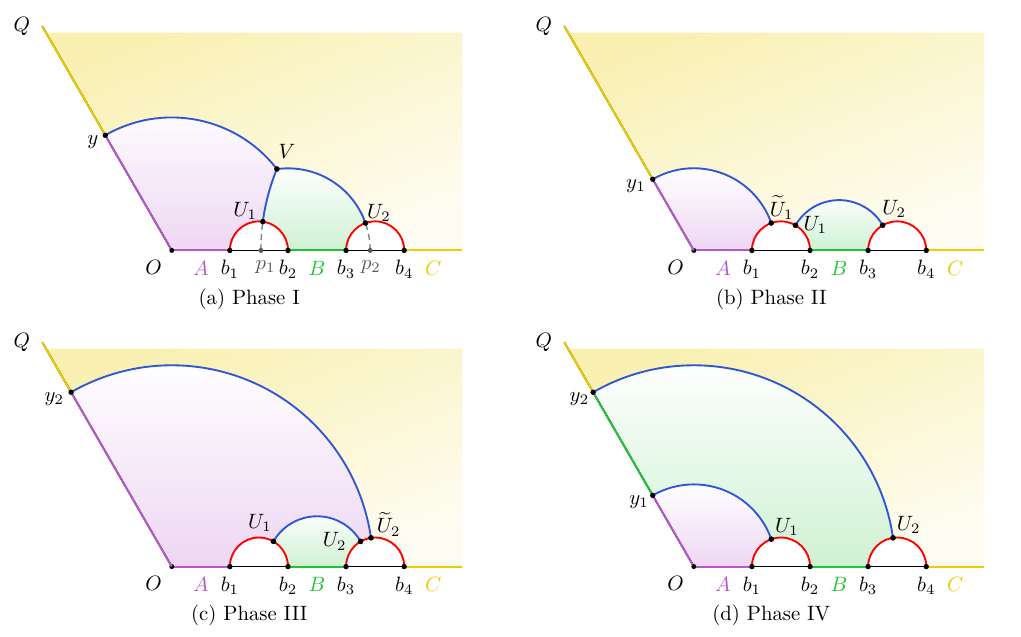}
 \setlength{\abovecaptionskip}{4pt}
 \caption{Four candidate brane webs for a disjoint tripartite configuration in which the entanglement wedge of $ABC$ is connected. The red curves represent the RT surfaces of $ABC$, and the solid blue curves partition the entanglement wedge into the shaded chambers. In panel (a), the dashed arcs extend the geodesic segments $VU_1$ and $VU_2$ to the auxiliary boundary points $\pone$ and $\ptwo$, respectively.}
 \label{fig:separated-webs}
\end{figure}

In this subsection, we study the holographic reflected multi-entropy for three nonadjacent boundary regions:
\begin{equation}\label{eq:separated-intervals}
 A=[0,b_1],\quad B=[b_2,b_3],\quad C=[b_4,\infty).
\end{equation}
We restrict our analysis in this subsection to configurations
in which the entanglement wedge of $ABC$ is connected.
The counting in Appendix~\ref{app:counting} gives four
candidate web topologies: one connected web and three disconnected
configurations, as shown in Fig.~\ref{fig:separated-webs}.
We use the geometric conditions
\eqref{eq:adjacent-web-conditions} to evaluate
the length of the minimal brane webs.

\paragraph{Phase \uppercase\expandafter{\romannumeral 1}.} In phase I, we extend the geodesic segments $VU_1$ and $VU_2$ through their respective
RT surfaces to the auxiliary boundary points $\pone$ and $\ptwo$,
as shown in Fig.~\ref{fig:separated-webs}(a). The resulting auxiliary web $(\pone,\ptwo)\rightarrow V\rightarrow \yQ$ has the same geometry as the connected tripartite web computing the ordinary multi-entropy of the three boundary regions $[0,\pone]$, $[\pone,\ptwo]$
and $[\ptwo,\infty)$ in AdS/BCFT. The coordinates of the junction $V$ are given by Eq.~\eqref{junction coord adj 2}:
\begin{equation}\label{junct coord non adj con}
    x_V=-\frac{\sqrt{\pone\, \ptwo}\left(\pone+\ptwo-4\sqrt{\pone\,\ptwo}\right)}
    {2\left(\pone+\ptwo-\sqrt{\pone\, \ptwo}\right)}\,,\quad z_V=\sqrt{\pone\, \ptwo-x_V^2}\,.
\end{equation}
Using $\mathcal L=3S_R^{(3)}/c$, we obtain the length of the
auxiliary tripartite web from Eq.~\eqref{bulk phase adj 2}
by replacing $b_1,b_2$ with $\pone,\ptwo$, respectively:
\begin{equation}\label{compliete tri web}
	\begin{aligned}
		\mathcal{L}_{\text{tri-web}}\left(\pone,\ptwo,\yQ\right)=&\,\mathcal{L}\left(\pone,V\right)+\mathcal{L}\left(\ptwo,V\right)+\mathcal{L}\left(\yQ,V\right)\\
		=&\,\log\left[\frac{4\left(\ptwo-\pone\right)^2}{3\sqrt{3}\epsilon^2}\frac{\sqrt{\ptwo}+\sqrt{\pone}}{\sqrt{\ptwo}-\sqrt{\pone}}\right]+\rho_0.
	\end{aligned}
\end{equation}

On the other hand, the length of the auxiliary geodesic segment connecting $\pone$ and $U_1$ is given by Eq.~\eqref{LpU1}, and the coordinates of $U_1$ are given by Eq.~\eqref{eq:appB-pU1-result}.
Similarly,
\begin{equation}
x_{U_2}=
\frac{
\ptwo^2(b_3+b_4)-4b_3b_4\ptwo+b_3b_4(b_3+b_4)
}{
b_3^2-2\ptwo(b_3+b_4)+b_4^2+2\ptwo^2
},
\,
z_{U_2}=
\frac{
(b_3-b_4)(b_3-\ptwo)(b_4-\ptwo)
}{
b_3^2-2\ptwo(b_3+b_4)+b_4^2+2\ptwo^2
}.
\end{equation}
The corresponding geodesic length is
\begin{equation}
	\mathcal{L}\left(\ptwo,U_2\right)=\log\left[\frac{2\left(b_4-\ptwo\right)\left(\ptwo-b_3\right)}{\left(b_4-b_3\right)\epsilon}\right].
\end{equation}
Requiring $V$ to lie on the geodesic through $\pone$ and $U_1$
gives
\begin{equation}
\left(x_V-\frac{\hpone+\pone}{2}\right)^2+z_V^2
=\frac{(\hpone-\pone)^2}{4}\, ,
\quad
\hpone=\frac{2b_1b_2-(b_1+b_2)\pone}{b_1+b_2-2\pone}\, ,
\end{equation}
where $\hpone$ is the other boundary endpoint of the geodesic through $\pone$ and $U_1$. Substituting  Eq.~\eqref{junct coord non adj con} into this relation gives
\begin{equation}\label{Q1}
Q_1(\pone,\ptwo)=0 ,\quad  b_1<\pone<b_2,\quad b_3<\ptwo<b_4,
\end{equation}
where the function $Q_1$ is
\begin{equation}\label{Q1 definition}
 Q_1(\pone,\ptwo)
\equiv
(b_1+b_2)(\pone+\ptwo)-2\pone\ptwo-2b_1b_2
+(\pone-b_1)(\pone-b_2)\sqrt{\frac{\ptwo}{\pone}},
\end{equation}
Similarly, requiring $V$ to lie on the geodesic through $\ptwo$ and $U_2$
gives
\begin{equation}
\left(x_V-\frac{\hptwo+\ptwo}{2}\right)^2+z_V^2
=\frac{(\hptwo-\ptwo)^2}{4}\, ,
\quad
\hptwo=\frac{2b_3b_4-(b_3+b_4)\ptwo}{b_3+b_4-2\ptwo}\, ,
\end{equation}
where $\hptwo$ is the other boundary endpoint of the geodesic through $\ptwo$ and $U_2$. Substituting Eq.~\eqref{junct coord non adj con} into this relation gives
\begin{equation}\label{Q2 definition}
Q_2(\pone,\ptwo)=0 , \quad Q_2(\pone,\ptwo)
\equiv
 (b_3+b_4)(\pone+\ptwo)-2\pone\ptwo-2b_3b_4
+(\ptwo-b_3)(\ptwo-b_4)\sqrt{\frac{\pone}{\ptwo}},
\end{equation}
Subtracting the lengths $\mathcal{L}\left(\pone,U_1\right)$ and $\mathcal{L}\left(\ptwo,U_2\right)$
from the tripartite-web length in
Eq.~\eqref{compliete tri web}, we obtain the total length of the minimal web in phase I:
\begin{equation}\label{minimal web in phase I}
	\begin{aligned}
		\mathcal{L}_{\text{tot-I}}=&\,\mathcal{L}\left(U_1,V\right)+\mathcal{L}\left(U_2,V\right)+\mathcal{L}\left(\yQ,V\right)\\
		=&\, \mathcal{L}_{\text{tri-web}}\left(\pone,\ptwo,\yQ\right)-\mathcal{L}(\pone,U_1)-\mathcal{L}(\ptwo,U_2)\\
		=&\, \log\left[\frac{\left(b_2-b_1\right)\left(b_4-b_3\right)\left(\ptwo-\pone\right)\left(\sqrt{\ptwo}+\sqrt{\pone}\right)^2}{3\sqrt{3}\left(b_2-\pone\right)\left(\pone-b_1\right)\left(b_4-\ptwo\right)\left(\ptwo-b_3\right)}\right]+\rho_0,
	\end{aligned}
\end{equation}
where the auxiliary endpoints $\pone$ and $\ptwo$ are determined implicitly by Eqs.~\eqref{Q1} and \eqref{Q2 definition}. The cutoff dependence cancels, yielding a UV-finite reflected multi-entropy for these disjoint regions,
\begin{equation}\label{ref me dis 1}
	S_{R,\text{I}}^{\left(3\right)}\left(A:B:C\right)=\frac{c}{3}\log\left[\frac{\left(b_2-b_1\right)\left(b_4-b_3\right)\left(\ptwo-\pone\right)\left(\sqrt{\ptwo}+\sqrt{\pone}\right)^2}{3\sqrt{3}\left(b_2-\pone\right)\left(\pone-b_1\right)\left(b_4-\ptwo\right)\left(\ptwo-b_3\right)}\right]+2\log g_b
\end{equation}

\paragraph{Phases \uppercase\expandafter{\romannumeral 2} and \uppercase\expandafter{\romannumeral 3}.}
The webs in Fig.~\ref{fig:separated-webs}(b) and (c) both consist of the RT-to-RT segment $U_1U_2$ and an
RT-to-brane segment, $\widetilde U_1\yQone$ in phase II or
$\widetilde U_2\yQtwo$ in phase III.
Using Eqs.~\eqref{LU1U2} and \eqref{LU1q1} for the RT-to-RT
and RT-to-brane lengths, respectively, we obtain for phase \uppercase\expandafter{\romannumeral 2}
\begin{equation}\label{eq:disjoint-phase-ii-entropy}
S_{R,\mathrm{II}}^{(3)}(A:B:C)
=
\frac{2c}{3}\log\left[
\frac{
\sqrt{(b_3-b_1)(b_4-b_2)}
+\sqrt{(b_3-b_2)(b_4-b_1)}
}{
(\sqrt{b_2}-\sqrt{b_1})\sqrt{b_4-b_3}
}
\right]
+2\log g_b.
\end{equation}
For phase III, we obtain
\begin{equation}\label{eq:disjoint-phase-iii-entropy}
S_{R,\mathrm{III}}^{(3)}(A:B:C)
=
\frac{2c}{3}\log\left[
\frac{
\sqrt{(b_3-b_1)(b_4-b_2)}
+\sqrt{(b_3-b_2)(b_4-b_1)}
}{
(\sqrt{b_4}-\sqrt{b_3})\sqrt{b_2-b_1}
}
\right]
+2\log g_b.
\end{equation}

\paragraph{Phase \uppercase\expandafter{\romannumeral 4}.} In phase IV, shown in Fig.~\ref{fig:separated-webs}(d), the web factorizes into two independent RT-to-brane
geodesics. Using Eq.~\eqref{LU1q1}, we obtain
\begin{equation}\label{eq:separated-disconnected}
	\begin{aligned}
		S_{R,\text{\uppercase\expandafter{\romannumeral 4}}}^{\left(3\right)}\left(A:B:C\right)=
		\frac{c}{3}\log\left[\frac{\left(\sqrt{b_2}+\sqrt{b_1}\right)\left(\sqrt{b_4}+\sqrt{b_3}\right)}{\left(\sqrt{b_2}-\sqrt{b_1}\right)\left(\sqrt{b_4}-\sqrt{b_3}\right)}\right]+4\log g_b.
	\end{aligned}
\end{equation}

\paragraph{Geometric admissibility.}
The phase-II, III and IV configurations are geometrically admissible
throughout the connected-wedge domain considered here.
The phase-I configuration is admissible only when its junction $V$
lies strictly inside the entanglement wedge of $ABC$.
When this condition is not satisfied, the formal phase-I expression is
larger than at least one of the other three candidates. Consequently, the physical reflected multi-entropy is given by
the minimum of the four candidate expressions:
\begin{equation}
	S_{R}^{\left(3\right)}=\min\{S_{R,\text{I}}^{\left(3\right)},S_{R,\text{\uppercase\expandafter{\romannumeral 2}}}^{\left(3\right)},S_{R,\text{\uppercase\expandafter{\romannumeral 3}}}^{\left(3\right)},S_{R,\text{\uppercase\expandafter{\romannumeral 4}}}^{\left(3\right)}\}.
\end{equation}

\begin{figure}[htbp]
 \centering
 \includegraphics[width=.86\linewidth]{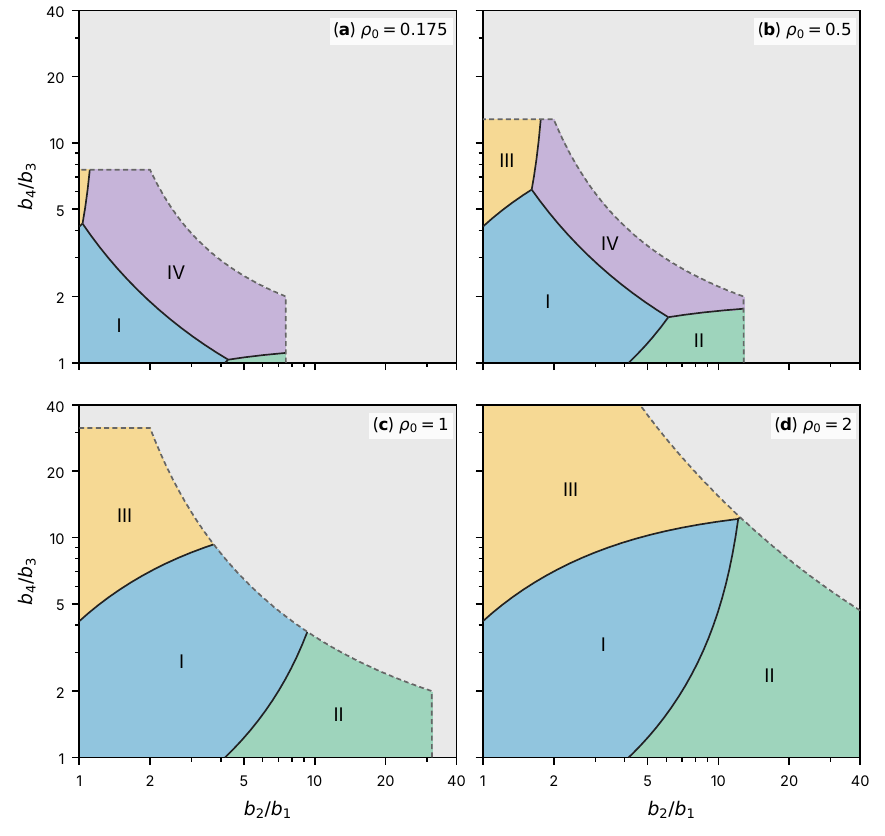}
 \caption{Phase diagrams of the reflected multi-entropy for the disjoint configuration \eqref{eq:separated-intervals} at fixed $b_3/b_2=2$, for (a) $\rho_0=0.175$, (b) $\rho_0=0.5$, (c) $\rho_0=1$ and (d) $\rho_0=2$. The gray shading marks the domain where the entanglement wedge of $ABC$ is disconnected.}
 \label{fig:disjoint-phase-diagrams}
\end{figure}

\paragraph{Phase diagrams.}
Figure~\ref{fig:disjoint-phase-diagrams} shows the phase diagrams
in the $(b_2/b_1,b_4/b_3)$ plane at fixed $b_3/b_2=2$,
for four values of $\rho_0$.
Phase I, with a connected web, dominates when both ratios
are close to unity.
At small $\rho_0$, phase IV, whose web consists of two
disconnected components, occupies most of the remaining
connected-wedge domain.
Its two brane-anchored segments contribute a total of
$4\log g_b$, compared with $2\log g_b$ in phases I--III.
Increasing $\rho_0$ therefore disfavors phase IV relative
to these phases, and it no longer dominates within the
plotted range for $\rho_0\gtrsim0.874$.
The connected-wedge domain also expands with $\rho_0$,
because the competing RT configurations that terminate
on the brane acquire larger lengths.

\section{Semiclassical replica conformal blocks}\label{sec:monodromy}

The field-theory calculation of reflected multi-entropy in
Secs.~\ref{sec:bcft} and \ref{Sec TFD RME} involves higher-point chiral
twist-operator correlators obtained through the BCFT
doubling trick. We evaluate the relevant semiclassical
conformal blocks perturbatively using the monodromy method.
To prepare for these calculations, this section first reviews
the monodromy method and then develops a common perturbative
framework for the replica conformal blocks, which will be
applied to the individual OPE channels in the following sections.

\subsection{Monodromy method}

The monodromy method \cite{Zamolodchikov:1987avt,Harlow:2011ny,Hartman:2013mia,Faulkner:2013yia,Fitzpatrick:2014vua,Hijano:2015qja,Banerjee:2016qca,Anous:2016kss} provides a powerful tool for computing semiclassical Virasoro conformal blocks in two-dimensional CFTs by imposing prescribed monodromy conditions on an auxiliary wavefunction analytically continued around a closed contour $\Gamma$. Consider a chiral $N$-point correlator of twist operators:
\begin{equation}
    \left\langle
        \prod_{i=1}^{N}
        \sigma_{g_i}(z_i)
    \right\rangle.
\end{equation}
For a fixed OPE channel $\mathcal{C}$ and a specified set of
intermediate conformal dimensions $\tilde h_j$, the corresponding
contribution is
\begin{equation}
    \left.
    \left\langle
        \prod_{i=1}^{N}
        \sigma_{g_i}(z_i)
    \right\rangle
    \right|_{\mathcal{C}, \tilde{h}_j}
    \propto
    \mathcal{F}_{\mathcal{C}}
    \left(z_i,\epsilon_i,\tilde\epsilon_j\right).
\end{equation}
Here, the OPE coefficients have been suppressed, and $\mathcal{F}_{\mathcal{C}}$ denotes the Virasoro conformal block \cite{Belavin:1984vu,Zamolodchikov:1984eqp} in the channel $\mathcal{C}$, which exponentiates in the semiclassical limit \cite{Zamolodchikov:1987avt,Hartman:2013mia}. The parameters $\epsilon_i$ and $\tilde{\epsilon}_j$ are the rescaled conformal dimensions of the external twist operators and the intermediate operators, respectively:
\begin{equation}
    \epsilon_i=\frac{6}{c}h_i,
    \quad
    \tilde{\epsilon}_j=\frac{6}{c}\tilde{h}_j.
\end{equation}
The projective stress tensor takes the form
\begin{equation}\label{stress tensor app B}
	T\left(z\right)=\sum_{i=1}^{N}\left(\frac{\epsilon_i}{\left(z-z_i\right)^2}+\frac{C_i}{z-z_i}\right),
\end{equation}
where $C_i$ are the accessory parameters associated with the
OPE channel $\mathcal{C}$ and satisfy
\begin{equation}\label{accessory parameters}
	C_i=-\frac{\partial f_{\mathcal{C}}\left(z_i,\epsilon_i,\tilde{\epsilon}_j\right)}{\partial z_i},\quad f_{\mathcal{C}}\left(z_i,\epsilon_i,\tilde{\epsilon}_j\right)=-\frac{6}{c}\log\mathcal{F}_{\mathcal{C}}\left(z_i,\epsilon_i,\tilde{\epsilon}_j\right).
\end{equation}
The required asymptotic behavior $T(z)\sim z^{-4}$ as $z\to\infty$ gives the Ward identities \cite{Belavin:1984vu}
\begin{equation}\label{Ward identity}
    \sum_{i}C_i=0	,\quad \sum_{i}\left(z_iC_i+\epsilon_i\right)=0,\quad \sum_{i}\left(z_i^2 C_i+2z_i \epsilon_i\right)=0.
\end{equation}
To determine the accessory parameters, we consider an auxiliary
wavefunction satisfying the second-order Fuchsian equation~\cite{Fitzpatrick:2014vua,Banerjee:2016qca}
\begin{equation}\label{Fuchsian equation}
	\frac{d^2\psi\left(z\right)}{dz^2}+T\left(z\right)\psi\left(z\right)=0,
\end{equation}
which has two linearly independent solutions $\psi_1$ and $\psi_2$.
Analytic continuation around a closed contour $\Gamma$
associated with an internal channel acts on this basis:
\begin{equation}
\begin{pmatrix}
\psi_1\\
\psi_2
\end{pmatrix}
\xrightarrow{\text{along }\Gamma}
M(\Gamma)
\begin{pmatrix}
\psi_1\\
\psi_2
\end{pmatrix},
\end{equation}
where $M\left(\Gamma\right)$ represents the monodromy matrix around the closed contour $\Gamma$. If the contour $\Gamma$ corresponds to an intermediate
primary of conformal dimension $h_p$, the eigenvalues of
$M(\Gamma)$ are fixed by
\begin{equation}\label{monodromy equation unperturbative}
	\operatorname{Tr}\left(M\left(\Gamma\right)\right)=-2\cos\left(\pi\sqrt{1-4\epsilon_p}\right),\quad \det\left(M\left(\Gamma\right)\right)=1,
\end{equation}
where $\epsilon_p=6h_p/c$. Together with the Ward identities, the monodromy conditions
determine the accessory parameters on the chosen branch.
Integrating Eq.~\eqref{accessory parameters} determines
$f_{\mathcal C}$ up to an additive constant, which is fixed
by matching to the appropriate OPE limit.

\subsection{Perturbative framework for the replica conformal blocks}\label{sec Perturbative framework}

In the applications in the following sections, we use the monodromy method to compute the semiclassical
conformal blocks perturbatively. For these cases, the rescaled conformal dimension $\epsilon_i$
of each external twist operator in Eq.~\eqref{stress tensor app B}
is either $\epsilon_{n,m}$ or $\epsilon_a$, which are given by
\begin{equation}
	\epsilon_{n,m}=\frac{6}{c}h_{n,m}^{\left(3\right)}=\frac{3}{c}\Delta_{n,m}^{\left(3\right)}=\frac{1}{4}n^2\left(m-\frac{1}{m}\right),\quad \epsilon_{a}=\frac{6}{c}h_{a}^{\left(3\right)}=\frac{3}{c}\Delta_{a}^{\left(3\right)}=\frac{1}{2}\left(n^2-1\right),
\end{equation}
where $\Delta_{n,m}^{\left(3\right)}$ and $\Delta_{a}^{\left(3\right)}$ are given by Eqs.~\eqref{re-multi-twist-dim} and \eqref{re-multi-twist-adj-dim}, respectively.

We now analyze the monodromy of the auxiliary wavefunction
$\psi(z)$ perturbatively \cite{Fitzpatrick:2014vua,Banerjee:2016qca,Kulaxizi:2014nma}, taking the replica limits in the
order $n\to1$ followed by $m\to1$. For perturbative bookkeeping, we treat $\epsilon_a$ and $\epsilon_{n,m}$ as independent expansion parameters and restore their replica dependence when evaluating the ordered replica limits.
We first expand $\psi(z)$,
$T(z)$ and $C_i$ in $\epsilon_a$ at fixed nonzero
$\epsilon_{n,m}$ and then expand the coefficients of
the zeroth- and first-order terms near $\epsilon_{n,m}=0$:
\begin{equation}
    \begin{aligned}
        \psi=&\,\psi^{(0,0)}+\psi^{(0,1)}
        +\psi^{(1,0)}+\cdots,\\
        T=&\,T^{(0,0)}+T^{(0,1)}
        +T^{(1,0)}+\cdots,\\
        C_i=&\,C_i^{(0,0)}+C_i^{(0,1)}
        +C_i^{(1,0)}+\cdots,
    \end{aligned}
\end{equation}
where the superscript $(k,l)$ denotes a contribution of order
$\epsilon_a^k\epsilon_{n,m}^l$. On the chosen branches, we assume that
the coefficients of the zeroth- and first-order terms in
$\epsilon_a$ admit regular expansions near $\epsilon_{n,m}=0$.
No such assumption is made for higher-order coefficients
in $\epsilon_a$.
In the ordered replica limits, \(C_i^{(1,0)}\) determines the position dependence of the reflected multi-entropy, while the additive constants are fixed by the OPE coefficients and block normalization. The ellipses denote higher-order
terms that need not be determined explicitly to obtain
$C_i^{(1,0)}$. To make explicit the perturbative orders relevant to the monodromy conditions, we write the monodromy matrix schematically as
\begin{equation}
M=\text{I}+M^{(1,0)}+M^{(0,1)}+M^{(1,1)}
+M^{(2,0)}+M^{(0,2)}+\cdots.
\end{equation}
Here, we retain the second-order terms needed to extract constraints
on the first-order accessory parameters through the trace
and determinant conditions. These constraints are applied
to the channels and background branches specified below.
When both $\epsilon_a$ and $\epsilon_{n,m}$ vanish,
all external twist operators reduce to the identity, giving
\begin{equation}
	C_i^{\left(0,0\right)}=0,\quad \Rightarrow\quad  T^{\left(0,0\right)}=0.
\end{equation}
We then study the Fuchsian Eq.~\eqref{Fuchsian equation} perturbatively. At $\left(0,0\right)$-order,
\begin{equation}
	 \frac{d^2 \psi^{(0,0)}}{dz^2}=0 ,\quad \Rightarrow  \quad \psi_1^{(0,0)}=1,\quad
\psi_2^{(0,0)}=z, \quad \Rightarrow \quad M^{\left(0,0\right)}\left(\Gamma\right)=\text{I}.
\end{equation}
At orders $(0,1)$ and $(1,0)$, the Fuchsian equation gives
\begin{align}
    \frac{d^2 \psi^{(0,1)}}{dz^2}
    =-T^{(0,1)}\psi^{(0,0)},\quad
    \frac{d^2\psi^{(1,0)}}{dz^2}
    =-T^{(1,0)}\psi^{(0,0)},
\end{align}
which gives
\begin{equation}
	\psi_i^{(k,l)}(z)
=-\int_0^z (z-t) t^{\left(i-1\right)} \, T^{(k,l)}(t)\,dt, \quad i=1,2,\quad  (k,l)=(0,1),\,(1,0).
\end{equation}
Analytic continuation along a closed contour
$\Gamma$ gives the first-order monodromy corrections
\begin{equation}\label{trace mono matrix 10 01}
    M^{(k,l)}(\Gamma)=
    \oint_{\Gamma}\begin{pmatrix}
        zT^{(k,l)}(z)\,
        &
        -T^{(k,l)}(z)\,
        \\[2mm]
         z^2T^{(k,l)}(z)\,
        &
        - zT^{(k,l)}(z)\,
    \end{pmatrix}dz,\, \Rightarrow \operatorname{Tr}\left(M^{\left(k,l\right)}\right)=0,\, (k,l)=(0,1),\,(1,0).
\end{equation}
Expanding $\det M=1$ at orders $(1,1)$ and $(0,2)$
and using the tracelessness of the first-order corrections,
we obtain
\begin{equation}\label{two relations}
	\begin{aligned}
		\operatorname{Tr}M^{(1,1)}
        =
        \operatorname{Tr}\left(M^{(0,1)}M^{(1,0)}\right),\quad
		 \operatorname{Tr}M^{(0,2)}
        =-\det M^{(0,1)}.
	\end{aligned}
\end{equation}
For the channels considered in the next section, the intermediate
rescaled conformal dimension $\epsilon_p$ is either
$\epsilon_{n,m}$ or $\epsilon_a$. For $\epsilon_p=\epsilon_a$, we obtain\footnote{
For these contours, we choose the branch on which
$M|_{\epsilon_a=0}=I$ at fixed $\epsilon_{n,m}$.
Expanding $\det M=1$ to second order in $\epsilon_a$
about $I$, and then taking $\epsilon_{n,m}\to0$, gives
$\operatorname{Tr}M^{(2,0)}=-\det M^{(1,0)}$.
}
\begin{equation}\label{ep ea constraint}
	\begin{aligned}
		\operatorname{Tr}\left(M^{\left(1,1\right)}\right)=&\,\operatorname{Tr}\left(M^{(0,1)}M^{(1,0)}\right)=0,\\
	\operatorname{Tr}\left(M^{\left(2,0\right)}\right)=&\, -\det M^{(1,0)}=-4\pi^2 \epsilon_{a}^2,\\
	\operatorname{Tr}\left(M^{(0,2)}\right)=&\,-\det M^{(0,1)}=0.
	\end{aligned}
\end{equation}
Similarly, for $\epsilon_p=\epsilon_{n,m}$, expanding the trace
condition in Eq.~\eqref{monodromy equation unperturbative}
and using Eq.~\eqref{two relations} gives\footnote{For $\epsilon_p=\epsilon_{n,m}$, the relation
$\operatorname{Tr}M^{(2,0)}=-\det M^{(1,0)}$
does not hold in general: coefficients at second order
in $\epsilon_a$ may contain negative powers of
$\epsilon_{n,m}$, whose products with background terms
contribute at the same order.
Thus no additional constraint $\det M^{(1,0)}=0$
follows. This occurs already for the outer contour
$\Gamma_{123}$ of adjacent phase~I in Sec.~\ref{sec bcft adj},
where $\det M^{(1,0)}(\Gamma_{123})\neq0$. The resulting
terms in $-\frac{6}{c}\log\mathcal F$ are of order
$\epsilon_a^2/\epsilon_{n,m}\sim(n-1)^2/(m-1/m)$. After
dividing by $1-n$, they vanish as $n\to1$ at fixed $m$, so
they do not affect the reflected multi-entropy, which
depends only on $C_i^{(1,0)}$.
}
\begin{equation}\label{ep enm constraint}
		\operatorname{Tr}\left(M^{\left(1,1\right)}\right)=\operatorname{Tr}\left(M^{(0,1)}M^{(1,0)}\right)=0,\quad
	\operatorname{Tr}\left(M^{(0,2)}\right)=-\det M^{(0,1)}=-4\pi^2 \epsilon_{n,m}^2,
\end{equation}
These monodromy constraints are not all independent, as illustrated in the following sections and Appendix~\ref{appendix mono remaining}.

\section{BCFT analysis in the vacuum state}\label{sec:bcft}

In this section, we study the BCFT description of the reflected
multi-entropy for the adjacent and disjoint configurations
considered in Sec.~\ref{sec:zero}. We express the replica partition functions in terms of BCFT twist-operator correlators and analyze the relevant semiclassical channels using the standard doubling trick \cite{Cardy:1991tv,McAvity:1995zd,Sully:2020pza} and the perturbative monodromy method \cite{Fitzpatrick:2014vua,Banerjee:2016qca}. Throughout this paper, channel decompositions and factorizations of replica correlators are understood at leading semiclassical order in the corresponding phase.

For the static configurations considered in this section,
the doubling trick represents an $N$-point BCFT correlator
in terms of a chiral $2N$-point correlator with paired
insertions at $\pm b_i$:
\begin{equation}\label{eq:bcft-doubled-correlator}
    \left\langle
        \prod_{i=1}^{N}
        \sigma_{g_i^{-1}}(-b_i)\,
        \sigma_{g_i}(b_i)
    \right\rangle.
\end{equation}
For the reflection-symmetric OPE channels considered
here,
the projective stress tensor takes the form
\begin{equation}\label{eq:bcft-paired-stress-tensor}
    T(z)=\sum_{i=1}^{N}\left[
        \frac{\epsilon_i}{(z-b_i)^2}
        +\frac{\epsilon_i}{(z+b_i)^2}
        +\frac{C_i}{z-b_i}
        -\frac{C_i}{z+b_i}
    \right].
\end{equation}
For this paired configuration, the accessory-parameter relation \eqref{accessory parameters} becomes
\begin{equation}\label{eq:bcft-paired-accessory}
    C_i=-\frac12
    \frac{\partial f_{\mathcal C}
    (b_i,\epsilon_i,\tilde\epsilon_j)}{\partial b_i}\,,\quad f_{\mathcal{C}}\left(b_i,\epsilon_i,\tilde{\epsilon}_j\right)=-\frac{6}{c}\log\mathcal{F}_{\mathcal{C}}\left(b_i,\epsilon_i,\tilde{\epsilon}_j\right),
\end{equation}
where the factor $1/2$ accounts for the simultaneous variation of the paired insertion points. The first and
third Ward identities in Eq.~\eqref{Ward identity} are
automatically satisfied, while the second reduces to
\begin{equation}\label{eq:bcft-paired-ward}
    \sum_{i=1}^{N}\left(b_iC_i+\epsilon_i\right)=0.
\end{equation}
We now apply these relations to adjacent subsystems and then turn to disjoint subsystems.

\subsection{Adjacent subsystems}\label{sec bcft adj}

According to Eq.~\eqref{eq:normalized-ratio}, the tripartite reflected multi-entropy is given by
\begin{equation}\label{SR3}
	S_R^{\left(3\right)}\left(A:B:C\right)=\lim_{m\rightarrow 1}\lim_{n\rightarrow 1}\frac{1}{1-n}\frac{1}{n}\log\left[Z_{n^2,m}^{\left(3\right)}/\left(Z_{1,m}^{\left(3\right)}\right)^{n^2}\right].
\end{equation}
For the configuration of three adjacent regions given by Eq.~\eqref{eq:q3-partition-b}, the replicated partition function can be expressed as a three-point function of twist operators in the BCFT
\begin{equation}\label{BCFT 3point adj}
	Z_{n^2,m}^{\left(3\right)}=\left\langle
 \sigma_{g_A^{-1}g_B}(b_1)
 \sigma_{g_B^{-1}g_C}(b_2)
 \sigma_{g_C^{-1}}(b_3)
 \right\rangle_{\mathrm{BCFT}^{\otimes m\, n^2}},
\end{equation}
The two relative twists $\sigma_{g_A^{-1}g_B}$ and $\sigma_{g_B^{-1}g_C}$ have conformal dimension $\Delta_a^{(3)}$, whereas $\sigma_{g_C^{-1}}$ has conformal dimension $\Delta_{n,m}^{(3)}$. Under the doubling trick, a bulk twist of dimension \(\Delta\) is represented by two chiral twists, each of weight \(h=\Delta/2\), carrying mutually inverse replica permutations. The correlator therefore takes the form
\begin{equation}
	\begin{aligned}
	&\,	\left\langle
 \sigma_{g_A^{-1}g_B}(b_1)
 \sigma_{g_B^{-1}g_C}(b_2)
 \sigma_{g_C^{-1}}(b_3)
 \right\rangle_{\mathrm{BCFT}^{\otimes m\, n^2}}\\
 =&\,\left\langle
  \sigma_{g_C}(-b_3)
  \sigma_{g_C^{-1}g_B}(-b_2)
  \sigma_{g_B^{-1} g_A}(-b_1)
  \sigma_{g_A^{-1}g_B}({b_1})
 \sigma_{g_B^{-1}g_C}({b_2})
 \sigma_{g_C^{-1}}({b_3})
 \right\rangle_{\mathrm{CFT}^{\otimes m\, n^2}}.
	\end{aligned}
\end{equation}

\begin{figure}[t]
 \centering
 \includegraphics[width=.92\linewidth]{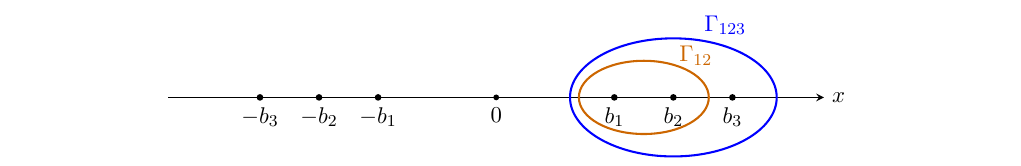}
 \caption{Monodromy contours for the doubled six-point function in the nested bulk-OPE
channel \eqref{OPE channel adj -phase 1}.
 }
 \label{fig:adjacent-channel}
\end{figure}

\paragraph{Phase \uppercase\expandafter{\romannumeral 1}.}
For adjacent phase I shown in panel (a) of
Fig.~\ref{fig:adjacent-webs}, the brane-web topology suggests the following nested bulk OPE channel. The two relative twists first fuse into \(\sigma_{g_A^{-1}g_C}\), which then fuses with \(\sigma_{g_C^{-1}}\) into \(\sigma_{g_A^{-1}}\), i.e.
\begin{equation}\label{OPE channel adj -phase 1}
	\left(\sigma_{g_A^{-1}g_B} \times \sigma_{g_B^{-1}g_C}\rightarrow \sigma_{g_A^{-1}g_C}\right) \times \sigma_{g_C^{-1}}\rightarrow \sigma_{g_A^{-1}},
\end{equation}
The contribution of this channel takes the form
\begin{equation}\label{adj-1-conformal blcok}
	\begin{aligned}
		&\,\left\langle
  \sigma_{g_C}(-b_3)
  \sigma_{g_C^{-1}g_B}(-b_2)
  \sigma_{g_B^{-1} g_A}(-b_1)
  \sigma_{g_A^{-1}g_B}({b_1})
 \sigma_{g_B^{-1}g_C}({b_2})
 \sigma_{g_C^{-1}}({b_3})
 \right\rangle_{\mathrm{CFT}^{\otimes m\, n^2}}\\
 =&\, \mathcal{C}_{a}^{\left(3\right)} \, \widetilde{\mathcal{C}}_{n,m,a}^{\left(3\right)}\,\mathcal{A}_{n,m}^{\left(3\right)}\,\mathcal{F}_{\text{I}}\left(b_i,\epsilon_{n,m},\epsilon_{a}\right).
	\end{aligned}
\end{equation}
Here, \(\mathcal C_a^{(3)}\) and \(\widetilde{\mathcal C}_{n,m,a}^{(3)}\) are the OPE coefficients associated with the first and second fusion steps in Eq.~\eqref{OPE channel adj -phase 1}, respectively. We use the following OPE data \cite{Gadde:2022cqi,Gadde:2023zzj,Yuan:2024yfg,Dutta:2019gen,Harper:2024ker}:
\begin{equation}\label{two C}
	\lim_{n\rightarrow 1}\frac{1}{1-n}\frac{1}{n^{q-2}}\log \mathcal{C}_a^{\left(q\right)} =c\log\left(\frac{2}{\sqrt{3}}\right),\quad \widetilde{\mathcal{C}}_{n,m,a}^{\left(q\right)}=\left(2m\right)^{-\Delta_a^{\left(q\right)}}.
\end{equation}
The coefficient \(\mathcal A_{n,m}^{(3)}\) is the BCFT one-point coefficient of the final twist $\sigma_{g_A^{-1}}$. As reviewed in Sec.~\ref{Sec.Ref replica con}, the permutation \(g_A^{-1}\) consists of \(n^{q-1}\) disjoint \(m\)-cycles, each contributing a boundary-entropy factor \(g_b^{1-m}\) \cite{Cardy:2004hm,Sully:2020pza,Calabrese:2004eu}. Hence,
\begin{equation}\label{eq:reflected-one-point-coefficient}
 \mathcal{A}_{n,m}^{(q)}
 = \left(g_b^{1-m}\right)^{n^{q-1}}
 = g_b^{n^{q-1}(1-m)}.
\end{equation}
We compute \(\mathcal F_{\mathrm I}\) using the perturbative framework of Sec.~\ref{sec Perturbative framework}. The projective stress tensor \eqref{eq:bcft-paired-stress-tensor} becomes
\begin{equation}\label{stress tensor adj}
	\begin{aligned}
		T\left(z\right)=&\,\sum_{i=1,2}\left(\frac{\epsilon_a}{\left(z-b_i\right)^2}+\frac{\epsilon_a}{\left(z+b_i\right)^2}+\frac{C_i}{z-b_i}-\frac{C_i}{z+b_i}\right)\\
		&\,+\frac{\epsilon_{n,m}}{\left(z-b_3\right)^2}+\frac{\epsilon_{n,m}}{\left(z+b_3\right)^2}+\frac{C_3}{z-b_3}-\frac{C_3}{z+b_3}.
	\end{aligned}
\end{equation}
Expanding the Ward identity \eqref{eq:bcft-paired-ward} in \(\epsilon_a\) and \(\epsilon_{n,m}\) gives
\begin{equation}\label{Ward pertur adj}
 \sum_{i=1}^{3} b_i C_i^{\left(1,0\right)}+2\epsilon_a=0,\quad \sum_{i=1}^{3} b_i C_i^{\left(0,1\right)}+\epsilon_{n,m}=0.
\end{equation}
As \(\epsilon_a\to0\) (equivalently, \(n\to1\)), the twist operators at \(\pm b_1\) and \(\pm b_2\) reduce to the identity, so the conformal block becomes independent of \(b_1\) and \(b_2\). Consequently,
$C_1=C_2=0$ at zeroth order in $\epsilon_a$, i.e.
\begin{equation}\label{C1 C2 01 adj}
	C_1^{\left(0,0\right)}=C_1^{\left(0,1\right)}=0,\quad C_2^{\left(0,0\right)}=C_2^{\left(0,1\right)}=0.
\end{equation}
Substituting the above equation into Eq.~\eqref{Ward pertur adj},
we obtain
\begin{equation}\label{C3 01 adj}
	 C_3^{\left(0,1\right)}=-\frac{\epsilon_{n,m}}{b_3}.
\end{equation}
Using Eqs.~\eqref{C1 C2 01 adj} and \eqref{C3 01 adj}, we obtain the following stress-tensor contributions:
\begin{equation}\label{Taylor expansion str adj}
	\begin{aligned}
	 T^{\left(0,1\right)}=&\,\frac{4 b_3^2 \epsilon_{n,m}}{\left(z^2-b_3^2\right)^2},\\
	T^{\left(1,0\right)}=&\,\sum_{i=1,2}\left(\frac{\epsilon_a}{\left(z-b_i\right)^2}+\frac{\epsilon_a}{\left(z+b_i\right)^2}\right)+\sum_{i=1}^{3}\left(\frac{C_i^{\left(1,0\right)}}{z-b_i}-\frac{C_i^{\left(1,0\right)}}{z+b_i}\right),
	\end{aligned}
\end{equation}
The monodromy contours for the nested OPE channel
\eqref{OPE channel adj -phase 1} are shown in
Fig.~\ref{fig:adjacent-channel}.
Using Eq.~\eqref{trace mono matrix 10 01} with the stress-tensor
expansion \eqref{Taylor expansion str adj}, we obtain the
$(0,1)$- and $(1,0)$-order monodromy matrices for
the contour $\Gamma_{12}$:
\begin{equation}\label{Gamma12 adj 01 10}
    M^{\left(0,1\right)}\left(\Gamma_{12}\right)=0,\quad
    M^{\left(1,0\right)}\left(\Gamma_{12}\right)=
    2\pi i\sum_{i=1}^{2}\begin{pmatrix}
        b_iC_i^{\left(1,0\right)}+\epsilon_a\,
        &
        -C_i^{\left(1,0\right)}\,
        \\[2mm]
        b_i^2C_i^{\left(1,0\right)}+2\epsilon_a b_i\,
        &
        -b_iC_i^{\left(1,0\right)}-\epsilon_a\,
    \end{pmatrix},
\end{equation}
Substituting Eq.~\eqref{Gamma12 adj 01 10} into
Eq.~\eqref{ep ea constraint}, we find that only the determinant condition at order \(\epsilon_a^2\) yields a nontrivial monodromy constraint; the other two conditions are automatically satisfied:
\begin{equation}\label{Gamma12 adj moni con}
    \left[2\epsilon_a-(b_2-b_1)C_1^{(1,0)}\right]
    \left[2\epsilon_a+(b_2-b_1)C_2^{(1,0)}\right]
    =\epsilon_a^2.
\end{equation}
For the outer contour \(\Gamma_{123}\), we similarly obtain
\begin{equation}\label{Gamma123 adj 01 10}
	\begin{aligned}
		 M^{\left(0,1\right)}\left(\Gamma_{123}\right)=&\,2\pi i\epsilon_{n,m}\begin{pmatrix}
        0\,
        &
        b_3^{-1}\,
        \\[2mm]
        b_3\,
        &
        0\,
    \end{pmatrix},\\
	M^{\left(1,0\right)}\left(\Gamma_{123}\right)=&\,
    2\pi i\begin{pmatrix}
        0\,
        &
        -\sum_{i=1}^{3}C_i^{\left(1,0\right)}\,
        \\[2mm]
        \sum_{i=1}^{3}\left(b_i^2C_i^{\left(1,0\right)}\right)+2\epsilon_a \left(b_1+b_2\right)\,
        &
        0\,
    \end{pmatrix}.
	\end{aligned}
\end{equation}
Similarly, substituting Eq.~\eqref{Gamma123 adj 01 10} into
Eq.~\eqref{ep enm constraint}, we find that only the trace condition at order \(\epsilon_a\epsilon_{n,m}\) yields a nontrivial monodromy constraint; the determinant condition is automatically satisfied:
\begin{equation}\label{Gamma123 adj moni con}
    (b_3^2-b_1^2)C_1^{(1,0)}
    +(b_3^2-b_2^2)C_2^{(1,0)}
    =2\epsilon_a(b_1+b_2).
\end{equation}
Solving Eqs.~\eqref{Ward pertur adj}, \eqref{Gamma12 adj moni con} and \eqref{Gamma123 adj moni con} gives two branches
\begin{equation}\label{Ci 1,0 adj 1}
    \begin{aligned}
        C_1^{(1,0)}
        &=\frac{\epsilon_a}{b_2-b_1}
        \left(
            2\mp \sqrt{\frac{b_3^2-b_2^2}{b_3^2-b_1^2}}
        \right),\\[2mm]
        C_2^{(1,0)}
        &=\frac{\epsilon_a}{b_2-b_1}
        \left(\pm
            \sqrt{\frac{b_3^2-b_1^2}{b_3^2-b_2^2}}-2
        \right),\\[2mm]
        C_3^{(1,0)}
        &=\mp \frac{\epsilon_a(b_3^2+b_1b_2)}
        {b_3\sqrt{(b_3^2-b_1^2)(b_3^2-b_2^2)}}.
    \end{aligned}
\end{equation}
The upper and lower signs correspond to the first and second branches, respectively. Integrating the accessory-parameter relation \eqref{eq:bcft-paired-accessory} using Eqs.~\eqref{C3 01 adj} and \eqref{Ci 1,0 adj 1} yields
\begin{equation}\label{conformal block undet constant}
  \mathcal{F}_{\text{I}}\left(b_i,\epsilon_{n,m},\epsilon_{a}\right)=\mathcal{N}_{\text{I}}\, b_3^{-\frac{c}{3}\epsilon_{n,m}}\times \left[\frac{b_2-b_1}{b_3}\left(b_3^2-b_1 b_2\pm \sqrt{\left(b_3^2-b_1^2\right)\left(b_3^2-b_2^2\right)}\right)\right]^{-\frac{c}{3}\epsilon_{a}}.
\end{equation}
For each branch, \(\mathcal N_I\) denotes a position-independent normalization factor.
Here we have omitted the contributions from $C_i^{(1,1)}$
and higher orders, since they do not contribute to the
reflected multi-entropy in the ordered replica limits.
We use the same truncation in all subsequent perturbative monodromy calculations.
Both the branch and its normalization are determined by the standard OPE asymptotics. In the nested limit \(b_2-b_1\ll b_3-b_1\ll b_1\), the conformal block must behave as
\begin{equation}\label{limit behavior adj 1}
    \mathcal{F}_I
    \sim
    \left(\frac{\epsilon}{b_2-b_1}\right)^{\frac{c}{3}\epsilon_a}
    \left(\frac{\epsilon}{b_3-b_1}\right)^{\frac{c}{3}\epsilon_a}
    \left(\frac{\epsilon}{2b_3}\right)^{\frac{c}{3}\epsilon_{n,m}}.
\end{equation}
However, the lower-sign solution in Eq.~\eqref{conformal block undet constant} gives
\begin{equation}
    \mathcal F_I
\sim
\mathcal N_I\,4^{\frac c3\epsilon_a}
b_3^{-\frac c3\epsilon_{n,m}}
(b_2-b_1)^{-c\epsilon_a}
(b_3-b_1)^{\frac c3\epsilon_a},
\end{equation}
which is incompatible with Eq.~\eqref{limit behavior adj 1} for any position-independent choice of \(\mathcal N_I\). We therefore select the upper-sign solution\footnote{Throughout this paper, we select the branches of the solutions obtained by the monodromy method that are compatible with the OPE asymptotics in the corresponding channels.}. Matching its asymptotic behavior to Eq.~\eqref{limit behavior adj 1} fixes the normalization to
\begin{equation}\label{NI}
    \mathcal{N}_I
    =\left(\frac{\epsilon}{2}\right)^{\frac{c}{3}\epsilon_{n,m}}
     \left(2\epsilon\right)^{\frac{2c}{3}\epsilon_a}.
\end{equation}
Using this normalization in Eq.~\eqref{adj-1-conformal blcok} and taking the replica limits in Eq.~\eqref{SR3}, we obtain
\begin{equation}\label{boundary phase adj 1}
		S_{R,\text{I}}^{\left(3\right)}\left(A:B:C\right)
		=\frac{c}{3}\log\left[
 \frac{4({b_2}-{b_1})}{3\sqrt3{b_3}\epsilon^2}
 \left(b_3^2-b_1b_2+\sqrt{(b_3^2-b_1^2)(b_3^2-b_2^2)}\right)
 \right],
\end{equation}
in agreement with the bulk result in Eq.~\eqref{bulk phase adj 1}.

\paragraph{Phase \uppercase\expandafter{\romannumeral 2}.} For phase \uppercase\expandafter{\romannumeral 2}, shown in panel (b) of
Fig.~\ref{fig:adjacent-webs}, the BCFT three-point function \eqref{BCFT 3point adj} factorizes into a two-point function and a one-point function, i.e.
\begin{equation}\label{adj three fator 1 2}
  \begin{aligned}
     &\,\left\langle
 \sigma_{g_A^{-1}g_B}(b_1)
 \sigma_{g_B^{-1}g_C}(b_2)
 \sigma_{g_C^{-1}}(b_3)
 \right\rangle_{\mathrm{BCFT}^{\otimes m\, n^2}}\\
 =&\,\left\langle
 \sigma_{g_A^{-1}g_B}(b_1)
 \sigma_{g_B^{-1}g_C}(b_2)
 \right\rangle_{\mathrm{BCFT}^{\otimes m\, n^2}}\times \left\langle
 \sigma_{g_C^{-1}}(b_3)
 \right\rangle_{\mathrm{BCFT}^{\otimes m\, n^2}}.
  \end{aligned}
\end{equation}
Adapting the BCFT two-point function of Ref.~\cite{Basu:2026yir} to the relative twists considered here, we obtain
\begin{equation}\label{two point adj phase 1}
  \begin{aligned}
    \left\langle
 \sigma_{g_A^{-1}g_B}(b_1)
 \sigma_{g_B^{-1}g_C}(b_2)
 \right\rangle_{\mathrm{BCFT}^{\otimes m\, n^2}}=\left(\frac{\epsilon}{b_2-b_1}\right)^{2\Delta_a^{\left(3\right)}}\,\mathcal{A}_a^{\left(3\right)}\,\mathcal{C}_a^{\left(3\right)}\left(\frac{\sqrt{b_2}+\sqrt{b_1}}{2\left(\sqrt{b_2}-\sqrt{b_1}\right)}\right)^{-\Delta_a^{\left(3\right)}},
  \end{aligned}
\end{equation}
where $\mathcal{C}_a^{\left(3\right)}$ is given by Eq.~\eqref{two C}. For general \(q\), the fused relative twist $\sigma_{g_A^{-1}g_C}$ consists of \(2n^{q-2}\) disjoint \(n\)-cycles. Its one-point coefficient is therefore
\begin{equation}\label{Aa parameter}
  \mathcal{A}_a^{(q)}
  = \left(g_b^{1-n}\right)^{2n^{q-2}}
  = g_b^{2n^{q-2}(1-n)}.
\end{equation}
The one-point function in Eq.~\eqref{adj three fator 1 2} reads
\begin{equation}\label{one point adj phase 1}
  \left\langle
 \sigma_{g_C^{-1}}(b_3)
 \right\rangle_{\mathrm{BCFT}^{\otimes m\, n^2}}=\left(\frac{\epsilon}{2b_3}\right)^{\Delta_{n,m}^{\left(3\right)}}\mathcal{A}_{n,m}^{(3)},
\end{equation}
where $\mathcal{A}_{n,m}^{(3)}$ is given by Eq.~\eqref{eq:reflected-one-point-coefficient}.
Substituting Eqs.~\eqref{two point adj phase 1}, \eqref{one point adj phase 1} and \eqref{adj three fator 1 2} into Eq.~\eqref{SR3} gives
\begin{equation}\label{boundary phase adj 2}
		S_{R,\text{II}}^{\left(3\right)}\left(A:B:C\right)=\frac{c}{3}\log\left[\frac{4\left(b_2-b_1\right)^2}{3\sqrt{3}\epsilon^2}\frac{\sqrt{b_2}+\sqrt{b_1}}{\sqrt{b_2}-\sqrt{b_1}}\right]+2\log g_b,
\end{equation}
in agreement with the bulk result in Eq.~\eqref{bulk phase adj 2}.

\paragraph{Phase \uppercase\expandafter{\romannumeral 3}.}
For phase III, shown in Fig.~\ref{fig:adjacent-webs}(c), the corresponding nested bulk OPE channel is
\begin{equation}\label{OPE channel adj -phase 3}
	\sigma_{g_A^{-1}g_B}\times\left(\sigma_{g_B^{-1}g_C} \times \sigma_{g_C^{-1}}\rightarrow \sigma_{g_B^{-1}}\right) \rightarrow \sigma_{g_A^{-1}},
\end{equation}
The contribution of this channel takes the form
\begin{equation}\label{adj-3-conformal blcok}
	\begin{aligned}
		&\,\left\langle
  \sigma_{g_C}(-b_3)
  \sigma_{g_C^{-1}g_B}(-b_2)
  \sigma_{g_B^{-1} g_A}(-b_1)
  \sigma_{g_A^{-1}g_B}({b_1})
 \sigma_{g_B^{-1}g_C}({b_2})
 \sigma_{g_C^{-1}}({b_3})
 \right\rangle_{\mathrm{CFT}^{\otimes m\, n^2}}\\
 =&\, \left(\widetilde{\mathcal{C}}_{n,m,a}^{\left(3\right)}\right)^2 \,\mathcal{A}_{n,m}^{\left(3\right)}\,\mathcal{F}_{\text{III}}\left(b_i,\epsilon_{n,m},\epsilon_{a}\right).
	\end{aligned}
\end{equation}
The normalized block is given in Eq.~\eqref{conformal block adj phase 3}, with its derivation presented in Appendix~\ref{appendix adj phase 3 conformal}. Substituting it into Eq.~\eqref{adj-3-conformal blcok} and taking the replica limits yields
\begin{equation}\label{boundary phase adj 3}
    S_{R,\mathrm{III}}^{(3)}(A:B:C)
    =\frac{c}{3}\log\left[
        \frac{(b_3^2-b_1^2)(b_3^2-b_2^2)}
        {b_3^2\epsilon^2}
    \right],
\end{equation}
in agreement with the bulk result in Eq.~\eqref{bulk phase adj 3}.

\paragraph{Phase \uppercase\expandafter{\romannumeral 4}.} For phase \uppercase\expandafter{\romannumeral 4}, shown in panel (d) of
Fig.~\ref{fig:adjacent-webs}, the BCFT three-point function \eqref{BCFT 3point adj} factorizes into three one-point functions, i.e.
\begin{equation}\label{eq:adjacent-phase-iv-factorization}
  \begin{aligned}
     &\,\left\langle
 \sigma_{g_A^{-1}g_B}(b_1)
 \sigma_{g_B^{-1}g_C}(b_2)
 \sigma_{g_C^{-1}}(b_3)
 \right\rangle_{\mathrm{BCFT}^{\otimes m\, n^2}}\\
 =&\,\left\langle
 \sigma_{g_A^{-1}g_B}(b_1)
 \right\rangle_{\mathrm{BCFT}^{\otimes m\, n^2}}\times \left\langle
 \sigma_{g_B^{-1}g_C}(b_2)
 \right\rangle_{\mathrm{BCFT}^{\otimes m\, n^2}}\times \left\langle
 \sigma_{g_C^{-1}}(b_3)
 \right\rangle_{\mathrm{BCFT}^{\otimes m\, n^2}}\\
 =&\left(\frac{\epsilon}{2b_1}\right)^{\Delta_{a}^{\left(3\right)}}\mathcal{A}_{a}^{(3)}\times\left(\frac{\epsilon}{2b_2}\right)^{\Delta_{a}^{\left(3\right)}}\mathcal{A}_{a}^{(3)}\times\left(\frac{\epsilon}{2b_3}\right)^{\Delta_{n,m}^{\left(3\right)}}\mathcal{A}_{n,m}^{(3)},
  \end{aligned}
\end{equation}
where we have used Eq.~\eqref{one point adj phase 1}.
Substituting into Eq.~\eqref{SR3} gives
\begin{equation}
	\begin{aligned}\label{boundary phase adj 4}
		S_{R,\text{\uppercase\expandafter{\romannumeral 4}}}^{\left(3\right)}\left(A:B:C\right)=\frac{c}{3}\log\left(\frac{4b_1b_2}{\epsilon^2}\right)+4\log g_b.
	\end{aligned}
\end{equation}

\paragraph{Phase \uppercase\expandafter{\romannumeral 5}.} For phase \uppercase\expandafter{\romannumeral 5}, shown in panel (e) of
Fig.~\ref{fig:adjacent-webs}, the BCFT three-point function \eqref{BCFT 3point adj} factorizes into a two-point function and a one-point function, i.e.
\begin{equation}\label{eq:adjacent-phase-v-factorization}
  \begin{aligned}
     &\,\left\langle
 \sigma_{g_A^{-1}g_B}(b_1)
 \sigma_{g_B^{-1}g_C}(b_2)
 \sigma_{g_C^{-1}}(b_3)
 \right\rangle_{\mathrm{BCFT}^{\otimes m\, n^2}}\\
 =&\,\left\langle
 \sigma_{g_A^{-1}g_B}(b_1)
 \right\rangle_{\mathrm{BCFT}^{\otimes m\, n^2}}\times \left\langle\sigma_{g_B^{-1}g_C}(b_2)
 \sigma_{g_C^{-1}}(b_3)
 \right\rangle_{\mathrm{BCFT}^{\otimes m\, n^2}}\\
 =&\, \left(\frac{\epsilon}{2b_1}\right)^{\Delta_{a}^{\left(3\right)}}\mathcal{A}_{a}^{(3)}\times \left\langle\sigma_{g_B^{-1}g_C}(b_2)
 \sigma_{g_C^{-1}}(b_3)
 \right\rangle_{\mathrm{BCFT}^{\otimes m\, n^2}}.
  \end{aligned}
\end{equation}
To determine the two-point function in
Eq.~\eqref{eq:adjacent-phase-v-factorization}, we first take
\(b_2\to b_3\) at fixed \(b_1,b_3\) in the phase-III
correlator. The twists at \(b_2\) and \(b_3\) fuse into
\(\sigma_{g_B^{-1}}\), giving
\begin{equation}
\begin{aligned}
    &\left\langle
    \sigma_{g_A^{-1}g_B}(b_1)
    \sigma_{g_B^{-1}g_C}(b_2)
    \sigma_{g_C^{-1}}(b_3)
    \right\rangle_{\mathrm{BCFT}^{\otimes mn^2}}
    \\
    &\sim
    \widetilde{\mathcal C}_{n,m,a}^{(3)}
    \left(\frac{\epsilon}{b_3-b_2}\right)^{\Delta_a^{(3)}}
    \left\langle
    \sigma_{g_A^{-1}g_B}(b_1)
    \sigma_{g_B^{-1}}(b_3)
    \right\rangle_{\mathrm{BCFT}^{\otimes mn^2}}.
\end{aligned}
\end{equation}
Matching this OPE limit to the phase-III expression
\eqref{adj-3-conformal blcok}, with the normalized block
\eqref{conformal block adj phase 3}, gives
\begin{equation}
    \left\langle
    \sigma_{g_A^{-1}g_B}(b_1)
    \sigma_{g_B^{-1}}(b_3)
    \right\rangle_{\mathrm{BCFT}^{\otimes mn^2}}=
    \widetilde{\mathcal C}_{n,m,a}^{(3)}
    \mathcal A_{n,m}^{(3)}
    \left(\frac{\epsilon}{2b_3}\right)^{\Delta_{n,m}^{(3)}}
    \left(\frac{2\epsilon b_3}{b_3^2-b_1^2}\right)^{\Delta_a^{(3)}}.
\end{equation}
Relabeling the replica permutations and replacing
\(b_1\) with \(b_2\) then gives the two-point function
required in Eq.~\eqref{eq:adjacent-phase-v-factorization}:
\begin{equation}\label{two point function b2 b3}
    \left\langle
    \sigma_{g_B^{-1}g_C}(b_2)
    \sigma_{g_C^{-1}}(b_3)
    \right\rangle_{\mathrm{BCFT}^{\otimes mn^2}}=
    \widetilde{\mathcal C}_{n,m,a}^{(3)}
    \mathcal A_{n,m}^{(3)}
    \left(\frac{\epsilon}{2b_3}\right)^{\Delta_{n,m}^{(3)}}
    \left(\frac{2\epsilon b_3}{b_3^2-b_2^2}\right)^{\Delta_a^{(3)}}.
\end{equation}
Substituting Eqs.~\eqref{eq:adjacent-phase-v-factorization} and
\eqref{two point function b2 b3}
into Eq.~\eqref{SR3} gives
\begin{equation}\label{boundary phase adj 5}
    S_{R,\mathrm{\uppercase\expandafter{\romannumeral 5}}}^{(3)}(A:B:C)
    =\frac{c}{3}\log\left(\frac{2b_1}{\epsilon}\right)
    +2\log g_b
    +\frac{c}{3}\log\left(
        \frac{b_3^2-b_2^2}{b_3\epsilon}
    \right),
\end{equation}
in agreement with the bulk result in Eq.~\eqref{bulk phase adj 5}.

\subsection{Disjoint subsystems}\label{sec dis field}

For the configuration of three disjoint regions given by Eq.~\eqref{eq:separated-intervals}, the replicated partition function in Eq.~\eqref{SR3} can be expressed as a four-point function of twist operators in the BCFT
\begin{equation}\label{BCFT 4point disjoint}
	Z_{n^2,m}^{\left(3\right)}=\left\langle
 \sigma_{g_A^{-1}}(b_1) \sigma_{g_B}(b_2)
 \sigma_{g_B^{-1}}(b_3)
 \sigma_{g_C}(b_4)
 \right\rangle_{\mathrm{BCFT}^{\otimes m\, n^2}},
\end{equation}
Using the standard BCFT doubling trick \cite{Cardy:1991tv,McAvity:1995zd,Sully:2020pza} gives
\begin{equation}
	\begin{aligned}
	&\,	\left\langle
 \sigma_{g_A^{-1}}(b_1) \sigma_{g_B}(b_2)
 \sigma_{g_B^{-1}}(b_3)
 \sigma_{g_C}(b_4)
 \right\rangle_{\mathrm{BCFT}^{\otimes m\, n^2}}\\
 =&\,\left\langle
 \sigma_{g_C^{-1}}(-b_4) \sigma_{g_B}(-b_3)
 \sigma_{g_B^{-1}}(-b_2)\sigma_{g_A}(-b_1)
 \sigma_{g_A^{-1}}(b_1) \sigma_{g_B}(b_2)
 \sigma_{g_B^{-1}}(b_3)
 \sigma_{g_C}(b_4)
 \right\rangle_{\mathrm{CFT}^{\otimes m\, n^2}}
	\end{aligned}
\end{equation}

\paragraph{Phase \uppercase\expandafter{\romannumeral 1}.}
For phase I, shown in Fig.~\ref{fig:separated-webs}(a),
the corresponding nested bulk OPE channel is
\begin{equation}\label{eq:disjoint-phase-1-ope-channel}
    \left(
        \sigma_{g_A^{-1}}\times\sigma_{g_B}
        \rightarrow\sigma_{g_A^{-1}g_B}
    \right)
    \times
    \left(
        \sigma_{g_B^{-1}}\times\sigma_{g_C}
        \rightarrow\sigma_{g_B^{-1}g_C}
    \right)
    \rightarrow\sigma_{g_A^{-1}g_C}.
\end{equation}
The contribution of this channel takes the form
\begin{equation}\label{disjoint-1-conformal blcok}
    \begin{aligned}
        &\,\left\langle
        \sigma_{g_C^{-1}}(-b_4)
        \sigma_{g_B}(-b_3)
        \sigma_{g_B^{-1}}(-b_2)
        \sigma_{g_A}(-b_1)
        \sigma_{g_A^{-1}}(b_1)
        \sigma_{g_B}(b_2)
        \sigma_{g_B^{-1}}(b_3)
        \sigma_{g_C}(b_4)
        \right\rangle_{\mathrm{CFT}^{\otimes mn^2}}
        \\
        &\,=
        \mathcal C_a^{(3)}
        \left(\widetilde{\mathcal C}_{n,m,a}^{(3)}\right)^2
        \mathcal A_a^{(3)}
        \mathcal F_{\mathrm I}
        \left(b_i,\epsilon_{n,m},\epsilon_a\right),
    \end{aligned}
\end{equation}
where the OPE coefficients are specified in Eq.~\eqref{two C},
and the one-point coefficient $\mathcal A_a^{(3)}$
is given by Eq.~\eqref{Aa parameter}.

We compute $\mathcal F_{\mathrm I}$ with the monodromy contours $\Gamma_{12}$, $\Gamma_{34}$ and $\Gamma_{1234}$ shown in Fig.~\ref{fig:disjoint-phase-i-contours}. The pair contours $\Gamma_{12}$ and $\Gamma_{34}$ fix the $(0,1)$-order accessory parameters,
\begin{equation}\label{eq:disjoint-C01-main}
C_1^{(0,1)}=-C_2^{(0,1)}=\frac{2\epsilon_{n,m}}{b_2-b_1},\qquad
C_3^{(0,1)}=-C_4^{(0,1)}=\frac{2\epsilon_{n,m}}{b_4-b_3}.
\end{equation}
At order $(1,0)$, the Ward identity \eqref{eq:bcft-paired-ward} and the monodromy conditions on the three contours give
\begin{equation}\label{eq:disjoint-phase-i-constraints-main}
\begin{aligned}
&\sum_{i=1}^{4}b_iC_i^{(1,0)}=0,\qquad
C_1^{(1,0)}C_2^{(1,0)}=-\frac{\epsilon_a^2}{(b_2-b_1)^2},\qquad
C_3^{(1,0)}C_4^{(1,0)}=-\frac{\epsilon_a^2}{(b_4-b_3)^2},\\
&-\left(\sum_{i=1}^{4}C_i^{(1,0)}\right)\left(\sum_{i=1}^{4}b_i^2C_i^{(1,0)}\right)=\epsilon_a^2.
\end{aligned}
\end{equation}
The monodromy matrices and the derivation of these constraints are given in Appendix~\ref{sec disjoint 1}. The constraints admit a solution expressed in terms of the phase-I brane-web length.
Following the approach of Ref.~\cite{Basu:2026yir},
we write
\begin{equation}\label{Ci 10 L tot derivative}
    C_i^{(1,0)}
    =-\epsilon_a
    \frac{d\mathcal L_{\text{tot-I}}}{db_i},
    \qquad i=1,\ldots,4,
\end{equation}
where $\mathcal L_{\text{tot-I}}$ is given by
Eq.~\eqref{minimal web in phase I}.
We verify this representation by using the geometric
conditions $Q_1(\pone,\ptwo)=Q_2(\pone,\ptwo)=0$, with $Q_1$ and $Q_2$
defined in Eqs.~\eqref{Q1 definition} and \eqref{Q2 definition},
respectively. Differentiating the web length with respect to
the auxiliary endpoints gives
\begin{equation}\label{eq:disjoint-web-stationarity}
    \begin{aligned}
        \frac{\partial\mathcal L_{\text{tot-I}}}{\partial \pone}
        &=
        \frac{Q_1(\pone,\ptwo)}
        {(\ptwo-\pone)(\pone-b_1)(\pone-b_2)}
        =0,
        \\[3pt]
        \frac{\partial\mathcal L_{\text{tot-I}}}{\partial \ptwo}
        &=
        -\frac{Q_2(\pone,\ptwo)}
        {(\ptwo-\pone)(\ptwo-b_3)(\ptwo-b_4)}
        =0.
    \end{aligned}
\end{equation}
Since the web length is stationary with respect to the auxiliary endpoints, its total derivatives with respect to \(b_i\) equal the corresponding partial derivatives at fixed \(\pone\) and \(\ptwo\):
\begin{equation}
    \frac{d\mathcal{L}_{\text{tot-I}}}{db_i}
    =
    \frac{\partial\mathcal{L}_{\text{tot-I}}}{\partial b_i}
   .
\end{equation}
Equation~\eqref{Ci 10 L tot derivative} therefore yields
\begin{equation}\label{eq:disjoint-accessory-explicit}
    \begin{aligned}
        \frac{C_1^{(1,0)}}{\epsilon_a}
        &=
        \frac{1}{b_2-b_1}-\frac{1}{\pone-b_1},
        &
        \frac{C_2^{(1,0)}}{\epsilon_a}
        &=
        -\frac{1}{b_2-b_1}+\frac{1}{b_2-\pone},
        \\[4pt]
        \frac{C_3^{(1,0)}}{\epsilon_a}
        &=
        \frac{1}{b_4-b_3}-\frac{1}{\ptwo-b_3},
        &
        \frac{C_4^{(1,0)}}{\epsilon_a}
        &=
        -\frac{1}{b_4-b_3}+\frac{1}{b_4-\ptwo}.
    \end{aligned}
\end{equation}
These expressions satisfy the $(1,0)$-order constraints
\eqref{eq:disjoint-phase-i-constraints-main}:
\begin{equation}\label{eq:disjoint-accessory-check}
    \begin{aligned}
        \sum_{i=1}^{4}b_iC_i^{(1,0)}
        &=
        \frac{\epsilon_a}{\ptwo-\pone}
        \left[
            \frac{\pone\,Q_1(\pone,\ptwo)}{(\pone-b_1)(\pone-b_2)}
            -
            \frac{\ptwo\,Q_2(\pone,\ptwo)}{(\ptwo-b_3)(\ptwo-b_4)}
        \right]
        =0,
        \\[6pt]
        C_1^{(1,0)}C_2^{(1,0)}
        &=-\frac{\epsilon_a^2}{(b_2-b_1)^2},
        \qquad
        C_3^{(1,0)}C_4^{(1,0)}
        =-\frac{\epsilon_a^2}{(b_4-b_3)^2},
        \\[6pt]
        -\left(\sum_{i=1}^{4}C_i^{(1,0)}\right)
        \left(\sum_{i=1}^{4}b_i^2C_i^{(1,0)}\right)
        &=\epsilon_a^2.
    \end{aligned}
\end{equation}
Here we have used $Q_1(\pone,\ptwo)=Q_2(\pone,\ptwo)=0$;
the last relation also uses the Ward identity
verified in the first line.
Using Eq.~\eqref{Ci 10 L tot derivative} and the \((0,1)\)-order solution \eqref{eq:disjoint-C01-main}, we integrate the accessory-parameter relation \eqref{eq:bcft-paired-accessory} to obtain
\begin{equation}\label{eq:disjoint-conformal-block}
    \mathcal F_{\mathrm I}
    \left(b_i,\epsilon_{n,m},\epsilon_a\right)
    =
    \mathcal N_{\mathrm I}
    \left[(b_2-b_1)(b_4-b_3)\right]^{
        -\frac{2c}{3}\epsilon_{n,m}}
    \exp\!\left[
        -\frac{c}{3}\epsilon_a\mathcal L_{\text{tot-I}}
    \right].
\end{equation}
We fix $\mathcal N_{\mathrm I}$ in the simultaneous
OPE limit $b_2\to b_1$ and $b_4\to b_3$,
with $b_1$ and $b_3$ held fixed.
The two pairs of external twists fuse into
$\sigma_{g_A^{-1}g_B}$ and $\sigma_{g_B^{-1}g_C}$,
respectively, so the conformal block behaves as
\begin{equation}\label{eq:disjoint-block-ope-limit}
    \begin{aligned}
        \mathcal F_{\mathrm I}
        \sim{}
        \left[
            \frac{(b_2-b_1)(b_4-b_3)}{\epsilon^2}
        \right]^{\frac{c}{3}
            (\epsilon_a-2\epsilon_{n,m})}\times
        \left(\frac{\epsilon}{b_3-b_1}\right)^{
            \frac{2c}{3}\epsilon_a}
        \left[
            \frac{\sqrt{b_3}+\sqrt{b_1}}
            {2(\sqrt{b_3}-\sqrt{b_1})}
        \right]^{-\frac{c}{3}\epsilon_a}.
    \end{aligned}
\end{equation}
The product of the last two factors gives the position-dependent part of the fused two-point function in Eq.~\eqref{two point adj phase 1}.
On the geometric branch,
$Q_1(\pone,\ptwo)=Q_2(\pone,\ptwo)=0$ implies
\begin{equation}
    \pone=\frac{b_1+b_2}{2}
    +O\!\left((b_2-b_1)^2\right),
    \qquad
    \ptwo=\frac{b_3+b_4}{2}
    +O\!\left((b_4-b_3)^2\right).
\end{equation}
Substituting these expansions into
Eq.~\eqref{minimal web in phase I} gives
\begin{equation}\label{eq:disjoint-web-ope-limit}
    \mathcal L_{\text{tot-I}}
    \sim
    \log\!\left[
        \frac{
            16(b_3-b_1)(\sqrt{b_3}+\sqrt{b_1})^2
        }{
            3\sqrt{3}\,(b_2-b_1)(b_4-b_3)
        }
    \right]
    +\rho_0.
\end{equation}
Matching Eq.~\eqref{eq:disjoint-conformal-block}
in this limit to
Eq.~\eqref{eq:disjoint-block-ope-limit}
fixes the normalization to
\begin{equation}\label{eq:disjoint-block-normalization}
    \mathcal N_{\mathrm I}
    =
    \epsilon^{\frac{4c}{3}\epsilon_{n,m}}
    \left(\frac{32}{3\sqrt{3}}\right)^{
        \frac{c}{3}\epsilon_a}
    \exp\!\left(\frac{c}{3}\epsilon_a\rho_0\right).
\end{equation}
Using the normalized block in
Eq.~\eqref{disjoint-1-conformal blcok}
and taking the replica limits in Eq.~\eqref{SR3},
we obtain
\begin{equation}\label{boundary phase dis 1}
    S_{R,\mathrm I}^{(3)}(A:B:C)
    =\frac{c}{3}\mathcal L_{\text{tot-I}},
\end{equation}
in agreement with the bulk result in Eq.~\eqref{ref me dis 1}.

\paragraph{Phase \uppercase\expandafter{\romannumeral 2}.}
For phase II, shown in Fig.~\ref{fig:separated-webs}(b), the corresponding nested bulk OPE channel is
\begin{equation}\label{eq:disjoint-phase-2-ope-channel}
	\sigma_{g_{A}^{-1}}\times \left( \sigma_{g_B}\times\left(\sigma_{g_B^{-1}} \times \sigma_{g_C}\rightarrow \sigma_{g_B^{-1}g_C}\right)\rightarrow \sigma_{g_C}\right)\rightarrow \sigma_{g_{A}^{-1}g_C},
\end{equation}
The contribution of this channel takes the form
\begin{equation}\label{disjoint-2-conformal blcok}
	\begin{aligned}
		&\,\left\langle
 \sigma_{g_C^{-1}}(-b_4) \sigma_{g_B}(-b_3)
 \sigma_{g_B^{-1}}(-b_2)\sigma_{g_A}(-b_1)
 \sigma_{g_A^{-1}}(b_1) \sigma_{g_B}(b_2)
 \sigma_{g_B^{-1}}(b_3)
 \sigma_{g_C}(b_4)
 \right\rangle_{\mathrm{CFT}^{\otimes m\, n^2}}\\
 =&\,  \left(\widetilde{\mathcal{C}}_{n,m,a}^{\left(3\right)}\right)^3\,\mathcal{A}_{a}^{\left(3\right)}\,\mathcal{F}_{\text{II}}\left(b_i,\epsilon_{n,m},\epsilon_{a}\right).
	\end{aligned}
\end{equation}
The normalized block \(\mathcal F_{\mathrm{II}}\) is given in Eq.~\eqref{conformal block dis 2}. The replica limits then yield
\begin{equation}\label{boundary phase dis 2}
S_{R,\mathrm{II}}^{(3)}(A:B:C)
=
\frac{2c}{3}\log\left[
\frac{
\sqrt{(b_3-b_1)(b_4-b_2)}
+\sqrt{(b_3-b_2)(b_4-b_1)}
}{
(\sqrt{b_2}-\sqrt{b_1})\sqrt{b_4-b_3}
}
\right]
+2\log g_b,
\end{equation}
in agreement with the bulk result in Eq.~\eqref{eq:disjoint-phase-ii-entropy}.

\paragraph{Phase \uppercase\expandafter{\romannumeral 3}.}
For phase III, shown in Fig.~\ref{fig:separated-webs}(c), we follow the phase-II calculation presented in Appendix~\ref{appendix dis 2 conformal block}. We replace the monodromy contours \(\Gamma_{34}\) and \(\Gamma_{234}\) with \(\Gamma_{12}\) and \(\Gamma_{123}\), respectively, while keeping \(\Gamma_{1234}\) unchanged. The corresponding OPE channel is
\begin{equation}\label{eq:disjoint-phase-3-ope-channel}
    \left(
    \left(
    \sigma_{g_A^{-1}}\times\sigma_{g_B}
    \rightarrow\sigma_{g_A^{-1}g_B}
    \right)
    \times\sigma_{g_B^{-1}}
    \rightarrow\sigma_{g_A^{-1}}
    \right)
    \times\sigma_{g_C}
    \rightarrow\sigma_{g_A^{-1}g_C}.
\end{equation}
Solving the monodromy constraints and fixing the block
normalization in the corresponding nested OPE limit gives
\begin{equation}\label{boundary phase dis 3}
    S_{R,\mathrm{III}}^{(3)}(A:B:C)
    =
    \frac{2c}{3}\log\left[
    \frac{
    \sqrt{(b_3-b_1)(b_4-b_2)}
    +\sqrt{(b_3-b_2)(b_4-b_1)}
    }{
    (\sqrt{b_4}-\sqrt{b_3})\sqrt{b_2-b_1}
    }
    \right]
    +2\log g_b,
\end{equation}
in agreement with the bulk result in Eq.~\eqref{eq:disjoint-phase-iii-entropy}.

\paragraph{Phase \uppercase\expandafter{\romannumeral 4}.} For phase \uppercase\expandafter{\romannumeral 4}, shown in panel (d) of
Fig.~\ref{fig:separated-webs}, the BCFT four-point function \eqref{BCFT 4point disjoint}  factorizes into two two-point functions, i.e.
\begin{equation}\label{eq:disjoint-phase-iv-factorization}
  \begin{aligned}
     &\,\left\langle
 \sigma_{g_A^{-1}}(b_1) \sigma_{g_B}(b_2)
 \sigma_{g_B^{-1}}(b_3)
 \sigma_{g_C}(b_4)
 \right\rangle_{\mathrm{BCFT}^{\otimes m\, n^2}}\\
 =&\,\left\langle
 \sigma_{g_A^{-1}}(b_1) \sigma_{g_B}(b_2)
 \right\rangle_{\mathrm{BCFT}^{\otimes m\, n^2}}\times \left\langle
 \sigma_{g_B^{-1}}(b_3)
 \sigma_{g_C}(b_4)
 \right\rangle_{\mathrm{BCFT}^{\otimes m\, n^2}} .
  \end{aligned}
\end{equation}
For the first two-point function, applying the doubling trick and retaining the dominant bulk OPE channel \(\sigma_{g_A^{-1}}\times\sigma_{g_B}\to\sigma_{g_A^{-1}g_B}\) gives
\begin{equation}\label{two point function nm nm}
    \begin{aligned}
         &\,\left\langle
 \sigma_{g_A^{-1}}(b_1) \sigma_{g_B}(b_2)
 \right\rangle_{\mathrm{BCFT}^{\otimes m\, n^2}}\\
 =&\,\left\langle
 \sigma_{g_B^{-1}}(-b_2) \sigma_{g_A}(-b_1) \sigma_{g_A^{-1}}(b_1) \sigma_{g_B}(b_2)
 \right\rangle_{\mathrm{CFT}^{\otimes m\, n^2}}\\
 =&\,\left(\frac{\epsilon}{b_2-b_1}\right)^{2\Delta_{n,m}^{\left(3\right)}}\mathcal{A}_{a}^{(3)}\,\widetilde{\mathcal{C}}_{n,m,a}^{\left(3\right)}\, \mathcal{F}_{\Delta_a^{\left(3\right)}}\left(\eta_s\right)
    \end{aligned}
\end{equation}
Here, \(\mathcal F_{\Delta_a^{(3)}}(\eta_s)\) is the corresponding semiclassical block \cite{Dutta:2019gen,Fitzpatrick:2014vua}, with cross-ratio \(\eta_s\):
\begin{equation}\label{semi classical block four point}
    \mathcal{F}_{\Delta_a^{\left(3\right)}}\left(\eta_s\right)=\left(\frac{1+\sqrt{1-\eta_s}}{2\sqrt{\eta_s}}\right)^{-\Delta_a^{\left(3\right)}},\quad \eta_s=\left(\frac{b_2-b_1}{b_2+b_1}\right)^2.
\end{equation}
Substituting Eqs.~\eqref{two point function nm nm} and \eqref{eq:disjoint-phase-iv-factorization} into Eq.~\eqref{SR3} gives
\begin{equation}\label{boundary phase dis 4}
\begin{aligned}
    S_{R,\mathrm{IV}}^{(3)}(A:B:C)
    ={}&
    \frac{c}{3}\log\left[
    \frac{
    (\sqrt{b_2}+\sqrt{b_1})(\sqrt{b_4}+\sqrt{b_3})
    }{
    (\sqrt{b_2}-\sqrt{b_1})(\sqrt{b_4}-\sqrt{b_3})
    }
    \right]
    +4\log g_b,
\end{aligned}
\end{equation}
in agreement with the bulk result in Eq.~\eqref{eq:separated-disconnected}.

Table~\ref{tab:bcft-channels} summarizes the BCFT channels of the vacuum configurations. In each case, the channel contribution reproduces the corresponding bulk result of Sec.~\ref{sec:zero}, including the coefficient of the boundary entropy $\log g_b$.

\begin{table}[htbp]
\centering\footnotesize
\renewcommand{\arraystretch}{1.15}\setlength{\tabcolsep}{4.5pt}
\begin{tabular}{@{}llccccc@{}}
\toprule
& Phase & Channel or factorization & $\log g_b$ coeff. & BCFT & Bulk & Details\\
\midrule
Adjacent & I & \eqref{OPE channel adj -phase 1} & $0$ & \eqref{boundary phase adj 1} & \eqref{bulk phase adj 1} & Sec.~\ref{sec bcft adj}\\
 & II & \eqref{adj three fator 1 2} & $2$ & \eqref{boundary phase adj 2} & \eqref{bulk phase adj 2} & Sec.~\ref{sec bcft adj}\\
 & III & \eqref{OPE channel adj -phase 3} & $0$ & \eqref{boundary phase adj 3} & \eqref{bulk phase adj 3} & Sec.~\ref{sec bcft adj}, App.~\ref{appendix adj phase 3 conformal}\\
 & IV & \eqref{eq:adjacent-phase-iv-factorization} & $4$ & \eqref{boundary phase adj 4} & \eqref{bulk phase adj 4} & Sec.~\ref{sec bcft adj}\\
 & V & \eqref{eq:adjacent-phase-v-factorization} & $2$ & \eqref{boundary phase adj 5} & \eqref{bulk phase adj 5} & Sec.~\ref{sec bcft adj}\\
\midrule
Disjoint & I & \eqref{eq:disjoint-phase-1-ope-channel} & $2$ & \eqref{boundary phase dis 1} & \eqref{ref me dis 1} & Sec.~\ref{sec dis field}, App.~\ref{sec disjoint 1}\\
 & II & \eqref{eq:disjoint-phase-2-ope-channel} & $2$ & \eqref{boundary phase dis 2} & \eqref{eq:disjoint-phase-ii-entropy} & Sec.~\ref{sec dis field}, App.~\ref{appendix dis 2 conformal block}\\
 & III & \eqref{eq:disjoint-phase-3-ope-channel} & $2$ & \eqref{boundary phase dis 3} & \eqref{eq:disjoint-phase-iii-entropy} & Sec.~\ref{sec dis field}\\
 & IV & \eqref{eq:disjoint-phase-iv-factorization} & $4$ & \eqref{boundary phase dis 4} & \eqref{eq:separated-disconnected} & Sec.~\ref{sec dis field}\\
\bottomrule
\end{tabular}
\caption{BCFT channels of the vacuum configurations. For each phase we list the nested OPE channel or the factorization of the replica correlator, the coefficient of $\log g_b$ in $S_R^{(3)}$, the matching BCFT and bulk results,
and the location of the derivation.}
\label{tab:bcft-channels}
\end{table}

\section{Reflected multi-entropy in the thermofield-double state}\label{Sec TFD RME}

We now extend our analysis of reflected multi-entropy to the thermofield-double (TFD) state of two identical BCFTs, whose bulk dual is the eternal two-sided black hole reviewed in Sec.~\ref{sec:review-tfd}. For three subsystems arranged symmetrically on the two boundaries, we first evaluate nine candidate configurations, including webs that end on the EOW brane and those that connect the two sides through the wormhole. We then analyze the corresponding BCFT replica correlators and compare their semiclassical contributions with the bulk results, using analytic calculations supplemented by numerical checks.

\subsection{Holographic calculation}

We consider the three reflection-symmetric disjoint regions,
\begin{equation}\label{eq:TFD separated-intervals}
 A=[0,b_1]_L\cup [0,b_1]_R,\quad B=[b_2,b_3]_L\cup [b_2,b_3]_R,\quad C=[b_4,\infty)_L\cup [b_4,\infty)_R.
\end{equation}
We focus on the connected entanglement wedge whose RT boundary consists of the geodesics anchored at \((b_1,b_2)\) and \((b_3,b_4)\) on each exterior.

\begin{figure}[tbp]
 \centering
 \includegraphics[width=\linewidth,height=.73\textheight,keepaspectratio]{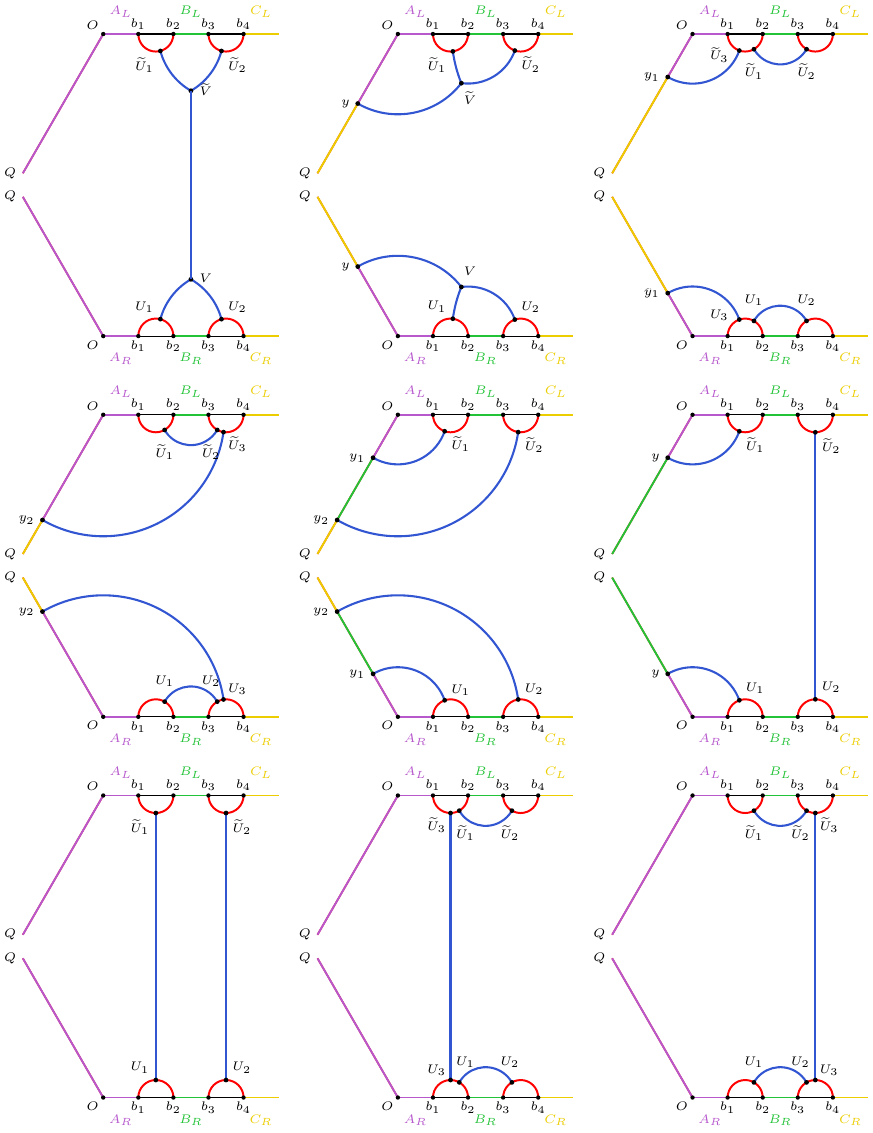}
 \caption{Nine candidate brane webs for the reflection-symmetric disjoint regions in the TFD state. From left to right and from top to bottom, the panels correspond to phases I--IX, respectively.}
 \label{fig:tfd-nine-webs}
\end{figure}

\paragraph{Candidate web topologies.} According to the discussion in  Appendix~\ref{app:counting}, there are $49$ irreducible\footnote{A web is called irreducible if no web
segment separates two chambers associated with the same party.} planar web topologies satisfying the relative homology condition. Both the TFD state and the subsystems in Eq.~\eqref{eq:TFD separated-intervals} are invariant under the exchange of the two boundaries. Motivated by this symmetry, we assume that the minimal brane web is also left--right reflection symmetric. Under this assumption, the candidate set consists of the nine topologies shown in Fig.~\ref{fig:tfd-nine-webs}.

\begin{figure}[htbp]
	\centering
	\begin{tikzpicture}[x=1cm,y=1cm,>=stealth]
		\draw[black,thick] (0,0) -- (0,6);
		\draw[black,thick] (6,0) -- (6,6);

		\draw[red,thick]
		plot[domain=0:6,samples=61,sharp plot]
		(\x,{6+0.055*sin(900*\x)});
		\draw[red,thick]
		plot[domain=0:6,samples=61,sharp plot]
		(\x,{0.055*sin(900*\x)});

		\draw[black,dashed] (0,0) -- (6,6);
		\draw[black,dashed] (0,6) -- (6,0);

		\draw[gray,very thick,->] (3,3) -- (0,6);
		\draw[gray,very thick,->] (3,3) -- (6,6);
		\node[above right] at (0.55,5.25) {$u$};
		\node[above left]  at (5.45,5.25) {$v$};

		\node[font=\bfseries] at (5.0,3.0) {I};
		\node[font=\bfseries] at (3.0,5.0) {II};
		\node[font=\bfseries] at (1.0,3.0) {III};
		\node[font=\bfseries] at (3.0,1.0) {IV};

		\draw[gray,thick,->]
		plot[domain=-1.90:1.90,samples=64,smooth]
		({3+sqrt(1.15^2+(\x)^2)},{3+\x});
		\draw[gray,thick,->]
		plot[domain=1.90:-1.90,samples=64,smooth]
		({3-sqrt(1.15^2+(\x)^2)},{3+\x});
		\node[] at (5.25,4.55) {$t$};
		\node[] at (1.15,1.85) {$t$};
	\end{tikzpicture}
	\caption{Penrose diagram of the eternal black hole.}
	\label{fig:ads3-penrose-null}
\end{figure}
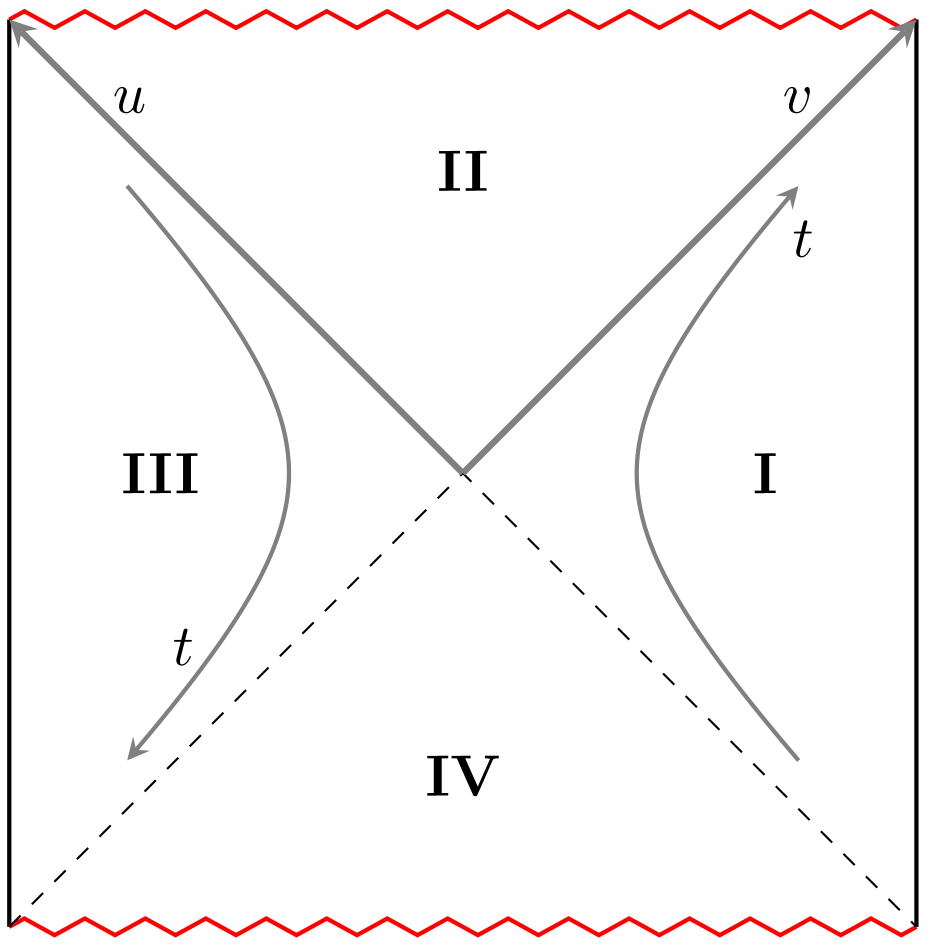

\paragraph{Phase \uppercase\expandafter{\romannumeral 1}.} This phase consists of a connected double-Y web whose two trivalent junctions are joined by an internal edge crossing the Einstein--Rosen bridge. To describe the web smoothly across the horizons, we use Kruskal coordinates \cite{Hartman:2013qma,Banados:1992gq}, in which the metric is
\begin{equation}\label{eq:kruskal-metric}
 ds^2=-\frac{4\,du\,dv}{(1+uv)^2}
 +\frac1{z_h^2}\frac{(1-uv)^2}{(1+uv)^2}\,dx^2,
 \qquad -1<uv<1 .
\end{equation}
The transformations between Schwarzschild and Kruskal coordinates in the four regions are
\begin{subequations}\label{eq:kruskal-transform}
\begin{align}
 {\rm I}:&\quad
 u=-\sqrt{\frac{z_h-z}{z_h+z}}\,e^{-t/z_h},
 &v=+\sqrt{\frac{z_h-z}{z_h+z}}\,e^{t/z_h},\label{eq:kruskal-transform-1}\\
 {\rm II}:&\quad
 u=+\sqrt{\frac{z-z_h}{z+z_h}}\,e^{-t/z_h},
 &v=+\sqrt{\frac{z-z_h}{z+z_h}}\,e^{t/z_h},\label{eq:kruskal-transform-2}\\
 {\rm III}:&\quad
 u=+\sqrt{\frac{z_h-z}{z_h+z}}\,e^{-t/z_h},
 &v=-\sqrt{\frac{z_h-z}{z_h+z}}\,e^{t/z_h},\label{eq:kruskal-transform-3}\\
 {\rm IV}:&\quad
 u=-\sqrt{\frac{z-z_h}{z+z_h}}\,e^{-t/z_h},
 &v=-\sqrt{\frac{z-z_h}{z+z_h}}\,e^{t/z_h}.\label{eq:kruskal-transform-4}
\end{align}
\end{subequations}
See Fig.~\ref{fig:ads3-penrose-null} for the Penrose diagram.

The paired boundary endpoints have Schwarzschild coordinates \((x_R,t_R)=(b_i,t)\) and \((x_L,t_L)=(b_i,-t)\)\footnote{The Euclidean half-period is incorporated through the continuation to region III.}, with \(i=1,\ldots,4\). For the left--right reflection-symmetric phase-I saddle, the two trivalent junctions are related by \((u,v,x)\mapsto(v,u,x)\), i.e.
\begin{equation}
    V=(u_1,v_1,x_1),
\quad
\widetilde V=(v_1,u_1,x_1),\quad u_1<v_1.
\end{equation}
The condition \(u_1<v_1\) selects the branch with positive internal-edge length. Geometric admissibility also requires the junctions to lie inside the connected entanglement wedge. The total web length is
\begin{equation}\label{TFD phase 1 bulk}
\mathcal L_{\text{tot-I}}
=2\mathcal L(V,U_1)
+2\mathcal L(V,U_2)
+2\operatorname{arcsinh}\!\left(
\frac{v_1-u_1}{1+u_1v_1}
\right).
\end{equation}
Here, \(U_1\) and \(U_2\) are the orthogonal attachment points on the right-exterior RT surfaces anchored at \((b_1,b_2)\) and \((b_3,b_4)\), respectively. The length \(\mathcal L(V,U_1)\) is given by Eq.~\eqref{minimal distance V1 U1 phase 1 TFD}, while \(\mathcal L(V,U_2)\) follows by replacing \((b_1,b_2)\) with \((b_3,b_4)\). The last term is the internal-edge length \(\mathcal L(V,\widetilde V)\), evaluated using Eq.~\eqref{distance two bulk points}. The junction coordinates are determined by the stationarity conditions
\begin{equation}
    \left.\partial_{u_1}\mathcal L_{\text{tot-I}}\right|_{u_1^\star,v_1^\star,x_1^\star}=\left.\partial_{v_1}\mathcal L_{\text{tot-I}}\right|_{u_1^\star,v_1^\star,x_1^\star}=\left.\partial_{x_1}\mathcal L_{\text{tot-I}}\right|_{u_1^\star,v_1^\star,x_1^\star}=0.
\end{equation}
For generic interval endpoints, we solve these stationarity equations numerically and evaluate the total length at the resulting saddle.

\paragraph{Phases \uppercase\expandafter{\romannumeral 2} to \uppercase\expandafter{\romannumeral 5}.} These configurations consist of two identical, time-independent webs, one on each
exterior. They are the two-sided counterparts of the vacuum disjoint phases of Sec.~\ref{HRME disjoint}: TFD phases II, III, IV and V correspond to disjoint phases I, II, III and IV, respectively, so the TFD labels are shifted by one. The lengths of these configurations follow from the disjoint results in Sec.~\ref{HRME disjoint} through the coordinate transformations \cite{Basu:2026yir}
\begin{equation}\label{eq:BTZ-Poincare-map}
 x=z_h\operatorname{arctanh}\!\left(
 \frac{2\widetilde x}{1+\widetilde x^2+\widetilde z^2}\right),\qquad
 z=\frac{2z_h\widetilde z}
 {\sqrt{(1-\widetilde x^2-\widetilde z^2)^2+4\widetilde z^2}}.
\end{equation}
This transformation relates the constant-time BTZ geometry to Poincaré coordinates and maps the EOW brane \eqref{BTZ EOW} to
\begin{equation}
 \widetilde z=-\cot\theta\,\widetilde x,
 \qquad \cot\theta=\kappa=\frac{1}{\sinh\rho_0},
\end{equation}
with the same brane parameter \(\rho_0\). The boundary endpoints are mapped to
\begin{equation}\label{eq:thermal-boundary-map}
 \widetilde b_i=\tanh\!\left(\frac{b_i}{2z_h}\right)
 =\tanh\!\left(\frac{\pi b_i}{\beta}\right),\qquad i=1,\ldots,4.
\end{equation}
Applying the coordinate transformations \eqref{eq:BTZ-Poincare-map} to Eqs.~\eqref{ref me dis 1}--\eqref{eq:separated-disconnected} and including the two identical exterior contributions, we obtain
\begin{align}
\mathcal L_{\text{tot-II}}={}&2\log\!\left[
\frac{(\widetilde b_2-\widetilde b_1)(\widetilde b_4-\widetilde b_3)
(\tptwo-\tpone)(\sqrt{\tptwo}+\sqrt{\tpone})^2}
{3\sqrt3\,(\widetilde b_2-\tpone)(\tpone-\widetilde b_1)
(\widetilde b_4-\tptwo)(\tptwo-\widetilde b_3)}
\right]+2\rho_0,\label{eq:thermal-LII}\\[1mm]
\mathcal L_{\text{tot-III}}={}&4\log\!\left[
\frac{\sqrt{(\widetilde b_3-\widetilde b_1)(\widetilde b_4-\widetilde b_2)}
+\sqrt{(\widetilde b_3-\widetilde b_2)(\widetilde b_4-\widetilde b_1)}}
{(\sqrt{\widetilde b_2}-\sqrt{\widetilde b_1})\sqrt{\widetilde b_4-\widetilde b_3}}
\right]+2\rho_0,\label{eq:thermal-LIII}\\[1mm]
\mathcal L_{\text{tot-IV}}={}&4\log\!\left[
\frac{\sqrt{(\widetilde b_3-\widetilde b_1)(\widetilde b_4-\widetilde b_2)}
+\sqrt{(\widetilde b_3-\widetilde b_2)(\widetilde b_4-\widetilde b_1)}}
{(\sqrt{\widetilde b_4}-\sqrt{\widetilde b_3})\sqrt{\widetilde b_2-\widetilde b_1}}
\right]+2\rho_0,\label{eq:thermal-LIV}\\[1mm]
\mathcal L_{\text{tot-V}}={}&2\log\!\left[
\frac{(\sqrt{\widetilde b_2}+\sqrt{\widetilde b_1})(\sqrt{\widetilde b_4}+\sqrt{\widetilde b_3})}
{(\sqrt{\widetilde b_2}-\sqrt{\widetilde b_1})(\sqrt{\widetilde b_4}-\sqrt{\widetilde b_3})}
\right]+4\rho_0.\label{eq:thermal-LV}
\end{align}
The auxiliary coordinates \(\tpone\) and \(\tptwo\) are determined by Eqs.~\eqref{Q1} and \eqref{Q2 definition}, with all coordinates replaced by their tilded counterparts. Each of the two one-sided webs lies entirely within its own exterior.

\begin{figure}[htbp]
\centering
\begin{minipage}{0.8\textwidth}
\raggedright\small(a)~$\rho_0=2.05$\\[2pt]
\includegraphics[width=\linewidth]{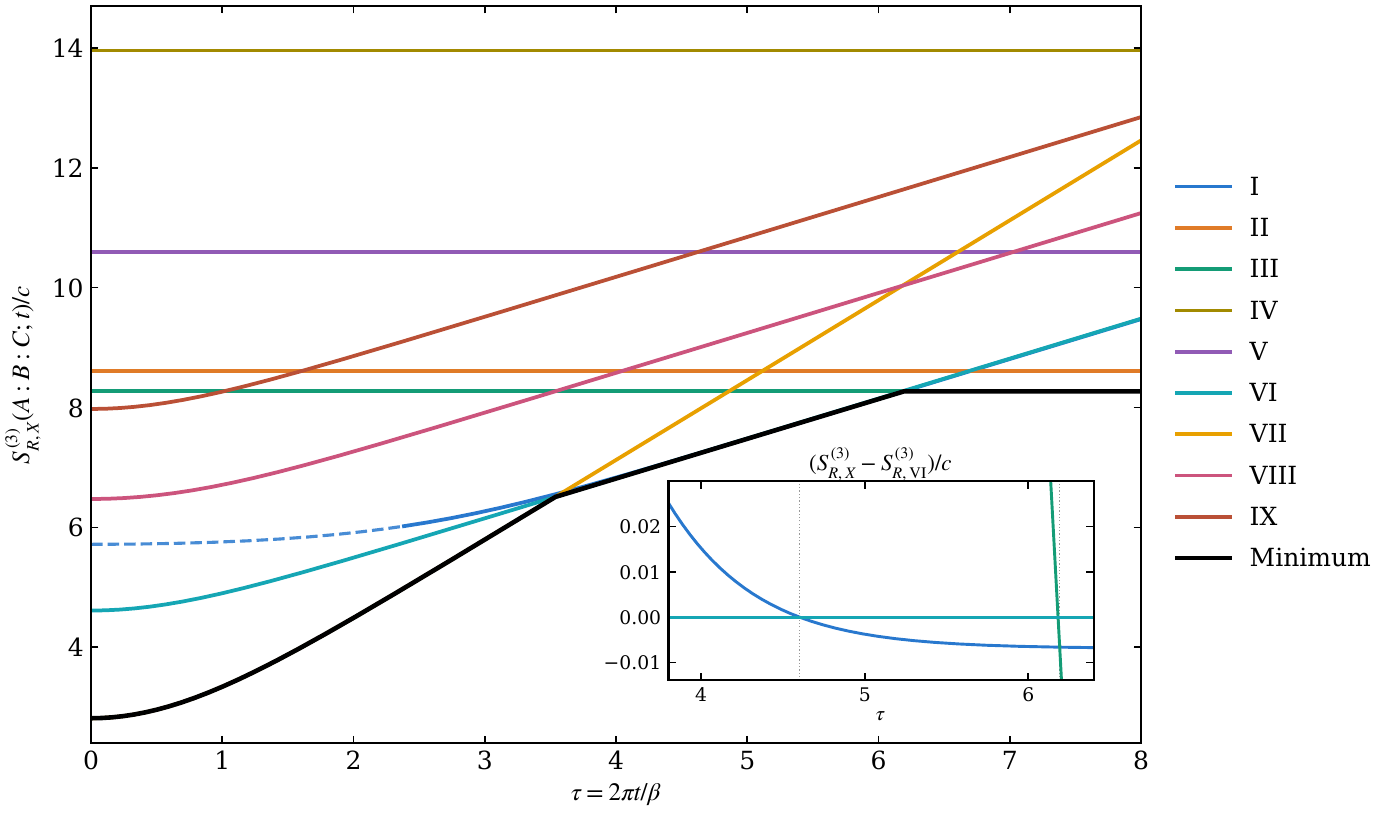}
\end{minipage}\\[4mm]
\begin{minipage}{0.8\textwidth}
\raggedright\small(b)~$\rho_0=2.5$\\[2pt]
\includegraphics[width=\linewidth]{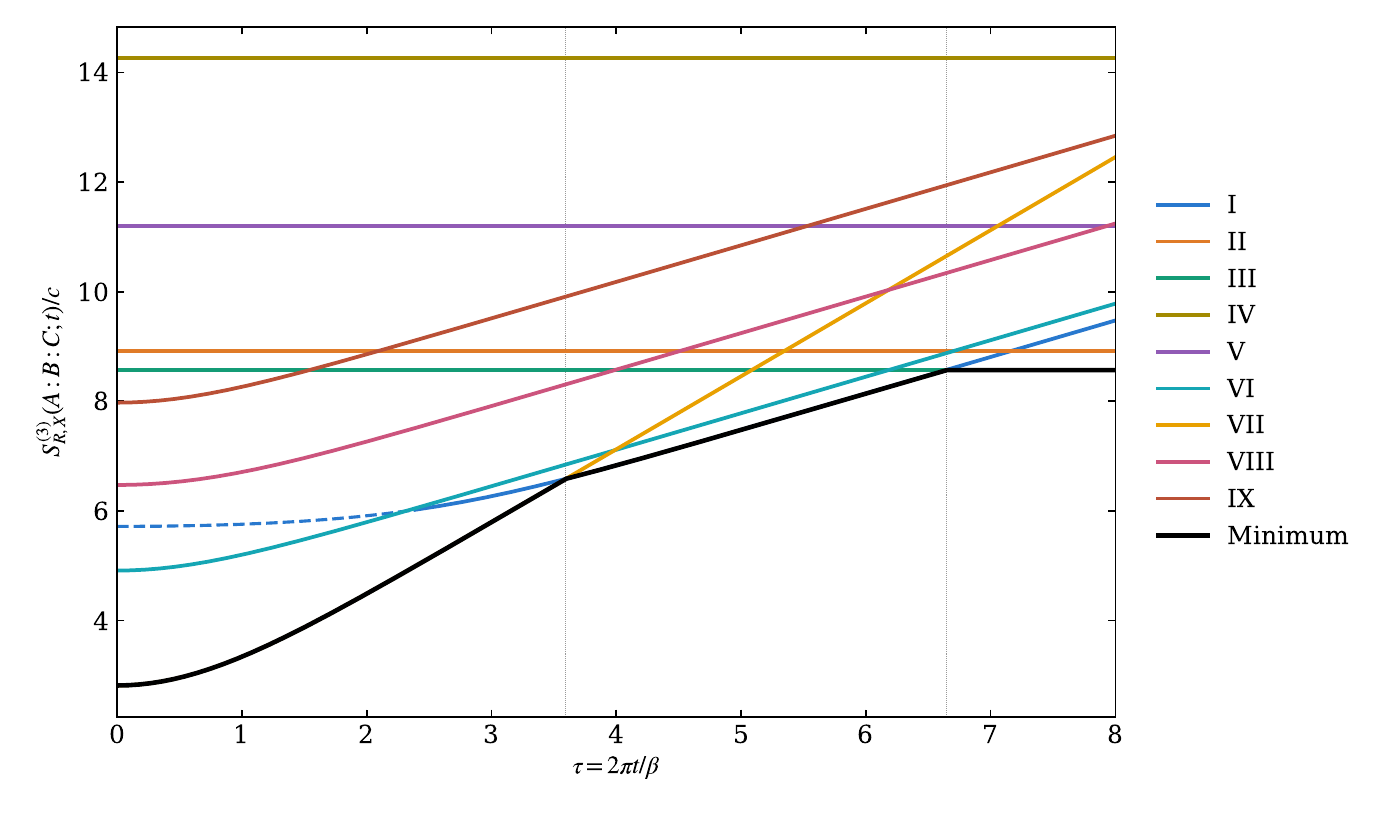}
\end{minipage}
\caption{Time evolution of the tripartite reflected multi-entropy for
$(b_1,b_2,b_3,b_4)=(0.5,1.5,4.8,4.9)$ and $\beta=4$, with
(a) $\rho_0=2.05$ and (b) $\rho_0=2.5$.
The thin colored curves show the nine candidate contributions
$S_{R,X}^{(3)}/c=\mathcal L_{\text{tot-}X}/3$, while the thick black curve
is their physical lower envelope.
The dashed segment of phase I is its geometrically inadmissible formal
continuation, which lies above the lower envelope.
The inset in (a) shows $(S_{R,X}^{(3)}-S_{R,\mathrm{VI}}^{(3)})/c$ for
$X=\mathrm{I},\mathrm{III},\mathrm{VI}$ near the last two transitions,
with dotted vertical lines marking their transition times.
In (b), the dotted vertical lines mark the transitions
$\mathrm{VII}\to\mathrm{I}$ at $\tau\simeq3.60$ and
$\mathrm{I}\to\mathrm{III}$ at $\tau\simeq6.64$.}
\label{fig:tfd-entropy-evolution}
\end{figure}

\paragraph{Phases \uppercase\expandafter{\romannumeral 6} to \uppercase\expandafter{\romannumeral 9}.} These configurations consist of independent geodesic segments. The RT-to-brane lengths follow from the thermal image of Eq.~\eqref{LU1q1}, while the same-exterior and opposite-exterior RT-to-RT lengths are given by Eqs.~\eqref{eq:BTZ-same-exterior-distance} and \eqref{eq:BTZ-opposite-exterior-distance}, respectively. Summing the segments yields
\begin{align}
\mathcal L_{\text{tot-VI}}={}&2\log\!\left[
\frac{\sqrt{\tanh\left(\frac{b_2}{2z_h}\right)}+\sqrt{\tanh\left(\frac{b_1}{2z_h}\right)}}
{\sqrt{\tanh\left(\frac{b_2}{2z_h}\right)}-\sqrt{\tanh\left(\frac{b_1}{2z_h}\right)}}
\right]
+2\operatorname{arcsinh}\!\left[
\frac{\cosh(t/z_h)}{\sinh\!\left(\frac{b_4-b_3}{2z_h}\right)}
\right]+2\rho_0,\label{eq:thermal-LVI}\\[1mm]
\mathcal L_{\text{tot-VII}}={}&2\operatorname{arcsinh}\!\left[
\frac{\cosh(t/z_h)}{\sinh\!\left(\frac{b_2-b_1}{2z_h}\right)}
\right]
+2\operatorname{arcsinh}\!\left[
\frac{\cosh(t/z_h)}{\sinh\!\left(\frac{b_4-b_3}{2z_h}\right)}
\right],\label{eq:thermal-LVII}\\[1mm]
\mathcal L_{\text{tot-VIII}}={}&4\operatorname{arcsinh}\!\left[\sqrt{
\frac{\sinh\!\left(\frac{b_4-b_1}{2z_h}\right)
\sinh\!\left(\frac{b_3-b_2}{2z_h}\right)}
{\sinh\!\left(\frac{b_2-b_1}{2z_h}\right)
\sinh\!\left(\frac{b_4-b_3}{2z_h}\right)}}\right]
+2\operatorname{arcsinh}\!\left[
\frac{\cosh(t/z_h)}{\sinh\!\left(\frac{b_2-b_1}{2z_h}\right)}
\right],\label{eq:thermal-LVIII}\\[1mm]
\mathcal L_{\text{tot-IX}}={}&4\operatorname{arcsinh}\!\left[\sqrt{
\frac{\sinh\!\left(\frac{b_4-b_1}{2z_h}\right)
\sinh\!\left(\frac{b_3-b_2}{2z_h}\right)}
{\sinh\!\left(\frac{b_2-b_1}{2z_h}\right)
\sinh\!\left(\frac{b_4-b_3}{2z_h}\right)}}\right]+2\operatorname{arcsinh}\!\left[
\frac{\cosh(t/z_h)}{\sinh\!\left(\frac{b_4-b_3}{2z_h}\right)}
\right].\label{eq:thermal-LIX}
\end{align}
The above results give nine candidate brane webs, corresponding to
phases I--IX. The admissibility analysis of phases II--V follows
from Sec.~\ref{HRME disjoint} through the coordinate transformation
\eqref{eq:BTZ-Poincare-map}. The phase-I web is geometrically admissible only at sufficiently
late times; for the subsystems and temperature of
Fig.~\ref{fig:tfd-entropy-evolution}, admissibility requires
$\tau\equiv2\pi t/\beta\gtrsim2.39$. We have checked numerically that at
earlier times its formal continuation has a larger on-shell length
than phase VII. Since neither phase depends on $\rho_0$, this holds
for every brane tension. Thus, the inadmissible continuation
does not affect the physical lower envelope. Within the connected
entanglement-wedge configuration considered here, the
time-dependent tripartite reflected multi-entropy is therefore
\begin{equation}\label{eq:tfd-reflected-min}
S_R^{(3)}(t)
=
\frac{c}{3}
\min_{X\in\{\mathrm{I},\mathrm{II},\ldots,\mathrm{IX}\}}
\mathcal L_{\text{tot-}X}(t),
\end{equation}
where all candidate lengths are evaluated on shell. Figure~\ref{fig:tfd-entropy-evolution} shows the time evolution of the
tripartite reflected multi-entropy for two values of the brane tension.
For $\rho_0=2.05$, shown in Fig.~\ref{fig:tfd-entropy-evolution}(a), the
dominant configuration evolves as
$\mathrm{VII}\to\mathrm{VI}\to\mathrm{I}\to\mathrm{III}$, with transitions at
$\tau\simeq3.54$, $4.60$ and $6.19$. In this case, the connected double-Y
web lies below phase VI by less than $0.01c$, as shown in the inset.
For $\rho_0=2.5$, shown in Fig.~\ref{fig:tfd-entropy-evolution}(b),
phase VI no longer dominates, and the sequence becomes
$\mathrm{VII}\to\mathrm{I}\to\mathrm{III}$, with transitions at
$\tau\simeq3.60$ and $\tau\simeq6.64$. Over this interval, the
connected double-Y web lies at least $0.26c$ below phase VI.
Throughout the range $\tau\gtrsim2.39$ on which the phase-I web is
admissible, both junctions satisfy $u_1,v_1>0$; that is, they lie in
region II, behind the future horizon.

\begin{figure}[htbp]
\centering
\includegraphics[width=\textwidth]{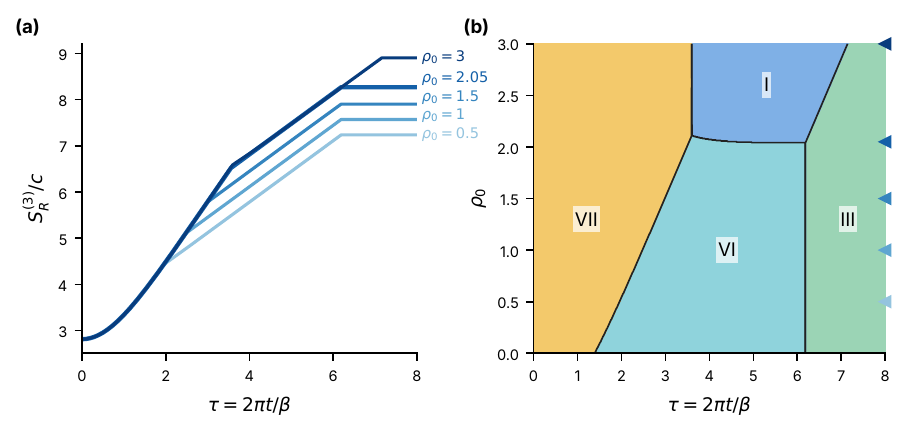}
\caption{Dependence of the time evolution of the reflected multi-entropy on the
brane tension for $(b_1,b_2,b_3,b_4)=(0.5,1.5,4.8,4.9)$ and $\beta=4$.
(a) The lower envelope $S_R^{(3)}/c$ for
$\rho_0=0.5$, $1$, $1.5$, $2.05$ and $3$.
(b) The dominant phase in the $(\tau,\rho_0)$ plane;
the markers on the right edge indicate the tensions shown in (a).
Phase I does not depend on $\rho_0$, and its contribution is the same
as in Fig.~\ref{fig:tfd-entropy-evolution}.}
\label{fig:tfd-rho0}
\end{figure}

\paragraph{Dependence on the brane tension.}
Figure~\ref{fig:tfd-rho0} shows how the evolution depends on the
brane tension for the same subsystems and temperature.
Phases I and VII--IX contain no brane-anchored segments and are
independent of $\rho_0$. By contrast, the lengths of phases II--IV
and VI increase by $2\rho_0$, and that of phase V increases by
$4\rho_0$. Increasing the tension therefore postpones the dominance
of brane-anchored configurations. The late-time saturation value is
set by phase III and contains the boundary-entropy contribution
$4\log g_b$.

For $\rho_0=0.5,1,1.5$ and $2$, the dominant configuration follows
the sequence $\mathrm{VII}\to\mathrm{VI}\to\mathrm{III}$.
The VII-to-VI transition is delayed as the tension increases,
whereas the VI-to-III transition remains at $\tau\simeq6.19$,
because these two phases carry the same boundary-entropy term.
For the chosen subsystem sizes and temperature, the connected
double-Y phase becomes dominant only above a threshold near
$\rho_0=2.05$. Just above the threshold, it intervenes between
phases VI and III only by a narrow margin, as in
Fig.~\ref{fig:tfd-entropy-evolution}(a). At larger tensions, phase VI no longer
dominates, and the sequence becomes
$\mathrm{VII}\to\mathrm{I}\to\mathrm{III}$, with phase I dominating
for $3.60\lesssim\tau\lesssim6.64$ at $\rho_0=2.5$
(Fig.~\ref{fig:tfd-entropy-evolution}(b)) and for
$3.60\lesssim\tau\lesssim7.14$ at $\rho_0=3$.
Phases II, IV, V, VIII and IX do not dominate in the parameter
range examined here.

\FloatBarrier

\subsection{BCFT calculation}\label{sec TFD field cal}

We now analyze the semiclassical channels of the replicated thermal BCFT
correlator associated with the nine candidate brane webs in
Fig.~\ref{fig:tfd-nine-webs}. Following the thermal construction of
Ref.~\cite{Basu:2026yir}, we parametrize the thermal
half-cylinder by $\xi=x+i\tau_E$, where $x\geq0$ and
$\tau_E\sim\tau_E+\beta$, with the conformal boundary at $x=0$.
For the three disjoint regions in Eq.~\eqref{eq:TFD separated-intervals},
the replicated partition function in Eq.~\eqref{SR3} is an
eight-point function of twist operators,
\begin{equation}\label{eq:tfd-replica-eight-point}
     Z_{n^2,m}^{(3)}
 =\left\langle\prod_{i=1}^{8}\sigma_{g_i}(\xi_i,\bar\xi_i)
 \right\rangle_{\mathrm{T\text{-}BCFT}^{\otimes m n^2}}.
\end{equation}
Here the subscript ``T-BCFT'' denotes the thermal background, and
\begin{equation}
    (g_1,\ldots,g_8)
 =(g_A^{-1},\,g_B,\,g_B^{-1},\,g_C,\,g_C^{-1},\,g_B,\,g_B^{-1},\,g_A).
\end{equation}
We perform the replica calculation in Euclidean signature, with \(\xi_i=x_i+i\tau_{E,i}\) and \(\bar\xi_i=x_i-i\tau_{E,i}\). The insertion coordinates are
\begin{equation}\label{eq:tfd-eight-insertions}
 (x_i,\tau_{E,i})=(b_i,\tau_E),\quad (x_{9-i},\tau_{E,9-i})=(b_i,-\tau_E-\beta/2),\quad i=1,\cdots, 4 .
\end{equation}
The Euclidean times are understood modulo \(\beta\). We analytically continue \(\tau_E\to it\) only after obtaining the reflected multi-entropy for each channel.
To evaluate the correlator \eqref{eq:tfd-replica-eight-point}, we map the thermal half-cylinder to the right half-plane via the conformal transformation~\mbox{\cite{Sully:2020pza,Basu:2026yir,Basu:2023jtf}}
\begin{equation}\label{eq:tfd-half-plane-map}
 w=\tanh\!\left(\frac{\pi\xi}{\beta}\right).
\end{equation}
This map sends the conformal boundary to \(\operatorname{Re}w=0\) and the insertion coordinates to
\begin{equation}\label{eq:tfd-mapped-insertions}
 w_i=\tanh\!\left[\frac{\pi(b_i+ i \tau_E)}{\beta}\right],\quad
 w_{9-i}=\coth\!\left[\frac{\pi(b_i- i \tau_E)}{\beta}\right],\quad i=1,\cdots,4.
\end{equation}
Under the coordinate transformation \eqref{eq:tfd-half-plane-map}, the
boundary metric becomes
\begin{equation}\label{eq:tfd-weyl-factor}
 ds^2=d\xi\,d\bar\xi
 =\Omega(\xi,\bar\xi)^2\,dw\,d\bar w,
 \quad
 \Omega(\xi,\bar\xi)
 =\frac{\beta}{\pi}
 \cosh\!\left(\frac{\pi\xi}{\beta}\right)
 \cosh\!\left(\frac{\pi\bar\xi}{\beta}\right).
\end{equation}
The Weyl transformation \cite{Calabrese:2004eu} to the flat half-plane therefore gives
\begin{equation}\label{eq:tfd-weyl-correlator}
 Z_{n^2,m}^{(3)}
 =\prod_{i=1}^{8}\Omega(\xi_i,\bar\xi_i)^{-\Delta_{n,m}^{(3)}}
 \left\langle\prod_{i=1}^{8}\sigma_{g_i}(w_i,\bar w_i)
 \right\rangle_{\mathrm{P\text{-}BCFT}^{\otimes m n^2}}.
\end{equation}
Here, the subscript ``P-BCFT'' denotes the BCFT on the right half-plane. The normalization \(Z_{1,m}^{(3)}\) transforms analogously with \(n=1\). Since \(\Delta_{n,m}^{(3)}=n^2\Delta_{1,m}^{(3)}\), the Weyl factors cancel exactly in the normalized replica ratio in Eq.~\eqref{SR3}. We therefore evaluate the reflected multi-entropy directly from the half-plane correlator.

\paragraph{Phase \uppercase\expandafter{\romannumeral 1}.} For phase I, shown in the first panel of Fig.~\ref{fig:tfd-nine-webs}, the corresponding nested bulk OPE channel is
\begin{equation}\label{TFD OPE channel 1}
    \begin{tikzpicture}[baseline=(fusion.center),line width=.4pt]
\node[anchor=east,inner sep=0pt] (upper) at (0,.42) {$\displaystyle
\left(\sigma_{g_A^{-1}}\times\sigma_{g_B}
\rightarrow\sigma_{g_A^{-1}g_B}\right)
\times
\left(\sigma_{g_B^{-1}}\times\sigma_{g_C}
\rightarrow\sigma_{g_B^{-1}g_C}\right)
\rightarrow\sigma_{g_A^{-1}g_C}
$};
\node[anchor=east,inner sep=0pt] (lower) at (0,-.42) {$\displaystyle
\left(\sigma_{g_C^{-1}}\times\sigma_{g_B}
\rightarrow\sigma_{g_C^{-1}g_B}\right)
\times
\left(\sigma_{g_B^{-1}}\times\sigma_{g_A}
\rightarrow\sigma_{g_B^{-1}g_A}\right)
\rightarrow\sigma_{g_C^{-1}g_A}
$};
\coordinate (join) at (.42,0);
\node[anchor=west,inner sep=1pt] (fusion) at (.88,0) {$\mathrm{id}$};
\draw (upper.east) -- ++(5pt,0) -- (join);
\draw (lower.east) -- ++(5pt,0) -- (join);
\draw[-{Latex[length=3pt,width=3pt]}] (join) -- (fusion.west);
\end{tikzpicture}
\end{equation}
The contribution of this channel takes the form
\begin{equation}\label{eq:tfd-phase-i-conformal-block}
	\begin{aligned}
		&\,\left\langle\prod_{i=1}^{8}\sigma_{g_i}(w_i,\bar w_i)
 \right\rangle_{\mathrm{P\text{-}BCFT}^{\otimes m n^2}}\\
 =&\,\left\langle\prod_{i=1}^{8}\sigma_{g_i}(w_i,\bar w_i)
 \right\rangle_{\mathrm{CFT}^{\otimes m n^2}}\\
 =&\, \left(\mathcal C_a^{(3)}\right)^2 \,  \left(\widetilde{\mathcal{C}}_{n,m,a}^{\left(3\right)}\right)^4 \,\mathcal{F}_{\text{I}}\left(w_i,\epsilon_{n,m},\epsilon_{a}\right)\,\bar{\mathcal{F}}_{\text{I}}\left(\bar{w}_i,\epsilon_{n,m},\epsilon_{a}\right).
	\end{aligned}
\end{equation}
Under the doubling trick, each bulk twist is represented by two chiral twists, \(\sigma_{g_i}(w_i)\) and \(\sigma_{g_i^{-1}}(-\bar w_i)\). In the channel \eqref{TFD OPE channel 1}, the original insertions and their mirror images independently fuse to the identity. The leading contribution therefore factorizes into two chiral eight-point functions, giving the nonchiral CFT correlator in the second line of Eq.~\eqref{eq:tfd-phase-i-conformal-block}.

We compute the holomorphic block from the projective stress tensor \eqref{eq:tfd-phase-i-stress-tensor}, which has eight insertions of weight $\epsilon_{n,m}$ at the points $w_i$ with accessory parameters $C_i$. The channel \eqref{TFD OPE channel 1} has the six monodromy contours shown in Fig.~\ref{fig:tfd-phase-i-contours}: four pair contours $\Gamma_{2j-1\,2j}$ $(j=1,\ldots,4)$ and two four-point contours $\Gamma_{1234}$ and $\Gamma_{5678}$. The pair contours fix the $(0,1)$-order accessory parameters,
\begin{equation}\label{eq:tfd-phase-i-C01-main}
C_{2j-1}^{(0,1)}=-C_{2j}^{(0,1)}=\frac{2\epsilon_{n,m}}{w_{2j}-w_{2j-1}},\qquad j=1,\ldots,4.
\end{equation}
At order $(1,0)$, the Ward identities and the monodromy conditions on all six contours reduce to
\begin{equation}\label{eq:tfd-phase-i-constraints-main}
\begin{aligned}
&\sum_{i=1}^{8}w_i^r C_i^{(1,0)}=0,
\qquad r=0,1,2,
\qquad\quad
C_{2j-1}^{(1,0)}C_{2j}^{(1,0)}
=-\frac{\epsilon_a^2}{(w_{2j}-w_{2j-1})^2},
\qquad j=1,\ldots,4,
\\[3mm]
&(w_1-w_3)^2 C_1^{(1,0)}C_3^{(1,0)}
+(w_1-w_4)^2 C_1^{(1,0)}C_4^{(1,0)}
\\
&\quad+(w_2-w_3)^2 C_2^{(1,0)}C_3^{(1,0)}
+(w_2-w_4)^2 C_2^{(1,0)}C_4^{(1,0)}
=\epsilon_a^2.
\end{aligned}
\end{equation}
The monodromy matrices and the reduction to these constraints are given in Appendix~\ref{appendix con block TFD phase 1}.
To solve these constraints, we introduce a stationary-potential representation whose derivatives generate the accessory parameters. More explicitly, we introduce five auxiliary
variables $\zeta_j$, $(j=0,\ldots,4)$, and define
\begin{equation}\label{eq:tfd-phase-i-potential}
\begin{aligned}
\Phi(w_i;\zeta_j)
={}&\sum_{j=1}^{4}
\log\frac{w_{2j-1}-w_{2j}}
{(w_{2j-1}-\zeta_j)(w_{2j}-\zeta_j)}
\\
&+3\log(\zeta_1-\zeta_2)
-\log(\zeta_1-\zeta_0)-\log(\zeta_2-\zeta_0)
\\
&+\log(\zeta_3-\zeta_4)
+\log(\zeta_3-\zeta_0)+\log(\zeta_4-\zeta_0).
\end{aligned}
\end{equation}
The auxiliary parameters $\zeta_j^\star$
are determined by the stationarity conditions\footnote{We select the solution branch consistent with the OPE
asymptotics of the channel~\eqref{TFD OPE channel 1}.}
\begin{equation}\label{eq:tfd-phase-i-auxiliary-saddle}
\left.\frac{\partial\Phi(w_i;\zeta_j)}{\partial\zeta_j}\right|_{\zeta=\zeta^\star}=0,
\qquad j=0,\ldots,4.
\end{equation}
Let \(\Phi_\star(w_i)\) denote the stationary value of this potential:
\begin{equation}\label{eq:tfd-phase-i-stationary-potential}
\Phi_\star(w_i)
\equiv \left.\Phi\left(w_i;\zeta_j\right)\right|_{\zeta=\zeta^\star}.
\end{equation}
We then construct the candidate accessory parameters as
\begin{equation}\label{TFD Ci 10 defin}
C_i^{(1,0)}
\equiv\epsilon_a\frac{d\Phi_\star}{d w_i}
=\epsilon_a
\left.\frac{\partial\Phi}{\partial w_i}
\right|_{\zeta=\zeta^\star}.
\end{equation}
The second equality follows from the stationarity conditions
\eqref{eq:tfd-phase-i-auxiliary-saddle}.
As verified in Appendix~\ref{appendix con block TFD phase 1},
these accessory parameters satisfy the Ward identities
and monodromy constraints
\eqref{eq:tfd-phase-i-constraints-main}.
Integrating the accessory-parameter relation \eqref{accessory parameters} with Eqs.~\eqref{TFD Ci 10 defin} and \eqref{eq:tfd-phase-i-C01-main}, we obtain
\begin{equation}\label{eq:TFD-conformal-block-1}
    \mathcal F_{\mathrm I}
    \left(w_i,\epsilon_{n,m},\epsilon_a\right)
    =
    \mathcal N_{\mathrm I}\prod_{j=1}^{4}
(w_{2j}-w_{2j-1})^{-\frac{c}{3}\epsilon_{n,m}}
    \exp\!\left[
        \frac{c}{6}\epsilon_a \Phi_\star \left(w_i\right)
    \right].
\end{equation}
The antiholomorphic block is similarly given by
\begin{equation}
\bar{\mathcal F}_{\mathrm I}
\left(\bar w_i,\epsilon_{n,m},\epsilon_a\right)
=
\mathcal N_{\mathrm I}^*
\prod_{j=1}^{4}
(\bar w_{2j}-\bar w_{2j-1})^{-\frac{c}{3}\epsilon_{n,m}}
\exp\!\left[
\frac{c}{6}\epsilon_a\bar\Phi_\star(\bar w_i)
\right],
\end{equation}
where $\bar\Phi_\star(\bar w_i)\equiv [\Phi_\star(w_i)]^*$ in Euclidean signature.
Their product is therefore
\begin{equation}\label{eq:tfd-phase-i-block-product}
\mathcal F_{\mathrm I}\, \bar{\mathcal F}_{\mathrm I}
=
|\mathcal N_{\mathrm I}|^2
\prod_{j=1}^{4}
|w_{2j}-w_{2j-1}|^{-\frac{2c}{3}\epsilon_{n,m}}
\exp\!\left[
\frac{c}{3}\epsilon_a\operatorname{Re}\Phi_\star(w_i)
\right].
\end{equation}
We determine $|\mathcal N_{\mathrm I}|^2$ by matching to the
nested OPE limit of the channel~\eqref{TFD OPE channel 1}.
Treating the eight insertion coordinates as independent,
we keep $w_1$ and $w_5$ fixed and take
\begin{equation}\label{eq:tfd-phase-i-nested-ope-limit}
\begin{aligned}
|w_2-w_1|,\ |w_4-w_3|
&\ll |w_3-w_1|\ll |w_5-w_1|,
\\
|w_6-w_5|,\ |w_8-w_7|
&\ll |w_7-w_5|\ll |w_5-w_1|.
\end{aligned}
\end{equation}
The OPE asymptotics require the block product to behave as
\begin{equation}\label{eq:tfd-phase-i-block-product-ope}
\begin{aligned}
\mathcal F_{\mathrm I}\, \bar{\mathcal F}_{\mathrm I}
\sim{}
\prod_{j=1}^{4}
\left|
\frac{w_{2j}-w_{2j-1}}{\epsilon}
\right|^{\frac{c}{3}(\epsilon_a-2\epsilon_{n,m})}
\times
\left|
\frac{(w_3-w_1)(w_7-w_5)}{\epsilon^2}
\right|^{-\frac{c}{3}\epsilon_a}
\left|
\frac{w_5-w_1}{\epsilon}
\right|^{-\frac{2c}{3}\epsilon_a}.
\end{aligned}
\end{equation}
In the nested OPE limit \eqref{eq:tfd-phase-i-nested-ope-limit}, the stationarity Eqs.~\eqref{eq:tfd-phase-i-auxiliary-saddle} give the asymptotic solutions
\begin{equation}\label{eq:tfd-phase-i-saddle-ope-limit}
\begin{aligned}
\zeta_1^\star
&=2w_3-w_1+o\!\left(|w_3-w_1|\right),
\\
\zeta_2^\star
&=2w_1-w_3+o\!\left(|w_3-w_1|\right),
\\
\zeta_3^\star
&=2w_7-w_5+o\!\left(|w_7-w_5|\right),
\\
\zeta_4^\star
&=2w_5-w_7+o\!\left(|w_7-w_5|\right),
\\
\zeta_0^\star
&=\frac{\zeta_3^\star+\zeta_4^\star}{2}
+o\!\left(|w_7-w_5|\right).
\end{aligned}
\end{equation}
Substituting these asymptotic solutions into
Eq.~\eqref{eq:tfd-phase-i-potential} gives
\begin{equation}\label{eq:tfd-phase-i-potential-ope-limit}
\operatorname{Re}\Phi_\star
=
\log\!\left[
\frac{3^6}{2^{10}}
\left|
\frac{\displaystyle\prod_{j=1}^{4}(w_{2j}-w_{2j-1})}
{(w_3-w_1)(w_7-w_5)(w_5-w_1)^2}
\right|
\right]+o(1).
\end{equation}
Substituting Eq.~\eqref{eq:tfd-phase-i-potential-ope-limit}
into Eq.~\eqref{eq:tfd-phase-i-block-product}
and matching to
Eq.~\eqref{eq:tfd-phase-i-block-product-ope}
fixes the normalization:
\begin{equation}\label{eq:tfd-phase-i-normalization-modulus}
|\mathcal N_{\mathrm I}|^2
=
\epsilon^{\frac{8c}{3}\epsilon_{n,m}}
\left(\frac{32}{27}\right)^{\frac{2c}{3}\epsilon_a}.
\end{equation}
Substituting the normalized channel contribution in Eq.~\eqref{eq:tfd-phase-i-conformal-block} into the replica formula \eqref{SR3}, we obtain
\begin{equation}\label{eq:tfd-phase-i-reflected-entropy}
S_{R,\mathrm I}^{(3)}(A:B:C)
=
\frac{c}{3}
\left[
3\log3-\frac{\Phi_\star(w_i)+\bar{\Phi}_\star(\bar{w_i})}{2}
\right].
\end{equation}
Analytically continuing Eq.~\eqref{eq:tfd-mapped-insertions}
via \(\tau_E\to it\) and substituting the resulting coordinates
into Eq.~\eqref{eq:tfd-phase-i-reflected-entropy},
we obtain the real-time reflected multi-entropy. The result agrees numerically with
\((c/3)\mathcal L_{\mathrm{tot-I}}^\star\)
given by Eq.~\eqref{TFD phase 1 bulk},
with absolute differences below \(10^{-12}\)
in \(S_R^{(3)}/c\) for all parameter sets we tested.
For example, for the subsystems and temperature of
Fig.~\ref{fig:tfd-entropy-evolution}, the two agree to better
than \(10^{-15}\) at \(\tau=2\pi t/\beta=5\), where phase I dominates.

\paragraph{Phases \uppercase\expandafter{\romannumeral 2} to \uppercase\expandafter{\romannumeral 5}.} For phases II-V, the eight-point function in Eq.~\eqref{eq:tfd-replica-eight-point} factorizes into two four-point functions, one on each BCFT:
\begin{equation}
    \begin{aligned}
      &\,   \left\langle\prod_{i=1}^{8}\sigma_{g_i}(\xi_i,\bar \xi_i)
 \right\rangle_{\mathrm{T\text{-}BCFT}^{\otimes m n^2}}\\
=&\,  \left\langle\prod_{i=1}^{4}\sigma_{g_i}\left(\xi_i,\bar{\xi}_i\right)\right\rangle_{\mathrm{T\text{-}BCFT}^{\otimes m n^2}}
 \times \left\langle\prod_{i=5}^{8}\sigma_{g_i}\left(\xi_i,\bar{\xi}_i\right)
 \right\rangle_{\mathrm{T\text{-}BCFT}^{\otimes m n^2}}.
    \end{aligned}
\end{equation}
Thermal translation invariance allows us to shift the common Euclidean time in each factor to zero. Using \(g_{9-i}=g_i^{-1}\), we obtain
\begin{equation}
\begin{aligned}
Z_{n^2,m}^{(3)}
={}&
\left\langle
\prod_{i=1}^{4}\sigma_{g_i}(b_i)
\right\rangle_{\mathrm{T\text{-}BCFT}^{\otimes mn^2}}
\left\langle
\prod_{i=1}^{4}\sigma_{g_i^{-1}}(b_i)
\right\rangle_{\mathrm{T\text{-}BCFT}^{\otimes mn^2}}
\\
={}&
\left[
\left\langle
\prod_{i=1}^{4}\sigma_{g_i}(b_i)
\right\rangle_{\mathrm{T\text{-}BCFT}^{\otimes mn^2}}
\right]^2.
\end{aligned}
\end{equation}
The second equality follows from a simultaneous relabeling of the replica sheets that maps \(g_i^{-1}\) to \(g_i\). Applying the conformal map \eqref{eq:tfd-half-plane-map} gives
\begin{equation}
     Z_{n^2,m}^{(3)}
 =\left[\prod_{i=1}^{4}\frac{\beta}{\pi}\cosh^2\left(\frac{\pi b_i}{\beta}\right)\right]^{-2\Delta_{n,m}^{\left(3\right)}} \left(\left\langle\prod_{i=1}^{4}\sigma_{g_i}(\widetilde{b}_i)\right\rangle_{\mathrm{P\text{-}BCFT}^{\otimes m n^2}}\right)^2.
\end{equation}
The Weyl factors cancel in the normalized replica ratio, as explained below Eq.~\eqref{eq:tfd-weyl-correlator}. The single-copy channels correspond to phases I-IV in Sec.~\ref{sec dis field}, respectively. Thus, the reflected multi-entropies in TFD phases II-V are twice the corresponding static results evaluated at \(\widetilde b_i\), thereby reproducing \((c/3)\mathcal L_{\mathrm{tot-}X}\) in Eqs.~\eqref{eq:thermal-LII}--\eqref{eq:thermal-LV}.

\paragraph{Phase \uppercase\expandafter{\romannumeral 6}.} For phase \uppercase\expandafter{\romannumeral 6}, the eight-point function in Eq.~\eqref{eq:tfd-weyl-correlator} factorizes into two two-point functions and a four-point function:
\begin{equation}\label{TFD factor phase 6}
    \begin{aligned}
      &\,   \left\langle\prod_{i=1}^{8}\sigma_{g_i}(w_i,\bar{w}_i)
 \right\rangle_{\mathrm{P\text{-}BCFT}^{\otimes m n^2}}\\
=&\,  \left\langle\prod_{i=1}^{2}\sigma_{g_i}\left(w_i,\bar{w}_i\right)\right\rangle_{\mathrm{P\text{-}BCFT}^{\otimes m n^2}}\times \left\langle\prod_{i=7}^{8}\sigma_{g_i}\left(w_i,\bar{w}_i\right)\right\rangle_{\mathrm{P\text{-}BCFT}^{\otimes m n^2}}\\
 \times&\, \left\langle\prod_{i=3}^{6}\sigma_{g_i}\left(w_i,\bar{w}_i\right)
 \right\rangle_{\mathrm{P\text{-}BCFT}^{\otimes m n^2}}.
    \end{aligned}
\end{equation}
Both two-point factors are evaluated in the bulk OPE channel.
For the $(w_1,w_2)$ pair, the doubling trick with
$\sigma_{g_A^{-1}}\times\sigma_{g_B}
\to\sigma_{g_A^{-1}g_B}$ gives
\begin{equation}\label{two point function tfd 6}
    \begin{aligned}
         &\,\left\langle
 \sigma_{g_A^{-1}}(w_1,\bar{w}_1) \sigma_{g_B}(w_2,\bar{w}_2)
 \right\rangle_{\mathrm{P\text{-}BCFT}^{\otimes m\, n^2}}\\
 =&\,\left\langle
 \sigma_{g_B^{-1}}(-\bar{w}_2 ) \sigma_{g_A}(-\bar{w}_1) \sigma_{g_A^{-1}}(w_1) \sigma_{g_B}(w_2)
 \right\rangle_{\mathrm{CFT}^{\otimes m\, n^2}}\\
 =&\,\left(\frac{\epsilon^2}{\left(w_2-w_1\right)\left(\bar{w}_2-\bar{w}_1\right)}\right)^{\Delta_{n,m}^{\left(3\right)}}\mathcal{A}_{a}^{(3)}\,\widetilde{\mathcal{C}}_{n,m,a}^{\left(3\right)}\, \mathcal{F}_{\Delta_a^{\left(3\right)}}\left(\eta_s\right).
    \end{aligned}
\end{equation}
Here, \(\mathcal F_{\Delta_a^{(3)}}(\eta_s)\) is given by Eq.~\eqref{semi classical block four point} with the cross-ratio \(\eta_s\):
\begin{equation}
    \eta_s=\frac{\left(w_2-w_1\right)\left(\bar{w}_2-\bar{w}_1\right)}{\left(w_2+\bar{w}_1\right)\left(w_1+\bar{w}_2\right)}.
\end{equation}
The OPE channel of the four-point function is
\begin{equation}\label{eq:tfd-phase-6-fourpoint-ope-channel}
    \left(
        \sigma_{g_B^{-1}}\times\sigma_{g_C}
        \rightarrow\sigma_{g_B^{-1}g_C}
    \right)
    \times
    \left(
        \sigma_{g_C^{-1}}\times\sigma_{g_B}
        \rightarrow\sigma_{g_C^{-1}g_B}
    \right)
    \rightarrow \mathrm{id}.
\end{equation}
The contribution of this channel takes the form
\begin{equation}\label{eq:tfd-phase-6-conformal-block}
	\begin{aligned}
		&\,\left\langle\sigma_{g_B^{-1}}\left(w_3,\bar{w}_3\right)\sigma_{g_C}\left(w_4,\bar{w}_4\right)\sigma_{g_C^{-1}}\left(w_5,\bar{w}_5\right)\sigma_{g_B}\left(w_6,\bar{w}_6\right)
 \right\rangle_{\mathrm{P\text{-}BCFT}^{\otimes m n^2}}\\
 =&\,\left\langle\sigma_{g_B^{-1}}\left(w_3,\bar{w}_3\right)\sigma_{g_C}\left(w_4,\bar{w}_4\right)\sigma_{g_C^{-1}}\left(w_5,\bar{w}_5\right)\sigma_{g_B}\left(w_6,\bar{w}_6\right)
 \right\rangle_{\mathrm{CFT}^{\otimes m n^2}}\\
 =&\,\left[\frac{\epsilon^2}{\left(w_3-w_4\right)\left(\bar{w}_3-\bar{w}_4\right)}\right]^{\Delta_{n,m}^{\left(3\right)}}\left[\frac{\epsilon^2}{\left(w_5-w_6\right)\left(\bar{w}_5-\bar{w}_6\right)}\right]^{\Delta_{n,m}^{\left(3\right)}}
 \\ &\quad\times\left(\widetilde{\mathcal{C}}_{n,m,a}^{\left(3\right)}\right)^2 \,\mathcal{F}_{\Delta_a^{\left(3\right)}}\left(\eta_s'\right)\,\bar{\mathcal{F}}_{\Delta_a^{\left(3\right)}}\left(\bar{\eta}_s'\right).
	\end{aligned}
\end{equation}
Here, \(\mathcal F_{\Delta_a^{(3)}}(\eta_s')\) is given by
Eq.~\eqref{semi classical block four point}, with the cross-ratio
\begin{equation}
    \eta_s'=\frac{\left(w_3-w_4\right)\left(w_5-w_6\right)}{\left(w_3-w_5\right)\left(w_4-w_6\right)}.
\end{equation}
Substituting the two- and four-point contributions
\eqref{two point function tfd 6} and
\eqref{eq:tfd-phase-6-conformal-block}
into Eq.~\eqref{TFD factor phase 6}
and taking the replica limits in Eq.~\eqref{SR3}, we obtain
\begin{equation}\label{eq:tfd-phase-6-reflected-entropy}
\begin{aligned}
S_{R,\text{\uppercase\expandafter{\romannumeral 6}}}^{(3)}(A:B:C)
&=\frac{2c}{3}\log\!\left[
\frac{\sqrt{\tanh\left(\frac{b_2}{2z_h}\right)}+\sqrt{\tanh\left(\frac{b_1}{2z_h}\right)}}
{\sqrt{\tanh\left(\frac{b_2}{2z_h}\right)}-\sqrt{\tanh\left(\frac{b_1}{2z_h}\right)}}
\right]\\
&\quad+\frac{2c}{3}\operatorname{arcsinh}\!\left[
\frac{\cosh(t/z_h)}{\sinh\!\left(\frac{b_4-b_3}{2z_h}\right)}
\right]+\frac{2c}{3}\rho_0,
\end{aligned}
\end{equation}
in agreement with the bulk result in Eq.~\eqref{eq:thermal-LVI}.

\paragraph{Phase \uppercase\expandafter{\romannumeral 7}.} For phase \uppercase\expandafter{\romannumeral 7}, the eight-point function in Eq.~\eqref{eq:tfd-weyl-correlator} factorizes into two four-point functions:
\begin{equation}\label{TFD factor phase 7}
    \begin{aligned}
      &\,   \left\langle\prod_{i=1}^{8}\sigma_{g_i}(w_i,\bar{w}_i)
 \right\rangle_{\mathrm{P\text{-}BCFT}^{\otimes m n^2}}\\
=&\, \left\langle\sigma_{g_A^{-1}}\left(w_1,\bar{w}_1\right)\sigma_{g_B}\left(w_2,\bar{w}_2\right)\sigma_{g_B^{-1}}\left(w_7,\bar{w}_7\right)\sigma_{g_A}\left(w_8,\bar{w}_8\right)
 \right\rangle_{\mathrm{CFT}^{\otimes m n^2}}\\
 \times&\,\left\langle\sigma_{g_B^{-1}}\left(w_3,\bar{w}_3\right)\sigma_{g_C}\left(w_4,\bar{w}_4\right)\sigma_{g_C^{-1}}\left(w_5,\bar{w}_5\right)\sigma_{g_B}\left(w_6,\bar{w}_6\right)
 \right\rangle_{\mathrm{CFT}^{\otimes m n^2}}.
    \end{aligned}
\end{equation}
Evaluating both four-point functions in
Eq.~\eqref{TFD factor phase 7} using
Eq.~\eqref{eq:tfd-phase-6-conformal-block}, with the
corresponding insertion labels, and taking the replica
limits in Eq.~\eqref{SR3}, we obtain
\begin{equation}\label{eq:tfd-phase-7-reflected-entropy}
S_{R,\text{\uppercase\expandafter{\romannumeral 7}}}^{(3)}(A:B:C)
=\frac{2c}{3}\operatorname{arcsinh}\!\left[
\frac{\cosh(t/z_h)}{\sinh\!\left(\frac{b_2-b_1}{2z_h}\right)}
\right]
+\frac{2c}{3}\operatorname{arcsinh}\!\left[
\frac{\cosh(t/z_h)}{\sinh\!\left(\frac{b_4-b_3}{2z_h}\right)}
\right],
\end{equation}
in agreement with the bulk result in Eq.~\eqref{eq:thermal-LVII}.

\paragraph{Phase \uppercase\expandafter{\romannumeral 8}.} For phase \uppercase\expandafter{\romannumeral 8}, shown in the eighth panel of Fig.~\ref{fig:tfd-nine-webs}, the corresponding nested bulk OPE channel is
\begin{equation}\label{eq:tfd-phase-viii-ope-channel}
\begin{tikzpicture}[baseline=(fusion.center),line width=.4pt]
\node[anchor=east,inner sep=0pt] (upper) at (0,.42) {$\displaystyle
\sigma_{g_A^{-1}}\times
\left(
\sigma_{g_B}\times
\left(\sigma_{g_B^{-1}}\times\sigma_{g_C}
\rightarrow\sigma_{g_B^{-1}g_C}\right)
\rightarrow\sigma_{g_C}
\right)
\rightarrow\sigma_{g_A^{-1}g_C}
$};
\node[anchor=east,inner sep=0pt] (lower) at (0,-.42) {$\displaystyle
\left(
\left(\sigma_{g_C^{-1}}\times\sigma_{g_B}
\rightarrow\sigma_{g_C^{-1}g_B}\right)
\times\sigma_{g_B^{-1}}
\rightarrow\sigma_{g_C^{-1}}
\right)
\times\sigma_{g_A}
\rightarrow\sigma_{g_C^{-1}g_A}
$};
\coordinate (join) at (.42,0);
\node[anchor=west,inner sep=1pt] (fusion) at (.88,0) {$\mathrm{id}$};
\draw (upper.east) -- ++(5pt,0) -- (join);
\draw (lower.east) -- ++(5pt,0) -- (join);
\draw[-{Latex[length=3pt,width=3pt]}] (join) -- (fusion.west);
\end{tikzpicture}
\end{equation}
The contribution of this channel takes the form
\begin{equation}\label{eq:tfd-phase-viii-conformal-block}
	\begin{aligned}
		&\,\left\langle\prod_{i=1}^{8}\sigma_{g_i}(w_i,\bar w_i)
 \right\rangle_{\mathrm{P\text{-}BCFT}^{\otimes m n^2}}\\
 =&\,\left\langle\prod_{i=1}^{8}\sigma_{g_i}(w_i,\bar w_i)
 \right\rangle_{\mathrm{CFT}^{\otimes m n^2}}\\
 =& \,  \left(\widetilde{\mathcal{C}}_{n,m,a}^{\left(3\right)}\right)^6 \,\mathcal{F}_{\text{VIII}}\left(w_i,\epsilon_{n,m},\epsilon_{a}\right)\,\bar{\mathcal{F}}_{\text{VIII}}\left(\bar{w}_i,\epsilon_{n,m},\epsilon_{a}\right).
	\end{aligned}
\end{equation}
The normalized block $\mathcal F_{\mathrm{VIII}}$ is specified
by Eqs.~\eqref{eq:tfd-phase-viii-block-unnormalized}
and \eqref{eq:tfd-phase-viii-block-normalization}.
Substituting it into
Eq.~\eqref{eq:tfd-phase-viii-conformal-block}
and taking the replica limits in Eq.~\eqref{SR3}, we obtain
\begin{equation}\label{eq:tfd-phase-8-reflected-entropy}
S_{R,\text{\uppercase\expandafter{\romannumeral 8}}}^{(3)}(A:B:C)
=\frac{4c}{3}\operatorname{arcsinh}\!\left[\sqrt{
\frac{\sinh\!\left(\frac{b_4-b_1}{2z_h}\right)
\sinh\!\left(\frac{b_3-b_2}{2z_h}\right)}
{\sinh\!\left(\frac{b_2-b_1}{2z_h}\right)
\sinh\!\left(\frac{b_4-b_3}{2z_h}\right)}}\right]
+\frac{2c}{3}\operatorname{arcsinh}\!\left[
\frac{\cosh(t/z_h)}{\sinh\!\left(\frac{b_2-b_1}{2z_h}\right)}
\right],
\end{equation}
in agreement with the bulk result in Eq.~\eqref{eq:thermal-LVIII}.

\paragraph{Phase \uppercase\expandafter{\romannumeral 9}.}
For phase IX, shown in the ninth panel of Fig.~\ref{fig:tfd-nine-webs}, we follow the phase-VIII calculation presented in Appendix~\ref{appendix TFD VIII}. We replace the monodromy contours \(\Gamma_{34}\) and \(\Gamma_{234}\) with \(\Gamma_{12}\) and \(\Gamma_{123}\), and  \(\Gamma_{56}\) and \(\Gamma_{567}\) with \(\Gamma_{78}\) and \(\Gamma_{678}\). The corresponding OPE channel is
\begin{equation}\label{eq:tfd-phase-ix-ope-channel}
\begin{tikzpicture}[baseline=(fusion.center),line width=.4pt]
\node[anchor=east,inner sep=0pt] (upper) at (0,.42) {$\displaystyle
\left(
\left(\sigma_{g_A^{-1}}\times\sigma_{g_B}
\rightarrow\sigma_{g_A^{-1}g_B}\right)
\times\sigma_{g_B^{-1}}
\rightarrow\sigma_{g_A^{-1}}
\right)
\times\sigma_{g_C}
\rightarrow\sigma_{g_A^{-1}g_C}
$};
\node[anchor=east,inner sep=0pt] (lower) at (0,-.42) {$\displaystyle
\sigma_{g_C^{-1}}\times
\left(
\sigma_{g_B}\times
\left(\sigma_{g_B^{-1}}\times\sigma_{g_A}
\rightarrow\sigma_{g_B^{-1}g_A}\right)
\rightarrow\sigma_{g_A}
\right)
\rightarrow\sigma_{g_C^{-1}g_A}
$};
\coordinate (join) at (.42,0);
\node[anchor=west,inner sep=1pt] (fusion) at (.88,0) {$\mathrm{id}$};
\draw (upper.east) -- ++(5pt,0) -- (join);
\draw (lower.east) -- ++(5pt,0) -- (join);
\draw[-{Latex[length=3pt,width=3pt]}] (join) -- (fusion.west);
\end{tikzpicture}
\end{equation}
Solving the monodromy constraints and fixing the block
normalization in the corresponding nested OPE limit gives
\begin{equation}\label{eq:tfd-phase-9-reflected-entropy}
S_{R,\text{\uppercase\expandafter{\romannumeral 9}}}^{(3)}(A:B:C)
=\frac{4c}{3}\operatorname{arcsinh}\!\left[\sqrt{
\frac{\sinh\!\left(\frac{b_4-b_1}{2z_h}\right)
\sinh\!\left(\frac{b_3-b_2}{2z_h}\right)}
{\sinh\!\left(\frac{b_2-b_1}{2z_h}\right)
\sinh\!\left(\frac{b_4-b_3}{2z_h}\right)}}\right]+\frac{2c}{3}\operatorname{arcsinh}\!\left[
\frac{\cosh(t/z_h)}{\sinh\!\left(\frac{b_4-b_3}{2z_h}\right)}
\right],
\end{equation}
in agreement with the bulk result in Eq.~\eqref{eq:thermal-LIX}.

\paragraph{Summary.} Table~\ref{tab:tfd-channels} summarizes the channels and the corresponding BCFT and bulk expressions. All BCFT results agree with the corresponding bulk calculations.

\begin{table}[htbp]
\centering\small
\renewcommand{\arraystretch}{1.15}
\begin{tabular}{@{}lcccc@{}}
\toprule
Phase & Channel or factorization & $\log g_b$ coefficient & BCFT & Bulk\\
\midrule
I & \eqref{TFD OPE channel 1} & $0$ & \eqref{eq:tfd-phase-i-reflected-entropy} & \eqref{TFD phase 1 bulk}\\
II--V & two copies of disjoint I--IV at $\widetilde b_i$ & $4,4,4,8$ & Sec.~\ref{sec TFD field cal} & \eqref{eq:thermal-LII}--\eqref{eq:thermal-LV}\\
VI & \eqref{TFD factor phase 6} & $4$ & \eqref{eq:tfd-phase-6-reflected-entropy} & \eqref{eq:thermal-LVI}\\
VII & \eqref{TFD factor phase 7} & $0$ & \eqref{eq:tfd-phase-7-reflected-entropy} & \eqref{eq:thermal-LVII}\\
VIII & \eqref{eq:tfd-phase-viii-ope-channel} & $0$ & \eqref{eq:tfd-phase-8-reflected-entropy} & \eqref{eq:thermal-LVIII}\\
IX & \eqref{eq:tfd-phase-ix-ope-channel} & $0$ & \eqref{eq:tfd-phase-9-reflected-entropy} & \eqref{eq:thermal-LIX}\\
\bottomrule
\end{tabular}
\caption{Summary of the BCFT and bulk results for the reflected multi-entropy
in the TFD state.}
\label{tab:tfd-channels}
\end{table}

\section{Summary and discussion}\label{sec:discussion}

In this paper, we studied the tripartite reflected multi-entropy
in holographic BCFT$_2$ from both the bulk and boundary perspectives. On the gravity side, we
combined the minimal brane-web prescription
\cite{Yuan:2024yfg} with homology relative to the EOW brane
\cite{Basu:2026yir}, and analyzed webs that can terminate on
both the RT surface and the EOW brane.
In the vacuum state, we classified five candidate webs for adjacent
subsystems and four for disjoint subsystems with a connected
entanglement wedge, and compared their contributions with
semiclassical BCFT replica channels. On the field-theory side, we
expressed the replica partition functions as BCFT twist correlators and mapped them to
chiral correlators with the doubling trick. We then evaluated the semiclassical blocks of the 
nested OPE channels that the web topologies suggest, using a perturbative monodromy
method adapted to the ordered replica limits. Each channel reproduced the corresponding
bulk phase, including the dependence on the endpoints and the boundary-entropy terms.
We also extended the analysis to the TFD state of two BCFTs,
where we studied nine candidate topologies within the class
of left--right reflection-symmetric irreducible webs. A connected double-Y web threading the Einstein--Rosen
bridge can dominate during the time evolution.

\paragraph{Phase structure within a fixed entanglement wedge.}
A central feature of our results is that the reflected
multi-entropy can undergo phase transitions while
the RT surface of $ABC$ remains unchanged.
These transitions arise from competition between
different web configurations inside the same
entanglement wedge.
Reflected multi-entropy thus resolves changes in
the internal partition of the wedge that are not
captured by $S(ABC)$, extending the geometric perspective
provided by the EWCS for bipartite correlations
\cite{Dutta:2019gen,Takayanagi:2017knl,Basu:2026emp}.
The dependence of the phase diagrams on the brane
tension further illustrates how the boundary condition
affects this competition.
An interesting next step is to investigate how these
transitions are reflected in the multipartite Markov
gap and genuine reflected multi-entropy
\cite{Iizuka:2025elr}, which may clarify the
information-theoretic significance of the different
web phases.

\paragraph{Wormhole-crossing webs and time dependence.}
The TFD results provide a dynamical realization of this phase competition within a fixed entanglement wedge. In the connected-wedge regime of Sec.~\ref{Sec TFD RME}, the RT surface of $ABC$ consists of one-sided geodesics, so the entanglement entropy $S(ABC)$ does not depend on time. Nevertheless, several candidate webs contain segments that cross the Einstein--Rosen bridge. These are either opposite-exterior RT-to-RT geodesics (phases VI--IX) or the internal edge of the double-Y web (phase I), and their lengths grow with time, as Hartman--Maldacena surfaces do \cite{Hartman:2013qma}. In the examples of Fig.~\ref{fig:tfd-entropy-evolution}, the reflected multi-entropy first grows through wormhole-crossing geodesics. The connected double-Y web then dominates. Finally, the reflected multi-entropy saturates when the webs on the two exteriors separate from each other and end on the EOW brane. This sequence resembles the Page-like curves found for the entanglement entropy and the reflected entropy in BCFT black-hole models \cite{Rozali:2019day,Sully:2020pza,Basu:2023jtf,Basu:2026emp,Li:2020ceg,Geng:2021iyq,Geng:2021PhaseStructure,Geng:2022dua}, but here all the transitions take place within a fixed entanglement wedge. The intermediate dominance of the double-Y web shows that tripartite correlations of the canonically purified state can be carried through the wormhole. This agrees with recent observations that multi-entropy-type quantities keep probing the growth of the Einstein--Rosen bridge after the bipartite entropies saturate \cite{Basu:2026yir,Anegawa:2026yee,Anegawa:2026hjf}.

Figure~\ref{fig:tfd-rho0} shows how the transition times depend on the brane tension: the brane-anchored phases are delayed as $\rho_0$ grows, and the double-Y web dominates only above a threshold tension. It would be interesting to map out the dependence on the subsystem sizes as well, and to determine whether a symmetry-breaking web that crosses the bridge can ever dominate. One could also relate the late-time saturation to the multipartite structure of the radiation in island models \cite{Almheiri:2019yqk,Iizuka:2024pzm}.

\paragraph{Replica limits and semiclassical channels.}
Our BCFT analysis relies on the ordered replica limits:
$n\to1$ at fixed $m$, followed by $m\to1$, as in
the definitions of the reflected entropy
\cite{Dutta:2019gen} and of its multipartite generalization
\cite{Yuan:2024yfg}. In the perturbative framework of Sec.~\ref{sec Perturbative framework},
this order is implemented by first expanding in $\epsilon_a$ at fixed
nonzero $\epsilon_{n,m}$ and then expanding the relevant coefficients
near $\epsilon_{n,m}=0$. The coefficients $C_i^{(1,0)}$ determine the
position dependence of the reflected multi-entropy, while the additive
constants are fixed by the OPE coefficients and conformal-block
normalization.

Several points deserve further study.
First, we have not shown that the channels we identified
dominate the replica correlators for all even $m$
before the continuation.
For the reflected entropy, the continuation in $m$
is known to be subtle near phase transitions, where
non-perturbative effects smooth out the leading-order
discontinuities \cite{Akers:2021pvd,Akers:2022max}.
We expect similar effects for the reflected multi-entropy.

Second, multi-entropy-type replica geometries can break
replica symmetry at integer $n>2$
\cite{Penington:2022dhr,Hu:2026bhg}, and the continuation
to $n=1$ is not unique in general \cite{Akella:2026nbc}.
Our results, like those of
Refs.~\cite{Gadde:2022cqi,Yuan:2024yfg}, should therefore
be read as statements about the semiclassical saddles
relevant near $n=1$. Away from $m=1$, the R\'enyi reflected multi-entropy
should be dual to brane webs in a geometry backreacted
by cosmic branes, which would generalize the analysis
of the R\'enyi reflected entropy in AdS/BCFT
\cite{Dong:2016fnf,Ahn:2024dpc}.
Our perturbative framework keeps $\epsilon_{n,m}$
finite at intermediate steps, so it may be a convenient
starting point for such an analysis.
Independent checks would also be valuable, for example
in random tensor networks with boundaries, building
on Refs.~\cite{Hu:2026bhg,Hayden:2016cfa,Akers:2024pgq},
or in lattice models with boundaries, extending
the lattice studies of the multi-entropy in
Refs.~\cite{Harper:2025uui,Tasuki:2026hti}.
Another possible approach is to extend the large-$c$ CFT-ensemble derivation of the RT formula for multi-boundary black holes \cite{Bao:2025plr} and its BCFT generalization, which also describes multi-interval entanglement and replica wormholes \cite{Geng:2025efs}, to the canonical purification and multipartite replica contractions considered here.

\paragraph{Future directions.}
Several extensions suggest themselves.
\begin{itemize}
\item \emph{Braneworld and islands.} We treated the EOW brane as a boundary of the bulk. In the braneworld description, the brane carries dynamical gravity, and RT surfaces ending on it are reinterpreted as islands. Such an extension should account for the role of the graviton mass in island formation and information encoding \cite{Geng:2020qvw,Geng:2025rov}, as well as the constraints on braneworld effective theories from entropy positivity and causal wedge inclusion \cite{Geng:2023Constraints}. It would be natural to formulate an island formula for the reflected multi-entropy and to compare it with a defect-extremal-web prescription, generalizing the defect-extremal-surface constructions \cite{Deng:2020ent,Basu:2026emp,Chandrasekaran:2020qtn,Li:2021dmf}, along the lines of the bipartite analyses in Refs.~\cite{Basu:2024xjq,Basu:2025sqk,Dey:2025dlj}. We will investigate this direction in forthcoming work~\cite{BasuWenXu:ReflectedMultiEntropyIslands}.
\item \emph{Covariant brane webs.} Extending the present TFD analysis to more general time-dependent backgrounds would require a covariant brane-web prescription. A formulation based on maximin brane webs \cite{Wall:2012uf,Anegawa:2026hjf} may provide a suitable generalization of the covariant EWCS \cite{Afrasiar:2022wzn,Wen:2022jxr}. Such a prescription would allow studies of global and local quenches \cite{Calabrese:2005in,Kudler-Flam:2020url,Ju:2026lst,Fujiki:2026qdt} and of holographic moving mirrors \cite{Akal:2020twv,BasakKumar:2022stg}.
\item \emph{Other setups.} The same methods apply to interface CFTs \cite{Kusuki:2022bic,Basak:2023bnc}, to BCFTs with several boundaries \cite{Geng:2021iyq}, to wedge holography \cite{Akal:2020wfl}, and to more than three parties. In the wedge setting, brane fluctuations induce two-dimensional dilaton gravity, including Jackiw--Teitelboim gravity \cite{Geng:2022JT,Geng:2022AdS2}, providing a concrete arena for studying how dynamical branes modify the reflected multi-entropy.
\item \emph{Gravitational anomalies.} A gravitational Chern--Simons term in the bulk modifies the holographic entanglement entropy \cite{Castro:2014tta} and the EWCS dual to the reflected entropy \cite{Basu:2022nds}. Chern--Simons formulations, in which entanglement is computed by Wilson lines \cite{Ammon:2013hba} and multi-entropy by linking \cite{Yuan:2025dgx}, may provide a natural framework for the multipartite generalization.
\end{itemize}

\acknowledgments

We would like to thank Yiwei Zhong for useful discussions and comments on the draft. The authors are supported by the NSFC Grant No. 12447108 and the Shing-Tung Yau Center of Southeast University. MX is supported by the SEU Innovation Capability Enhancement Plan for Doctoral Students
(Grant No.~CXJH\_SEU 26163).

During the preparation of this work, the authors used ChatGPT (OpenAI) as an AI assistant. It was used to review the manuscript, to carry out independent numerical checks of the bulk and BCFT results, including the comparison for the double-Y phase in Sec.~\ref{sec TFD field cal}, to generate Fig.~\ref{fig:tfd-entropy-evolution}(b), and to help edit the text. The authors reviewed, verified and edited all AI-assisted content and take full responsibility for the content of this paper.

\appendix
\addtocontents{toc}{\protect\setcounter{tocdepth}{1}}

\section{Geodesic lengths}\label{app:geodesics}

This appendix collects the geodesic lengths used in the main text. Appendix~\ref{app:direct-geodesics} derives the segments of the vacuum webs of Sec.~\ref{sec:zero} directly in Poincar\'e coordinates. Appendix~\ref{app:embedding} gives coordinate-independent expressions in embedding space, which we use for the TFD configurations of Sec.~\ref{Sec TFD RME}.

\subsection{Segments in Poincar\'e coordinates}\label{app:direct-geodesics}
We derive the five geodesic segments shown in Figs.~\ref{fig:adjacent-webs} and \ref{fig:separated-webs}. For any two spacelike-separated bulk points $P_1=(t_1,x_1,z_1)$ and $P_2=(t_2,x_2,z_2)$ in Poincaré AdS$_3$, the geodesic length is given by
\begin{equation}\label{eq:appB-bulk-distance}
 \mathcal{L}(P_1,P_2)
 =\arccosh\left[\frac{-(t_1-t_2)^2+(x_1-x_2)^2+z_1^2+z_2^2}{2z_1z_2}\right].
\end{equation}

\subsubsection{Segment \texorpdfstring{$pU$}{pU}}
\label{app:direct-pU}

For the configuration in Fig.~\ref{fig:adjacent-webs}(a), parameterize the endpoint $U$ on the RT surface as
\begin{equation}\label{eq:appB-pU-param}
 x_U=b_3\cos\phi,\quad z_U=b_3\sin\phi.
\end{equation}
The geodesic distance is
\begin{equation}\label{eq:appB-pU-distance}
 \mathcal{L}(p,U)
 =\log\!\left[
 \frac{p^2+b_3^2-2pb_3\cos\phi}{\epsilon b_3\sin\phi}
 \right].
\end{equation}
Extremizing in $\phi$ gives
\begin{equation}\label{eq:appB-pU-stationary}
 \partial_\phi\mathcal{L}\left(p,U\right)=0
 \Rightarrow
 \cos\phi=\frac{2pb_3}{p^2+b_3^2}.
\end{equation}
At the stationary point, the endpoint coordinates are
\begin{equation}\label{eq:appB-pU-result}
  x_U=\frac{2pb_3^2}{p^2+b_3^2},\quad
  z_U=\frac{b_3(p^2-b_3^2)}{p^2+b_3^2},
\end{equation}
and the corresponding geodesic distance reads
\begin{equation}\label{LpU}
	\mathcal{L}(p,U)
  =\log\left(\frac{p^2-b_3^2}{b_3\epsilon}\right).
\end{equation}

\subsubsection{Segment \texorpdfstring{$b_2U$}{b2 U}}
\label{app:direct-b2U}

For the configuration in Fig.~\ref{fig:adjacent-webs}(e), the parameterization in Eq.~\eqref{eq:appB-pU-param} gives the geodesic length
\begin{equation}\label{eq:appB-b2U-distance}
 \mathcal{L}(b_2,U)
 =\log\!\left[
 \frac{b_2^2+b_3^2-2b_2b_3\cos\phi}{\epsilon b_3\sin\phi}
 \right].
\end{equation}
Extremizing in $\phi$ gives
\begin{equation}\label{eq:appB-b2U-stationary}
 \partial_\phi\mathcal{L}\left(b_2,U\right)=0
\Rightarrow
 \cos\phi=\frac{2b_2b_3}{b_2^2+b_3^2}.
\end{equation}
At the stationary point, the endpoint coordinates are
\begin{equation}\label{eq:appB-b2U-result}
  x_U=\frac{2b_2b_3^2}{b_2^2+b_3^2},\quad
  z_U=\frac{b_3(b_3^2-b_2^2)}{b_2^2+b_3^2},
\end{equation}
and the corresponding geodesic distance reads
\begin{equation}\label{Lb2U}
	\mathcal{L}(b_2,U)
  =\log\left(\frac{b_3^2-b_2^2}{b_3\epsilon}\right).
\end{equation}

\subsubsection{Segment \texorpdfstring{$\pone U_1$}{p1 U1}}
\label{app:direct-pU1}

For the configuration in Fig.~\ref{fig:separated-webs}(a), parameterize
$U_1$ on the RT surface as
\begin{equation}\label{eq:appB-pU1-param}
  x_{U_1}=\frac{b_1+b_2}{2}+\frac{b_2-b_1}{2}\cos\phi,\quad
  z_{U_1}=\frac{b_2-b_1}{2}\sin\phi.
\end{equation}
The geodesic distance is
\begin{equation}\label{eq:appB-pU1-distance}
	\mathcal{L}\left(\pone,U_1\right)=\log\left[\frac{\left(\pone-b_1\right)^2+\left(\pone-b_2\right)^2-\left(b_2-b_1\right)\left(2\pone-b_1-b_2\right)\cos\phi}{\epsilon\left(b_2-b_1\right)\sin\phi}\right].
\end{equation}
Its stationary point satisfies
\begin{equation}\label{eq:appB-pU1-stationary}
 \partial_\phi\mathcal{L}\left(\pone,U_1\right)=0
\Rightarrow
 \cos\phi=
 \frac{(b_2-b_1)(2\pone-b_1-b_2)}{(\pone-b_1)^2+(\pone-b_2)^2}.
\end{equation}
Substitution gives the coordinates
\begin{equation}\label{eq:appB-pU1-result}
	x_{U_1}=
  \frac{\pone^2(b_1+b_2)-4b_1b_2\pone+b_1b_2(b_1+b_2)}
  {(\pone-b_1)^2+(\pone-b_2)^2},\quad
  z_{U_1}=
  \frac{(b_2-b_1)(\pone-b_1)(b_2-\pone)}{(\pone-b_1)^2+(\pone-b_2)^2},
\end{equation}
and the corresponding geodesic distance:
\begin{equation}\label{LpU1}
  \mathcal{L}(\pone,U_1)=
  \log\left[\frac{2(\pone-b_1)(b_2-\pone)}{(b_2-b_1)\epsilon}\right].
\end{equation}

\subsubsection{Segment \texorpdfstring{$\yQone U_1$}{y1 U1}}
\label{app:direct-q1U1}

For the configuration in Fig.~\ref{fig:separated-webs}(d),
parametrize the endpoint on the EOW brane as
$(x_{\yQone},z_{\yQone})=(-\yQone\sin\theta,\yQone\cos\theta)$,
with $\yQone>0$. Together with the parametrization of $U_1$
in Eq.~\eqref{eq:appB-pU1-param}, the bulk distance formula
\eqref{eq:appB-bulk-distance} gives
\begin{equation}
\mathcal{L}(U_1,\yQone)=\arccosh\frac{2 \yQone^2+b_1^2+b_2^2+(b_2^2-b_1^2)\cos\phi+2 \yQone\left(b_1+b_2+(b_2-b_1)\cos\phi\right)\sin\theta}{2 \yQone(b_2-b_1)\sin\phi\cos\theta}.
\end{equation}
Its stationary point satisfies
\begin{equation}\label{eq:appB-q1U1-stationary}
 \partial_\phi\mathcal{L}\left(U_1,\yQone\right)= \partial_{\yQone}\mathcal{L}\left(U_1,\yQone\right)=0
\Rightarrow
 \cos\phi=
 \frac{b_1-b_2}{b_1+b_2},\quad \yQone=\sqrt{b_1 b_2}.
\end{equation}
Substitution gives the coordinates
\begin{equation}\label{eq:appB-q1U1-result}
	x_{U_1}=\frac{2 b_1 b_2}{b_1+b_2},\quad
  z_{U_1}=
  \frac{\left(b_2-b_1\right)\sqrt{b_1 b_2}}{b_1+b_2},
\end{equation}
and the corresponding geodesic distance:
\begin{equation}\label{LU1q1}
  \mathcal{L}(U_1,\yQone)=
  \log\left(\frac{\sqrt{b_2}+\sqrt{b_1}}
  {\sqrt{b_2}-\sqrt{b_1}}\right)+\rho_0.
\end{equation}

\subsubsection{Segment \texorpdfstring{$U_1U_2$}{U1 U2}}
\label{app:direct-U1U2}

For the configuration in Fig.~\ref{fig:separated-webs}(b) and (c), parameterize the endpoints $U_1$ and $U_2$ on the RT surfaces as
\begin{equation}\label{eq:appB-U1U2-param}
	\begin{aligned}
		x_{U_1}=\frac{b_1+b_2}{2}+\frac{b_2-b_1}{2}\cos\phi,\quad
  z_{U_1}=\frac{b_2-b_1}{2}\sin\phi.\\
  x_{U_2}=\frac{b_3+b_4}{2}+\frac{b_4-b_3}{2}\cos\psi,\quad
  z_{U_2}=\frac{b_4-b_3}{2}\sin\psi.
	\end{aligned}
\end{equation}
The geodesic distance between $U_1$ and $U_2$ is given by
\begin{equation}
\mathcal{L}\left(U_1,U_2\right)=\arccosh\left[\frac{
\Delta^2+\delta_1^2+\delta_2^2
-2\Delta\delta_1\cos\phi
+2\Delta\delta_2\cos\psi
-2\delta_1\delta_2\cos\phi\cos\psi
}{
2\delta_1\delta_2\sin\phi\sin\psi
}\right],
\end{equation}
where
\begin{equation}
	\delta_1=b_2-b_1,\quad \delta_2=b_4-b_3,\quad \Delta=b_3+b_4-b_1-b_2.
\end{equation}
Its stationary point satisfies
\begin{equation}\label{eq:appB-U1U2-stationary}
 \partial_\phi\mathcal{L}\left(U_1,U_2\right)= \partial_\psi\mathcal{L}\left(U_1,U_2\right)=0
\Rightarrow
 \cos\phi=
 \frac{2\Delta \delta_1}{\Delta^2+\delta_1^2-\delta_2^2},\, \cos\psi=
 -\frac{2\Delta \delta_2}{\Delta^2+\delta_2^2-\delta_1^2}.
\end{equation}
Substitution gives the corresponding geodesic distance:
\begin{equation}\label{LU1U2}
  \mathcal{L}(U_1,U_2)=\arccosh\left[1+\frac{2\left(b_3-b_2\right)\left(b_4-b_1\right)}{\left(b_2-b_1\right)\left(b_4-b_3\right)}\right].
\end{equation}

\subsection{Distances in embedding coordinates}\label{app:embedding}

The AdS$_3$ bulk geometry can be embedded as a codimension-one submanifold in $\mathbb R^{2,2}$, equipped with the metric
\begin{equation}
    ds^2=\eta_{AB}dX^A dX^B,\quad \eta_{AB}=\text{diag}\left(-1,-1,1,1\right),
\end{equation}
subject to the embedding constraint
\begin{equation}
    X\cdot X=\eta_{AB} X^A X^B =-\left(X^0\right)^2-\left(X^1\right)^2+\left(X^2\right)^2+\left(X^3\right)^2=-1.
\end{equation}
The length of a spacelike geodesic connecting two bulk points \(X\) and \(X'\) is given by
\begin{equation}\label{geodesic distance embedding}
    \mathcal{L}\left(X,X'\right)=\text{arccosh}\left(-X \cdot X'\right).
\end{equation}
In the Kruskal coordinates used in
Eq.~\eqref{eq:kruskal-metric}, the eternal black hole
has the embedding
\begin{equation}\label{embedding coordinates eternal}
    \begin{aligned}
         X^0=&\frac{1-uv}{1+uv}\cosh\!\left(\frac{x}{z_h}\right),\quad
X^1=&\frac{u+v}{1+uv},\\
X^2=&\frac{1-uv}{1+uv}\sinh\!\left(\frac{x}{z_h}\right),\quad
X^3=&\frac{v-u}{1+uv}.
    \end{aligned}
\end{equation}
Substituting Eq.~\eqref{embedding coordinates eternal} into Eq.~\eqref{geodesic distance embedding} gives
\begin{equation}\label{distance two bulk points}
    \mathcal L\left((u,v,x),(u',v',x')\right)
=
\operatorname{arccosh}\!\left[
\frac{
2(uv'+vu')
+(1-uv)(1-u'v')
\cosh\!\left(\frac{x-x'}{z_h}\right)
}{
(1+uv)(1+u'v')
}
\right].
\end{equation}

\subsubsection{Minimal distance from a bulk point to a geodesic}

A spacelike geodesic anchored at the boundary points \(X_1\) and \(X_2\) can be parametrized as\footnote{Expressions involving boundary endpoints are understood in the boundary limit: we regulate the endpoints at $z=\epsilon$, evaluate the geodesic quantities, and retain their leading contributions as $\epsilon\to0$. The boundary embedding coordinates displayed below likewise retain only their leading terms and are not exact finite-cutoff coordinates.}
\begin{equation}\label{X1X2 geodesic}
    X_{12}^A\left(\lambda\right)=\frac{X_1^A e^{-\lambda}+X_2^A e^\lambda}{\sqrt{-2 X_1\cdot X_2}},\quad \lambda\in \mathbb R.
\end{equation}
For a fixed bulk point $X_3$, the minimal distance to the geodesic $X_{12}$ is~\cite{Basu:2023jtf}:
\begin{equation}\label{minimal distance a bulk a geodesic}
    \mathcal{L}_{\text{min}}\left(X_3,X_{12}\right)=\operatorname{arccosh}\left(
\sqrt{\frac{2\xi_{13}\xi_{23}}{\xi_{12}}}\right),\quad \xi_{ij}=-X_i\cdot X_j.
\end{equation}
For a right boundary point \(b_i\) at \(t_R=t\) and \(z=\epsilon\), substituting Eq.~\eqref{eq:kruskal-transform-1} into Eq.~\eqref{embedding coordinates eternal} gives
\begin{equation}\label{embeddd coord b1 b2}
    X_{b_i}
    =\frac{z_h}{\epsilon}
    \left(
        \cosh\frac{b_i}{z_h},\,
        \sinh\frac{t}{z_h},\,
        \sinh\frac{b_i}{z_h},\,
        \cosh\frac{t}{z_h}
    \right),\quad i=1,\cdots,4.
\end{equation}
For the bulk point $V=(u_1,v_1,x_1)$ and the geodesic
anchored at $(b_1,b_2)_R$, substituting
Eqs.~\eqref{embedding coordinates eternal}
and \eqref{embeddd coord b1 b2} into
Eq.~\eqref{minimal distance a bulk a geodesic} gives
\begin{equation}\label{minimal distance V1 U1 phase 1 TFD}
    \mathcal{L}(V,U_1)
    =\operatorname{arccosh}\!\left[
    \frac{
        \sqrt{
            \displaystyle\prod_{i=1}^{2}
            \left[
                (1-u_1v_1)\cosh\!\left(\frac{x_1-b_i}{z_h}\right)
                +u_1e^{t/z_h}-v_1e^{-t/z_h}
            \right]
        }
    }{
        (1+u_1v_1)\sinh\!\left(\frac{b_2-b_1}{2z_h}\right)
    }
    \right],
\end{equation}
where \(U_1\) is the minimizing point on that geodesic.

\subsubsection{Minimal distance between two geodesics}

Consider two disjoint spacelike geodesics anchored at
the boundary pairs $(X_1,X_2)$ and $(X_3,X_4)$.
The minimal distance between them follows from the corresponding result of Ref.~\cite{Basu:2023jtf} after relabeling the endpoints:
\begin{equation}\label{mini dist two geodesics}
    \mathcal L_{\min}(X_{12},X_{34})
=
\operatorname{arccosh}\!\left[
\frac{
\sqrt{\xi_{14}\xi_{23}}
+\sqrt{\xi_{13}\xi_{24}}
}{
\sqrt{\xi_{12}\xi_{34}}
}
\right].
\end{equation}
For the geodesics anchored at \((b_1,b_2)_R\) and \((b_3,b_4)_R\), substituting Eq.~\eqref{embeddd coord b1 b2} into Eq.~\eqref{mini dist two geodesics} gives
\begin{equation}\label{eq:BTZ-same-exterior-distance}
    \mathcal L_{\min}\left((b_1,b_2)_R,(b_3,b_4)_R\right)
    =2\operatorname{arcsinh}\!\left(\sqrt{
    \frac{
        \sinh\!\left(\frac{b_4-b_1}{2z_h}\right)
        \sinh\!\left(\frac{b_3-b_2}{2z_h}\right)
    }{
        \sinh\!\left(\frac{b_2-b_1}{2z_h}\right)
        \sinh\!\left(\frac{b_4-b_3}{2z_h}\right)
    }
    }\right).
\end{equation}
Similarly, for a left boundary point \(b_i\) at \(t_L=-t\), substituting Eq.~\eqref{eq:kruskal-transform-3} into Eq.~\eqref{embedding coordinates eternal} gives
\begin{equation}\label{embeddd coord b1 b2 left}
    X_{b_i}
    =\frac{z_h}{\epsilon}
    \left(
        \cosh\frac{b_i}{z_h},\,
        \sinh\frac{t}{z_h},\,
        \sinh\frac{b_i}{z_h},\,
        -\cosh\frac{t}{z_h}
    \right),\quad i=1,\cdots,4.
\end{equation}
For the geodesics anchored at \((b_1,b_2)_R\) and \((b_1,b_2)_L\), substituting Eqs.~\eqref{embeddd coord b1 b2} and \eqref{embeddd coord b1 b2 left} into Eq.~\eqref{mini dist two geodesics} gives
\begin{equation}\label{eq:BTZ-opposite-exterior-distance}
    \mathcal L_{\min}\left((b_1,b_2)_R,(b_1,b_2)_L\right)
    =2\operatorname{arcsinh}\!\left[\frac{\cosh\left(t/z_h\right)}{\sinh\left(\frac{b_2-b_1}{2z_h}\right)}\right].
\end{equation}

\section{Monodromy calculations for the remaining channels}\label{appendix mono remaining}

\subsection{Adjacent phase III}\label{appendix adj phase 3 conformal}

\begin{figure}[t]
 \centering
 \includegraphics[width=.92\linewidth]{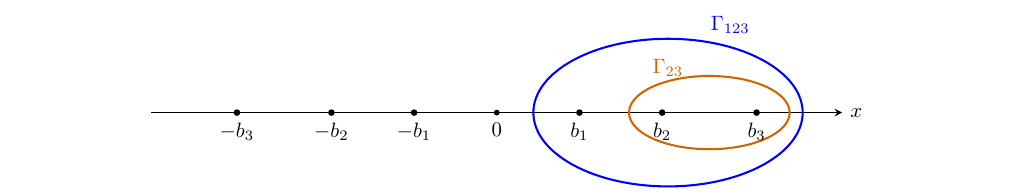}
 \caption{Monodromy contours for the doubled six-point function in the nested bulk-OPE
channel \eqref{OPE channel adj -phase 3}.
 }
 \label{fig:third-channel}
\end{figure}

The monodromy contours for the nested OPE channel
\eqref{OPE channel adj -phase 3} are shown in
Fig.~\ref{fig:third-channel}.
Using Eq.~\eqref{trace mono matrix 10 01} with the
stress-tensor expansion \eqref{Taylor expansion str adj},
we obtain the first-order monodromy corrections
for $\Gamma_{23}$:
\begin{equation}\label{Gamma23 adj 01 10}
\begin{aligned}
 M^{(0,1)}(\Gamma_{23})
 &=2\pi i\epsilon_{n,m}
 \begin{pmatrix}
  0 & b_3^{-1}\\[2mm]
  b_3 & 0
 \end{pmatrix},\\[2mm]
 M^{(1,0)}(\Gamma_{23})
 &=2\pi i
 \begin{pmatrix}
  b_2C_2^{(1,0)}+b_3C_3^{(1,0)}+\epsilon_a
  &
  -C_2^{(1,0)}-C_3^{(1,0)}
  \\[2mm]
  b_2^2C_2^{(1,0)}+b_3^2C_3^{(1,0)}+2b_2\epsilon_a
  &
  -b_2C_2^{(1,0)}-b_3C_3^{(1,0)}-\epsilon_a
 \end{pmatrix}.
\end{aligned}
\end{equation}
Substituting Eq.~\eqref{Gamma23 adj 01 10} into Eq.~\eqref{ep enm constraint} gives
\begin{equation}\label{Gamma23 adj phase 3 moni con}
    (b_3^2-b_2^2)C_2^{(1,0)}=2b_2\epsilon_a.
\end{equation}
The determinant condition is automatically satisfied.
The outer contour $\Gamma_{123}$ is the same as in adjacent phase I,
so its constraint remains Eq.~\eqref{Gamma123 adj moni con}.
Combining this with Eq.~\eqref{Gamma23 adj phase 3 moni con}
and the Ward identity \eqref{Ward pertur adj} yields
\begin{equation}\label{Ci 1,0 adj 3}
    C_1^{(1,0)}
    =\frac{2b_1\epsilon_a}{b_3^2-b_1^2},\quad
    C_2^{(1,0)}
    =\frac{2b_2\epsilon_a}{b_3^2-b_2^2},\quad
    C_3^{(1,0)}
    =-\frac{2\epsilon_a}{b_3}
    \left(
        1+\frac{b_1^2}{b_3^2-b_1^2}
        +\frac{b_2^2}{b_3^2-b_2^2}
    \right).
\end{equation}
Integrating Eq.~\eqref{eq:bcft-paired-accessory} using
Eqs.~\eqref{Ci 1,0 adj 3} and \eqref{C3 01 adj} yields
\begin{equation}\label{conformal block adj phase 3 undet constant}
    \mathcal{F}_{\mathrm{III}}(b_i,\epsilon_{n,m},\epsilon_a)
    =\mathcal{N}_{\mathrm{III}}\,
    b_3^{-\frac{c}{3}\epsilon_{n,m}}
    \left[
        \frac{(b_3^2-b_1^2)(b_3^2-b_2^2)}{b_3^2}
    \right]^{-\frac{c}{3}\epsilon_a}.
\end{equation}
We determine $\mathcal{N}_{\mathrm{III}}$ by imposing the
standard OPE normalization in the nested limit
\begin{equation}\label{eq:adjacent-phase-iii-ope-limit}
    b_3-b_2 \ll b_3-b_1 \ll b_1.
\end{equation}
In this nested limit, the OPE channel
\eqref{OPE channel adj -phase 3} requires the block
to behave as
\begin{equation}\label{eq:adjacent-phase-iii-ope-block}
    \mathcal{F}_{\mathrm{III}}
    \sim
    \left(\frac{\epsilon}{b_3-b_2}\right)^{\frac{c}{3}\epsilon_a}
    \left(\frac{\epsilon}{b_3-b_1}\right)^{\frac{c}{3}\epsilon_a}
    \left(\frac{\epsilon}{2b_3}\right)^{\frac{c}{3}\epsilon_{n,m}}.
\end{equation}
Matching Eq.~\eqref{conformal block adj phase 3 undet constant}
to Eq.~\eqref{eq:adjacent-phase-iii-ope-block}
fixes the normalization to
\begin{equation}\label{NIII}
    \mathcal{N}_{\mathrm{III}}
    =\left(\frac{\epsilon}{2}\right)^{\frac{c}{3}\epsilon_{n,m}}
     \left(2\epsilon\right)^{\frac{2c}{3}\epsilon_a}.
\end{equation}
The normalized conformal block is therefore
\begin{equation}\label{conformal block adj phase 3}
     \mathcal{F}_{\mathrm{III}}(b_i,\epsilon_{n,m},\epsilon_a)
    =
    \left(\frac{2b_3}{\epsilon}\right)^{-\frac{c}{3}\epsilon_{n,m}}
    \left[
        \frac{(b_3^2-b_1^2)(b_3^2-b_2^2)}{4b_3^2\,\epsilon^2}
    \right]^{-\frac{c}{3}\epsilon_a}.
\end{equation}

\subsection{Disjoint phase I}\label{sec disjoint 1}

\begin{figure}[t]
 \centering
 \includegraphics[width=.82\linewidth]{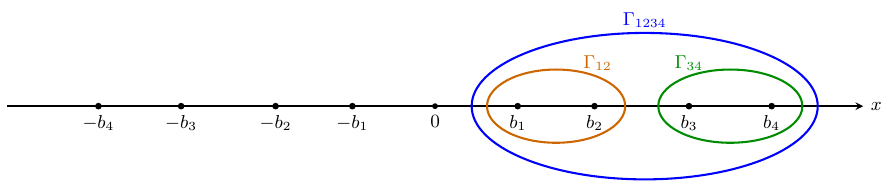}
 \caption{The three monodromy contours $\Gamma_{12}$, $\Gamma_{34}$, and
 $\Gamma_{1234}$ for the doubled eight-point function in the bulk OPE
 channel \eqref{eq:disjoint-phase-1-ope-channel}.}
 \label{fig:disjoint-phase-i-contours}
\end{figure}

The projective stress tensor \eqref{eq:bcft-paired-stress-tensor} of the disjoint configuration \eqref{eq:separated-intervals} reads
\begin{equation}\label{stress tensor disjoint}
	T\left(z\right)=\sum_{i=1}^{4}\left(\frac{\epsilon_{n,m}}{\left(z-b_i\right)^2}+\frac{\epsilon_{n,m}}{\left(z+b_i\right)^2}+\frac{C_i}{z-b_i}-\frac{C_i}{z+b_i}\right).
\end{equation}
Expanding the Ward identity \eqref{eq:bcft-paired-ward}
in $\epsilon_a$ and $\epsilon_{n,m}$ gives
\begin{equation}\label{Ward pertur dis}
 \sum_{i=1}^{4} b_i C_i^{\left(1,0\right)}=0,\quad \sum_{i=1}^{4} b_i C_i^{\left(0,1\right)}+4\epsilon_{n,m}=0.
\end{equation}
The corresponding stress-tensor contributions are
\begin{equation}\label{eq:stress-tensor-disjoint-expansion}
\begin{aligned}
T^{(0,1)}(z)
&=\sum_{i=1}^{4}\left[
\frac{\epsilon_{n,m}}{(z-b_i)^2}
+\frac{\epsilon_{n,m}}{(z+b_i)^2}
+\frac{C_i^{(0,1)}}{z-b_i}
-\frac{C_i^{(0,1)}}{z+b_i}
\right],\\[2mm]
T^{(1,0)}(z)
&=\sum_{i=1}^{4}\left[
\frac{C_i^{(1,0)}}{z-b_i}
-\frac{C_i^{(1,0)}}{z+b_i}
\right].
\end{aligned}
\end{equation}
The monodromy contours for the nested OPE channel
\eqref{eq:disjoint-phase-1-ope-channel} are shown in
Fig.~\ref{fig:disjoint-phase-i-contours}.
Using Eq.~\eqref{trace mono matrix 10 01} with
Eq.~\eqref{eq:stress-tensor-disjoint-expansion},
we obtain the first-order monodromy corrections
for $\Gamma_{12}$:
\begin{equation}\label{eq:disjoint-Gamma12-monodromy}
\begin{aligned}
    M^{\left(0,1\right)}\left(\Gamma_{12}\right)
    =&\,2\pi i\sum_{i=1}^{2}\begin{pmatrix}
        b_iC_i^{\left(0,1\right)}+\epsilon_{n,m}\,
        &
        -C_i^{\left(0,1\right)}\,
        \\[2mm]
        b_i^2C_i^{\left(0,1\right)}+2b_i\epsilon_{n,m}\,
        &
        -b_iC_i^{\left(0,1\right)}-\epsilon_{n,m}\,
    \end{pmatrix},\\[3mm]
    M^{\left(1,0\right)}\left(\Gamma_{12}\right)
    =&\,2\pi i\sum_{i=1}^{2}\begin{pmatrix}
        b_iC_i^{\left(1,0\right)}\,
        &
        -C_i^{\left(1,0\right)}\,
        \\[2mm]
        b_i^2C_i^{\left(1,0\right)}\,
        &
        -b_iC_i^{\left(1,0\right)}\,
    \end{pmatrix}.
\end{aligned}
\end{equation}
Imposing the monodromy conditions
\eqref{ep ea constraint} gives the $(0,1)$-order
accessory parameters and the pairwise constraint
at order $\epsilon_a^2$:
\begin{equation}\label{eq:disjoint-Gamma12-constraints}
C_1^{(0,1)}=-C_2^{(0,1)}
=\frac{2\epsilon_{n,m}}{b_2-b_1},
\quad
C_1^{(1,0)}C_2^{(1,0)}
=-\frac{\epsilon_a^2}{(b_2-b_1)^2}.
\end{equation}
Similarly, for the contour $\Gamma_{34}$, we obtain
\begin{equation}\label{eq:disjoint-Gamma34-monodromy}
\begin{aligned}
    M^{\left(0,1\right)}\left(\Gamma_{34}\right)
    =&\,2\pi i\sum_{i=3}^{4}\begin{pmatrix}
        b_iC_i^{\left(0,1\right)}+\epsilon_{n,m}\,
        &
        -C_i^{\left(0,1\right)}\,
        \\[2mm]
        b_i^2C_i^{\left(0,1\right)}+2b_i\epsilon_{n,m}\,
        &
        -b_iC_i^{\left(0,1\right)}-\epsilon_{n,m}\,
    \end{pmatrix},\\[3mm]
    M^{\left(1,0\right)}\left(\Gamma_{34}\right)
    =&\,2\pi i\sum_{i=3}^{4}\begin{pmatrix}
        b_iC_i^{\left(1,0\right)}\,
        &
        -C_i^{\left(1,0\right)}\,
        \\[2mm]
        b_i^2C_i^{\left(1,0\right)}\,
        &
        -b_iC_i^{\left(1,0\right)}\,
    \end{pmatrix}.
\end{aligned}
\end{equation}
The corresponding conditions for $\Gamma_{34}$ give
\begin{equation}\label{eq:disjoint-Gamma34-constraints}
C_3^{(0,1)}=-C_4^{(0,1)}
=\frac{2\epsilon_{n,m}}{b_4-b_3},
\quad
C_3^{(1,0)}C_4^{(1,0)}
=-\frac{\epsilon_a^2}{(b_4-b_3)^2}.
\end{equation}
For the contour $\Gamma_{1234}$, we obtain
\begin{equation}\label{eq:disjoint-Gamma1234-monodromy}
\begin{aligned}
    M^{\left(0,1\right)}\left(\Gamma_{1234}\right)
    =&\,2\pi i\sum_{i=1}^{4}\begin{pmatrix}
        b_iC_i^{\left(0,1\right)}+\epsilon_{n,m}\,
        &
        -C_i^{\left(0,1\right)}\,
        \\[2mm]
        b_i^2C_i^{\left(0,1\right)}+2b_i\epsilon_{n,m}\,
        &
        -b_iC_i^{\left(0,1\right)}-\epsilon_{n,m}\,
    \end{pmatrix},\\[3mm]
    M^{\left(1,0\right)}\left(\Gamma_{1234}\right)
    =&\,2\pi i\sum_{i=1}^{4}\begin{pmatrix}
        b_iC_i^{\left(1,0\right)}\,
        &
        -C_i^{\left(1,0\right)}\,
        \\[2mm]
        b_i^2C_i^{\left(1,0\right)}\,
        &
        -b_iC_i^{\left(1,0\right)}\,
    \end{pmatrix}.
\end{aligned}
\end{equation}
Substituting Eq.~\eqref{eq:disjoint-Gamma1234-monodromy} into Eq.~\eqref{ep ea constraint} gives
\begin{equation}\label{eq:disjoint-Gamma1234-constraint}
\begin{aligned}
\sum_{i=1}^{4}C_i^{(0,1)} &= 0,\\
\sum_{i=1}^{4}b_i^2C_i^{(0,1)}
+2\epsilon_{n,m}\sum_{i=1}^{4}b_i &= 0,\\
-\left(\sum_{i=1}^{4}C_i^{(1,0)}\right)
\left(\sum_{i=1}^{4}b_i^2C_i^{(1,0)}\right)
&= \epsilon_a^2.
\end{aligned}
\end{equation}
Here we have used the Ward identity
\eqref{Ward pertur dis}.
The first two relations are automatically satisfied
by the $(0,1)$-order solutions in
Eqs.~\eqref{eq:disjoint-Gamma12-constraints}
and \eqref{eq:disjoint-Gamma34-constraints}. Collecting the $(1,0)$-order Ward identity and monodromy
constraints, we obtain
\begin{equation}\label{eq:disjoint-phase-i-constraints}
\begin{aligned}
\sum_{i=1}^{4}b_iC_i^{(1,0)} &= 0,\\[2mm]
C_1^{(1,0)}C_2^{(1,0)}
&=-\frac{\epsilon_a^2}{(b_2-b_1)^2},\\[2mm]
C_3^{(1,0)}C_4^{(1,0)}
&=-\frac{\epsilon_a^2}{(b_4-b_3)^2},\\[2mm]
-\left(\sum_{i=1}^{4}C_i^{(1,0)}\right)
\left(\sum_{i=1}^{4}b_i^2C_i^{(1,0)}\right)
&=\epsilon_a^2.
\end{aligned}
\end{equation}
The $(1,0)$-order accessory-parameter solution and the OPE normalization of the corresponding conformal block are presented in Sec.~\ref{sec dis field}.

\subsection{Disjoint phase II}\label{appendix dis 2 conformal block}

\begin{figure}[H]
 \centering
 \includegraphics[width=.82\linewidth]{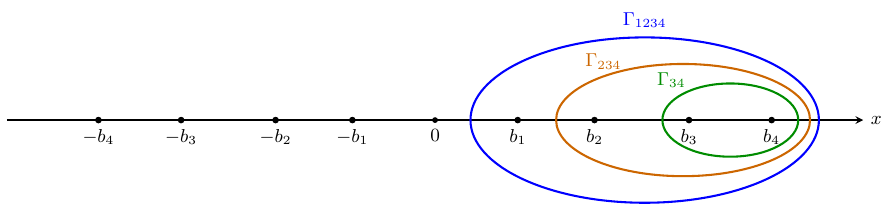}
 \caption{The nested monodromy contours $\Gamma_{34}$, $\Gamma_{234}$,
 and $\Gamma_{1234}$ for the doubled eight-point function in the phase-II
 bulk OPE channel \eqref{eq:disjoint-phase-2-ope-channel}.}
 \label{fig:disjoint-phase-ii-contours}
\end{figure}

The monodromy contours for phase II are shown in
Fig.~\ref{fig:disjoint-phase-ii-contours}.
The matrices for $\Gamma_{34}$ and $\Gamma_{1234}$
are given by Eqs.~\eqref{eq:disjoint-Gamma34-monodromy}
and \eqref{eq:disjoint-Gamma1234-monodromy},
respectively.
For $\Gamma_{234}$, we obtain
\begin{equation}\label{eq:disjoint-Gamma234-monodromy}
\begin{aligned}
    M^{\left(0,1\right)}\left(\Gamma_{234}\right)
    =&\,2\pi i\sum_{i=2}^{4}\begin{pmatrix}
       b_i C_i^{\left(0,1\right)}+\epsilon_{n,m}\,
        &
        -C_i^{\left(0,1\right)}\,
        \\[2mm]
       b_i^2 C_i^{(0,1)}+2b_i\epsilon_{n,m}\,
        &
        -b_i C_i^{(0,1)}-\epsilon_{n,m}\,
    \end{pmatrix},\\[3mm]
    M^{\left(1,0\right)}\left(\Gamma_{234}\right)
    =&\,2\pi i\sum_{i=2}^{4}\begin{pmatrix}
        b_iC_i^{\left(1,0\right)}\,
        &
        -C_i^{\left(1,0\right)}\,
        \\[2mm]
        b_i^2C_i^{\left(1,0\right)}\,
        &
        -b_iC_i^{\left(1,0\right)}\,
    \end{pmatrix}.
\end{aligned}
\end{equation}
The trace condition at order
$\epsilon_a\epsilon_{n,m}$ and the determinant
condition at order $\epsilon_{n,m}^2$ in
Eq.~\eqref{ep enm constraint} give, respectively,
\begin{equation}\label{eq:disjoint-Gamma234-constraint}
\begin{aligned}
&2\left(\sum_{i=2}^{4}b_iC_i^{(0,1)}
+3\epsilon_{n,m}\right)
\left(\sum_{i=2}^{4}b_iC_i^{(1,0)}\right)
\\
&-\left(\sum_{i=2}^{4}C_i^{(0,1)}\right)
\left(\sum_{i=2}^{4}b_i^2C_i^{(1,0)}\right)
\\
&-\left(\sum_{i=2}^{4}C_i^{(1,0)}\right)
\left[
\sum_{i=2}^{4}b_i^2C_i^{(0,1)}
+2\epsilon_{n,m}(b_2+b_3+b_4)
\right]=0,
\\[8pt]
&\left(\sum_{i=2}^{4}b_iC_i^{(0,1)}
+3\epsilon_{n,m}\right)^2
\\
&-\left(\sum_{i=2}^{4}C_i^{(0,1)}\right)
\left[
\sum_{i=2}^{4}b_i^2C_i^{(0,1)}
+2\epsilon_{n,m}(b_2+b_3+b_4)
\right]
=\epsilon_{n,m}^2.
\end{aligned}
\end{equation}
Combining Eqs.~\eqref{Ward pertur dis},
\eqref{eq:disjoint-Gamma34-constraints},
\eqref{eq:disjoint-Gamma1234-constraint} and \eqref{eq:disjoint-Gamma234-constraint} yields the $(0,1)$-order solution
\begin{equation}\label{Ci 0,1 dis 2}
C_1^{(0,1)}=-C_2^{(0,1)}
=\frac{2\epsilon_{n,m}}{b_2-b_1},
\qquad
C_3^{(0,1)}=-C_4^{(0,1)}
=\frac{2\epsilon_{n,m}}{b_4-b_3}.
\end{equation}
With this solution, the second condition in
Eq.~\eqref{eq:disjoint-Gamma234-constraint}
is automatically satisfied. At order \((1,0)\), the remaining constraints give
\begin{equation}\label{Ci 1,0 dis 2}
\begin{aligned}
C_1^{(1,0)}
&=-\frac{\epsilon_a}{b_2-b_1}
\left[
\sqrt{\frac{(b_3-b_2)(b_4-b_2)}
{(b_3-b_1)(b_4-b_1)}}
+\sqrt{\frac{b_2}{b_1}}
\right],\\[3mm]
C_2^{(1,0)}
&=\frac{\epsilon_a}{b_2-b_1}
\left[
\sqrt{\frac{(b_3-b_1)(b_4-b_1)}
{(b_3-b_2)(b_4-b_2)}}
+\sqrt{\frac{b_1}{b_2}}
\right],\\[3mm]
C_3^{(1,0)}
&=-\frac{\epsilon_a}{b_4-b_3}
\sqrt{\frac{(b_4-b_1)(b_4-b_2)}
{(b_3-b_1)(b_3-b_2)}},\\[3mm]
C_4^{(1,0)}
&=\frac{\epsilon_a}{b_4-b_3}
\sqrt{\frac{(b_3-b_1)(b_3-b_2)}
{(b_4-b_1)(b_4-b_2)}}.
\end{aligned}
\end{equation}
Integrating the accessory-parameter relations in Eq.~\eqref{eq:bcft-paired-accessory} using Eqs.~\eqref{Ci 0,1 dis 2} and \eqref{Ci 1,0 dis 2} yields
\begin{equation}\label{conformal block undet constant dis 2}
\begin{aligned}
\mathcal{F}_{\mathrm{II}}
=&\, \mathcal{N}_{\mathrm{II}}
\left[(b_2-b_1)(b_4-b_3)\right]^{
-\frac{2c}{3}\epsilon_{n,m}}\\
&\, \times
\left[
\frac{
\sqrt{(b_3-b_1)(b_4-b_2)}
+\sqrt{(b_3-b_2)(b_4-b_1)}
}{
(\sqrt{b_2}-\sqrt{b_1})\sqrt{b_4-b_3}
}
\right]^{-\frac{2c}{3}\epsilon_a}.
\end{aligned}
\end{equation}
We determine $\mathcal{N}_{\mathrm{II}}$ by matching to the
nested OPE limit associated with the fusion channel
\eqref{eq:disjoint-phase-2-ope-channel},
\begin{equation}
    b_4-b_3 \ll b_3-b_2 \ll b_2-b_1 \ll b_1.
\end{equation}
In this limit, the conformal block must behave as
\begin{equation}\label{eq:disjoint-phase-ii-block-ope-limit}
    \mathcal{F}_{\mathrm{II}}
    \sim{}
    \left(\frac{b_4-b_3}{\epsilon}\right)^{
        \frac{c}{3}(\epsilon_a-2\epsilon_{n,m})}
    \left(\frac{\epsilon}{b_3-b_2}\right)^{
        \frac{c}{3}\epsilon_a}\times
    \left(\frac{b_2-b_1}{\epsilon}\right)^{
        \frac{c}{3}(\epsilon_a-2\epsilon_{n,m})}
    \left(\frac{\epsilon}{2b_1}\right)^{
        \frac{c}{3}\epsilon_a}.
\end{equation}
Matching Eq.~\eqref{conformal block undet constant dis 2}
in the nested limit to
Eq.~\eqref{eq:disjoint-phase-ii-block-ope-limit}
fixes the normalization to
\begin{equation}\label{eq:disjoint-phase-ii-block-normalization}
    \mathcal{N}_{\mathrm{II}}
    =
    8^{\frac{c}{3}\epsilon_a}
    \epsilon^{\frac{4c}{3}\epsilon_{n,m}}.
\end{equation}
The normalized conformal block is therefore
\begin{equation}\label{conformal block dis 2}
    \begin{aligned}
        \mathcal{F}_{\mathrm{II}}(b_i,\epsilon_{n,m},\epsilon_a)
=&\,
\left[
\frac{\epsilon^2}{(b_2-b_1)(b_4-b_3)}
\right]^{\frac{2c}{3}\epsilon_{n,m}}\\
&\,\times
\left[
\frac{
2\sqrt{2}\,(\sqrt{b_2}-\sqrt{b_1})\sqrt{b_4-b_3}
}{
\sqrt{(b_3-b_1)(b_4-b_2)}
+\sqrt{(b_3-b_2)(b_4-b_1)}
}
\right]^{\frac{2c}{3}\epsilon_a}.
    \end{aligned}
\end{equation}

\subsection{Phase I in the TFD state}\label{appendix con block TFD phase 1}

\begin{figure}[H]
 \centering
 \includegraphics[width=.38\linewidth]{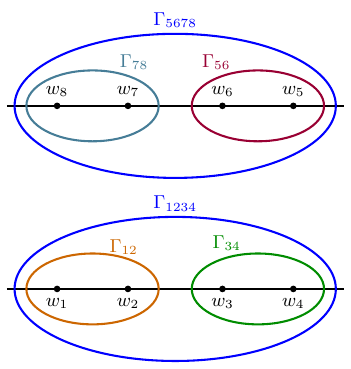}
 \caption{The six monodromy contours for the eight-point conformal block
 in the TFD phase-I OPE channel \eqref{TFD OPE channel 1}.}
 \label{fig:tfd-phase-i-contours}
\end{figure}

For phases I, VII, VIII, and IX in Fig.~\ref{fig:tfd-nine-webs}, the selected bulk OPE channels reduce at leading semiclassical order to those of the corresponding eight-point CFT correlator, as illustrated for phase I in Eq.~\eqref{eq:tfd-phase-i-conformal-block}. The associated holomorphic projective stress tensor takes the form
\begin{equation}\label{eq:tfd-phase-i-stress-tensor}
	T\left(w\right)=\sum_{i=1}^{8}\left[\frac{\epsilon_{n,m}}{\left(w-w_i\right)^2}+\frac{C_i}{w-w_i}\right].
\end{equation}
Expanding the Ward identities \eqref{Ward identity}
in $\epsilon_a$ and $\epsilon_{n,m}$ gives
\begin{equation}\label{eq:tfd-phase-i-ward-expansion}
\begin{aligned}
\sum_{i=1}^{8} C_i^{(1,0)} &= 0,
&
\sum_{i=1}^{8} C_i^{(0,1)} &= 0,
\\[2mm]
\sum_{i=1}^{8} w_i C_i^{(1,0)} &= 0,
&
\sum_{i=1}^{8} \left(w_i C_i^{(0,1)}
+\epsilon_{n,m}\right) &= 0,
\\[2mm]
\sum_{i=1}^{8} w_i^2 C_i^{(1,0)} &= 0,
&
\sum_{i=1}^{8} w_i \left(w_i C_i^{(0,1)}
+2\epsilon_{n,m}\right) &= 0.
\end{aligned}
\end{equation}
The corresponding stress-tensor contributions are
\begin{equation}\label{eq:tfd-phase-i-stress-tensor-expansion}
\begin{aligned}
T^{(0,1)}(w)
&=\sum_{i=1}^{8}\left[
\frac{\epsilon_{n,m}}{(w-w_i)^2}
+\frac{C_i^{(0,1)}}{w-w_i}
\right],\\[2mm]
T^{(1,0)}(w)
&=\sum_{i=1}^{8}
\frac{C_i^{(1,0)}}{w-w_i}.
\end{aligned}
\end{equation}
The monodromy contours for the nested OPE channel
\eqref{TFD OPE channel 1} are shown in
Fig.~\ref{fig:tfd-phase-i-contours}.
Using Eq.~\eqref{trace mono matrix 10 01} with
Eq.~\eqref{eq:tfd-phase-i-stress-tensor-expansion},
we obtain the first-order monodromy corrections for the pair contours $\Gamma_{2j-1\,2j}\, (j=1,\cdots,4)$:
\begin{equation}\label{eq:tfd-phase-i-Gamma12-monodromy}
\begin{aligned}
    M^{\left(0,1\right)}\left(\Gamma_{2j-1\,2j}\right)
    =&\,2\pi i\sum_{i=2j-1}^{2j}\begin{pmatrix}
        w_iC_i^{\left(0,1\right)}+\epsilon_{n,m}\,
        &
        -C_i^{\left(0,1\right)}\,
        \\[2mm]
        w_i^2C_i^{\left(0,1\right)}+2w_i\epsilon_{n,m}\,
        &
        -w_iC_i^{\left(0,1\right)}-\epsilon_{n,m}\,
    \end{pmatrix},\\[3mm]
    M^{\left(1,0\right)}\left(\Gamma_{2j-1\,2j}\right)
    =&\,2\pi i\sum_{i=2j-1}^{2j}\begin{pmatrix}
        w_iC_i^{\left(1,0\right)}\,
        &
        -C_i^{\left(1,0\right)}\,
        \\[2mm]
        w_i^2C_i^{\left(1,0\right)}\,
        &
        -w_iC_i^{\left(1,0\right)}\,
    \end{pmatrix}.
\end{aligned}
\end{equation}
Imposing the monodromy conditions
\eqref{ep ea constraint} gives the $(0,1)$-order
accessory parameters and the pairwise constraints
at order $\epsilon_a^2$:
\begin{equation}\label{eq:tfd-phase-i-Gamma12-constraints}
\begin{aligned}
C_{2j-1}^{(0,1)}=-C_{2j}^{(0,1)}
=\frac{2\epsilon_{n,m}}{w_{2j}-w_{2j-1}},\quad
C_{2j-1}^{(1,0)}\,C_{2j}^{(1,0)}
=-\frac{\epsilon_a^2}{(w_{2j}-w_{2j-1})^2},
\, j=1,\cdots,4.
\end{aligned}
\end{equation}
For the four-point contours \(\Gamma_{j\,j+1\,j+2\,j+3}\, (j=1,5)\), we similarly obtain
\begin{equation}\label{eq:tfd-phase-i-Gamma1234-monodromy}
\begin{aligned}
    M^{\left(0,1\right)}\left(\Gamma_{j\,j+1\,j+2\,j+3}\right)
    =&\,2\pi i\sum_{i=j}^{j+3}\begin{pmatrix}
        w_iC_i^{\left(0,1\right)}+\epsilon_{n,m}\,
        &
        -C_i^{\left(0,1\right)}\,
        \\[2mm]
        w_i^2C_i^{\left(0,1\right)}+2w_i\epsilon_{n,m}\,
        &
        -w_iC_i^{\left(0,1\right)}-\epsilon_{n,m}\,
    \end{pmatrix},\\[3mm]
    M^{\left(1,0\right)}\left(\Gamma_{j\,j+1\,j+2\,j+3}\right)
    =&\,2\pi i\sum_{i=j}^{j+3}\begin{pmatrix}
        w_iC_i^{\left(1,0\right)}\,
        &
        -C_i^{\left(1,0\right)}\,
        \\[2mm]
        w_i^2C_i^{\left(1,0\right)}\,
        &
        -w_iC_i^{\left(1,0\right)}\,
    \end{pmatrix},\quad j=1,5.
\end{aligned}
\end{equation}
Substituting Eq.~\eqref{eq:tfd-phase-i-Gamma1234-monodromy} into Eq.~\eqref{ep ea constraint} gives
\begin{equation}\label{eq:tfd-phase-i-Gamma1234-constraint}
\begin{aligned}
&2\left[\sum_{i=j}^{j+3}\left(w_iC_i^{(0,1)}+\epsilon_{n,m}\right)\right]
\left(\sum_{i=j}^{j+3}w_iC_i^{(1,0)}\right)
\\
&\quad-\left(\sum_{i=j}^{j+3}C_i^{(0,1)}\right)
\left(\sum_{i=j}^{j+3}w_i^2C_i^{(1,0)}\right)
\\
&\quad-\left(\sum_{i=j}^{j+3}C_i^{(1,0)}\right)
\left[\sum_{i=j}^{j+3}w_i\left(w_iC_i^{(0,1)}+2\epsilon_{n,m}\right)\right]=0,
\\[3mm]
&\left(\sum_{i=j}^{j+3}w_iC_i^{(1,0)}\right)^2
-\left(\sum_{i=j}^{j+3}C_i^{(1,0)}\right)
\left(\sum_{i=j}^{j+3}w_i^2C_i^{(1,0)}\right)=\epsilon_a^2,
\\[3mm]
&\left[\sum_{i=j}^{j+3}\left(w_iC_i^{(0,1)}+\epsilon_{n,m}\right)\right]^2
\\
&\quad-\left(\sum_{i=j}^{j+3}C_i^{(0,1)}\right)
\left[\sum_{i=j}^{j+3}w_i\left(w_iC_i^{(0,1)}+2\epsilon_{n,m}\right)\right]=0,
\qquad j=1,5.
\end{aligned}
\end{equation}
The solution \eqref{eq:tfd-phase-i-Gamma12-constraints} satisfies the \((0,1)\)-order Ward identities and the corresponding conditions in Eq.~\eqref{eq:tfd-phase-i-Gamma1234-constraint}.
Collecting and simplifying the remaining $(1,0)$-order
Ward identities and monodromy constraints, we obtain
\begin{equation}\label{eq:tfd-phase-i-constraints}
\begin{aligned}
&\sum_{i=1}^{8}w_i^r C_i^{(1,0)}=0,
\qquad r=0,1,2,
\\[3mm]
&C_{2j-1}^{(1,0)}C_{2j}^{(1,0)}
=-\frac{\epsilon_a^2}{(w_{2j}-w_{2j-1})^2},
\qquad j=1,\ldots,4,
\\[3mm]
&(w_1-w_3)^2 C_1^{(1,0)}C_3^{(1,0)}
+(w_1-w_4)^2 C_1^{(1,0)}C_4^{(1,0)}
\\
&\quad
+(w_2-w_3)^2 C_2^{(1,0)}C_3^{(1,0)}
+(w_2-w_4)^2 C_2^{(1,0)}C_4^{(1,0)}
=\epsilon_a^2.
\end{aligned}
\end{equation}
We now verify that the accessory parameters constructed in
Eq.~\eqref{TFD Ci 10 defin} satisfy the constraints
\eqref{eq:tfd-phase-i-constraints}. Using the potential
\eqref{eq:tfd-phase-i-potential} and the stationarity conditions
\eqref{eq:tfd-phase-i-auxiliary-saddle}, we obtain
\begin{equation}
\begin{aligned}
\sum_{i=1}^{8}C_i^{(1,0)}
&=-\epsilon_a\sum_{j=1}^{4}R_j^\star
=-\epsilon_a\sum_{j=0}^{4}
\left.\frac{\partial\Phi}{\partial\zeta_j}\right|_{\zeta=\zeta^\star}
=0,
\\[2mm]
\sum_{i=1}^{8}w_iC_i^{(1,0)}
&=-4\epsilon_a
-\epsilon_a\sum_{j=1}^{4}\zeta_j^\star R_j^\star
=-\epsilon_a\sum_{j=0}^{4}\zeta_j^\star
\left.\frac{\partial\Phi}{\partial\zeta_j}\right|_{\zeta=\zeta^\star}
=0,
\\[2mm]
\sum_{i=1}^{8}w_i^2C_i^{(1,0)}
&=-2\epsilon_a\sum_{j=1}^{4}\zeta_j^\star
-\epsilon_a\sum_{j=1}^{4}(\zeta_j^\star)^2R_j^\star
=-\epsilon_a\sum_{j=0}^{4}(\zeta_j^\star)^2
\left.\frac{\partial\Phi}{\partial\zeta_j}\right|_{\zeta=\zeta^\star}
=0,\\[2mm]
C_{2j-1}^{(1,0)}\,C_{2j}^{(1,0)}
&=\left(\epsilon_a
\frac{w_{2j}-\zeta_j^\star}
{(w_{2j-1}-w_{2j})(w_{2j-1}-\zeta_j^\star)}\right)\times \left( -\epsilon_a
\frac{w_{2j-1}-\zeta_j^\star}
{(w_{2j-1}-w_{2j})(w_{2j}-\zeta_j^\star)}\right)\\
&=-\frac{\epsilon_a^2}{(w_{2j}-w_{2j-1})^2},
\quad j=1,\cdots,4,
\end{aligned}
\end{equation}
where
\begin{equation}
R_j^\star\equiv
\frac{1}{w_{2j-1}-\zeta_j^\star}
+\frac{1}{w_{2j}-\zeta_j^\star},
\qquad j=1,\ldots,4.
\end{equation}
For the remaining constraint in
Eq.~\eqref{eq:tfd-phase-i-constraints}, direct substitution gives
\begin{equation}
\begin{aligned}
&(w_1-w_3)^2 C_1^{(1,0)}C_3^{(1,0)}
+(w_1-w_4)^2 C_1^{(1,0)}C_4^{(1,0)}\\
+&(w_2-w_3)^2 C_2^{(1,0)}C_3^{(1,0)}
+(w_2-w_4)^2 C_2^{(1,0)}C_4^{(1,0)}
\\
=&\epsilon_a^2\Bigl\{
2+
\bigl[(\zeta_1^\star-\zeta_2^\star)R_1^\star+2\bigr]
\bigl[(\zeta_1^\star-\zeta_2^\star)R_2^\star-2\bigr]
\Bigr\}\\
=&\epsilon_a^2.
\end{aligned}
\end{equation}
The last equality follows from the stationarity conditions
\eqref{eq:tfd-phase-i-auxiliary-saddle}
for $\zeta_1$ and $\zeta_2$, which give
\begin{equation}
    R_1^\star = \frac{1}{\zeta_1^\star-\zeta_0^\star}
-\frac{3}{\zeta_1^\star-\zeta_2^\star},\quad
R_2^\star = \frac{1}{\zeta_2^\star-\zeta_0^\star}
+\frac{3}{\zeta_1^\star-\zeta_2^\star}.
\end{equation}

\subsection{Phase VIII in the TFD state}\label{appendix TFD VIII}

\begin{figure}[H]
 \centering
 \includegraphics[width=.38\linewidth]{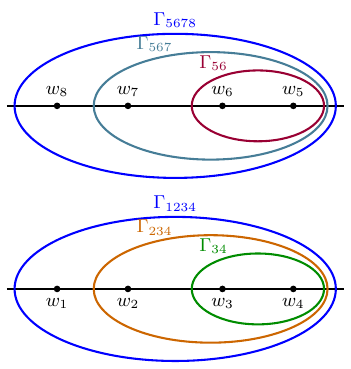}
 \caption{The six nested monodromy contours for the eight-point conformal block
 in the TFD phase-VIII OPE channel \eqref{eq:tfd-phase-viii-ope-channel}.}
 \label{fig:tfd-phase-viii-contours}
\end{figure}

The monodromy contours for phase VIII are shown in
Fig.~\ref{fig:tfd-phase-viii-contours}. The first-order monodromy corrections for
$\Gamma_{34}$ and $\Gamma_{56}$ are given by
Eq.~\eqref{eq:tfd-phase-i-Gamma12-monodromy},
while those for $\Gamma_{1234}$ and $\Gamma_{5678}$
are given by Eq.~\eqref{eq:tfd-phase-i-Gamma1234-monodromy}.
Using Eq.~\eqref{trace mono matrix 10 01} with
Eq.~\eqref{eq:tfd-phase-i-stress-tensor-expansion},
we obtain the first-order monodromy corrections for the contours $\Gamma_{234}$ and $\Gamma_{567}$, i.e.
\begin{equation}\label{eq:TFD-9-Gamma234-monodromy}
\begin{aligned}
    M^{\left(0,1\right)}\left(\Gamma_{j\,j+1\,j+2}\right)
    =&\,2\pi i\sum_{i=j}^{j+2}\begin{pmatrix}
       w_i C_i^{\left(0,1\right)}+\epsilon_{n,m}\,
        &
        -C_i^{\left(0,1\right)}\,
        \\[2mm]
       w_i^2 C_i^{(0,1)}+2w_i\epsilon_{n,m}\,
        &
        -w_i C_i^{(0,1)}-\epsilon_{n,m}\,
    \end{pmatrix},\\[3mm]
    M^{\left(1,0\right)}\left(\Gamma_{j\,j+1\,j+2}\right)
    =&\,2\pi i\sum_{i=j}^{j+2}\begin{pmatrix}
        w_iC_i^{\left(1,0\right)}\,
        &
        -C_i^{\left(1,0\right)}\,
        \\[2mm]
        w_i^2C_i^{\left(1,0\right)}\,
        &
        -w_iC_i^{\left(1,0\right)}\,
    \end{pmatrix},\quad j=2,5.
\end{aligned}
\end{equation}
Substituting Eq.~\eqref{eq:TFD-9-Gamma234-monodromy} into Eq.~\eqref{ep enm constraint} gives
\begin{equation}\label{eq:tfd-phase-viii-Gamma234-constraints}
\begin{aligned}
&2\left(
\sum_{i=j}^{j+2}w_iC_i^{(0,1)}
+3\epsilon_{n,m}
\right)
\left(
\sum_{i=j}^{j+2}w_iC_i^{(1,0)}
\right)
\\[2mm]
&\quad-
\left(\sum_{i=j}^{j+2}C_i^{(0,1)}\right)
\left(\sum_{i=j}^{j+2}w_i^2C_i^{(1,0)}\right)
\\[2mm]
&\quad-
\left(\sum_{i=j}^{j+2}C_i^{(1,0)}\right)
\left(
\sum_{i=j}^{j+2}w_i^2C_i^{(0,1)}
+2\epsilon_{n,m}\sum_{i=j}^{j+2}w_i
\right)
=0,
\\[5mm]
&\left(
\sum_{i=j}^{j+2}w_iC_i^{(0,1)}
+3\epsilon_{n,m}
\right)^2
\\[2mm]
&\quad-
\left(\sum_{i=j}^{j+2}C_i^{(0,1)}\right)
\left(
\sum_{i=j}^{j+2}w_i^2C_i^{(0,1)}
+2\epsilon_{n,m}\sum_{i=j}^{j+2}w_i
\right)
=\epsilon_{n,m}^{\,2},
\qquad j=2,5.
\end{aligned}
\end{equation}
Combining Eqs.~\eqref{eq:tfd-phase-i-ward-expansion}, \eqref{eq:tfd-phase-i-Gamma12-constraints} with $j=2,3$, \eqref{eq:tfd-phase-i-Gamma1234-constraint} and \eqref{eq:tfd-phase-viii-Gamma234-constraints} yields the $(0,1)$-order solution
\begin{equation}\label{eq:tfd-phase-8-01-parameters}
C_{2j-1}^{(0,1)}=-C_{2j}^{(0,1)}
=\frac{2\epsilon_{n,m}}{w_{2j}-w_{2j-1}},
\quad j=1,\cdots,4.
\end{equation}
The corresponding $(1,0)$-order solution is
\begin{equation}\label{eq:tfd-phase-viii-accessory-10}
\begin{aligned}
C_1^{(1,0)}
&=-\frac{\epsilon_a}{w_2-w_1}
\left[
\sqrt{\frac{(w_3-w_2)(w_4-w_2)}
{(w_3-w_1)(w_4-w_1)}}
+\sqrt{\frac{(w_7-w_2)(w_8-w_2)}
{(w_7-w_1)(w_8-w_1)}}
\right],\\[4pt]
C_2^{(1,0)}
&=\frac{\epsilon_a}{w_2-w_1}
\left[
\sqrt{\frac{(w_3-w_1)(w_4-w_1)}
{(w_3-w_2)(w_4-w_2)}}
+\sqrt{\frac{(w_7-w_1)(w_8-w_1)}
{(w_7-w_2)(w_8-w_2)}}
\right],\\[4pt]
C_3^{(1,0)}
&=-\frac{\epsilon_a}{w_4-w_3}
\sqrt{\frac{(w_4-w_1)(w_4-w_2)}
{(w_3-w_1)(w_3-w_2)}},\\[4pt]
C_4^{(1,0)}
&=\frac{\epsilon_a}{w_4-w_3}
\sqrt{\frac{(w_3-w_1)(w_3-w_2)}
{(w_4-w_1)(w_4-w_2)}},\\[4pt]
C_5^{(1,0)}
&=-\frac{\epsilon_a}{w_6-w_5}
\sqrt{\frac{(w_7-w_6)(w_8-w_6)}
{(w_7-w_5)(w_8-w_5)}},\\[4pt]
C_6^{(1,0)}
&=\frac{\epsilon_a}{w_6-w_5}
\sqrt{\frac{(w_7-w_5)(w_8-w_5)}
{(w_7-w_6)(w_8-w_6)}},\\[4pt]
C_7^{(1,0)}
&=-\frac{\epsilon_a}{w_8-w_7}
\left[
\sqrt{\frac{(w_8-w_5)(w_8-w_6)}
{(w_7-w_5)(w_7-w_6)}}
+\sqrt{\frac{(w_8-w_1)(w_8-w_2)}
{(w_7-w_1)(w_7-w_2)}}
\right],\\[4pt]
C_8^{(1,0)}
&=\frac{\epsilon_a}{w_8-w_7}
\left[
\sqrt{\frac{(w_7-w_5)(w_7-w_6)}
{(w_8-w_5)(w_8-w_6)}}
+\sqrt{\frac{(w_7-w_1)(w_7-w_2)}
{(w_8-w_1)(w_8-w_2)}}
\right].
\end{aligned}
\end{equation}
Integrating the accessory-parameter relations in Eq.~\eqref{accessory parameters} using Eqs.~\eqref{eq:tfd-phase-8-01-parameters} and \eqref{eq:tfd-phase-viii-accessory-10} yields
\begin{equation}\label{eq:tfd-phase-viii-block-unnormalized}
\begin{aligned}
\mathcal F_{\mathrm{VIII}}
\left(w_i,\epsilon_{n,m},\epsilon_a\right)
={}&\mathcal N_{\mathrm{VIII}}
\prod_{j=1}^{4}
(w_{2j}-w_{2j-1})^{-\frac{c}{3}\epsilon_{n,m}}
\\[3mm]
&\times
\left[
\frac{
\sqrt{(w_3-w_1)(w_4-w_2)}
+\sqrt{(w_4-w_1)(w_3-w_2)}
}{
\sqrt{(w_2-w_1)(w_4-w_3)}
}
\right]^{-\frac{c}{3}\epsilon_a}
\\[3mm]
&\times
\left[
\frac{
\sqrt{(w_7-w_5)(w_8-w_6)}
+\sqrt{(w_8-w_5)(w_7-w_6)}
}{
\sqrt{(w_6-w_5)(w_8-w_7)}
}
\right]^{-\frac{c}{3}\epsilon_a}
\\[3mm]
&\times
\left[
\frac{
\sqrt{(w_7-w_1)(w_8-w_2)}
+\sqrt{(w_8-w_1)(w_7-w_2)}
}{
\sqrt{(w_2-w_1)(w_8-w_7)}
}
\right]^{-\frac{c}{3}\epsilon_a}.
\end{aligned}
\end{equation}
We determine $|\mathcal N_{\mathrm{VIII}}|^2$ by matching
the block product to the nested OPE limit associated with
the fusion channel \eqref{eq:tfd-phase-viii-ope-channel}:
\begin{equation}\label{eq:tfd-phase-viii-nested-ope-limit}
\begin{aligned}
|w_4-w_3|
&\ll |w_3-w_2|
\ll |w_2-w_1|
\ll |w_8-w_1|,\\
|w_6-w_5|
&\ll |w_7-w_6|
\ll |w_8-w_7|
\ll |w_8-w_1|.
\end{aligned}
\end{equation}
In this limit, the block product must behave as
\begin{equation}\label{eq:tfd-phase-viii-block-product-ope}
\begin{aligned}
\mathcal F_{\mathrm{VIII}}\,
\bar{\mathcal F}_{\mathrm{VIII}}
\sim{}&
\prod_{j=1}^{4}
\left|
\frac{w_{2j}-w_{2j-1}}{\epsilon}
\right|^{\frac{c}{3}(\epsilon_a-2\epsilon_{n,m})}
\\[2mm]
&\times
\left|
\frac{(w_3-w_2)(w_7-w_6)}{\epsilon^2}
\right|^{-\frac{c}{3}\epsilon_a}
\left|
\frac{w_8-w_1}{\epsilon}
\right|^{-\frac{2c}{3}\epsilon_a}.
\end{aligned}
\end{equation}
Multiplying Eq.~\eqref{eq:tfd-phase-viii-block-unnormalized}
by its antiholomorphic counterpart and matching the result
to Eq.~\eqref{eq:tfd-phase-viii-block-product-ope} in the
limit \eqref{eq:tfd-phase-viii-nested-ope-limit}
fixes $|\mathcal N_{\mathrm{VIII}}|^2$.
Choosing a positive real normalization gives
\begin{equation}\label{eq:tfd-phase-viii-block-normalization}
\mathcal N_{\mathrm{VIII}}
=
2^{c\epsilon_a}\,
\epsilon^{\frac{4c}{3}\epsilon_{n,m}}.
\end{equation}

\FloatBarrier
\clearpage
\section{Counting brane-web topologies}\label{app:counting}

In this appendix we count the candidate web topologies that enter the minimizations of Secs.~\ref{sec:zero} and~\ref{Sec TFD RME}, extending the counting of Ref.~\cite{Basu:2026yir} to the reflected setting. The counting is restricted to planar forests with trivalent interior vertices and fixed boundary data. Within this class it gives the five adjacent and four disjoint vacuum candidates; the nine TFD candidates additionally require left--right reflection symmetry. These are counts of topology classes, not of geometrically admissible or dominant saddles at fixed parameters.

\paragraph{Rules.}
Represent one copy of a connected entanglement wedge topologically by a disk $D$. For the vacuum configurations, each party occupies one boundary arc, and the boundary is the cyclic sequence $P_1F_1P_2F_2\cdots P_qF_q$, where $P_k$ is the arc of party $A_k$ and $F_k$, between $P_k$ and $P_{k+1}$, is either a point (adjacent parties) or a \emph{free arc} made of RT pieces and brane pieces. In the TFD configuration a party can occupy several boundary arcs; the rules below apply to their party labels. A free arc with $\nu$ \emph{corners}, the points where an RT piece meets the brane, has $\nu+1$ segments. A web is a planar forest with trivalent interior vertices. Its leaves lie at the adjacency points, exactly one at each, or at generic points of the free arcs. We impose the following relative-homology and irreducibility conditions, with homology understood relative to the RT surface and the brane:
\begin{enumerate}
\item every connected chamber of $D$ minus the web meets at least one party arc, and all party arcs it meets belong to the same party (relative homology); different chambers may carry the same party label;
\item no web segment separates two chambers of the same party (irreducibility).
\end{enumerate}
When every party occupies a single arc, as in the vacuum, rule~1 requires exactly one party arc per chamber, and rule~2 follows automatically. Two webs are identified when they are isotopic while preserving the boundary partition and the segment assignments of their endpoints. Free endpoints may slide within their assigned boundary segments but may not cross an RT--brane corner. In particular, a leg ending on the RT surface and a leg ending on the brane are distinct. A forest whose trees have $\ell_j$ leaves has $F=1+\sum_j(\ell_j-1)$ connected chambers. Thus $\sum_j(\ell_j-1)=F-1$ in general; for the vacuum configurations $F=q$, giving $\sum_j(\ell_j-1)=q-1$.

\paragraph{Adjacent parties.}
Let only $F_q$ be a free arc, carrying $r$ leaves. By the chamber count the number of components equals $r$. A component with two leaves on $F_q$ would enclose a chamber whose boundary lies entirely in $F_q$, which contains no party, so every component has exactly one leaf on $F_q$. The components therefore split the $q-1$ adjacency points into $r$ consecutive blocks, and a block of $j$ points is the leaf set of a trivalent tree with $j+1$ leaves, with $C_{j-1}$ shapes. With $C(x)=1+xC(x)^2$ the Catalan generating function,
\begin{equation}
N^{\rm adj}_{q,r}=[x^{q-1}]\big(xC(x)\big)^r ,
\end{equation}
as in Ref.~\cite{Basu:2026yir}. If $F_q$ has $\nu$ corners, the $r$ leaves and the $\nu$ corners can be interleaved in $\binom{r+\nu}{\nu}$ ways, so
\begin{equation}\label{eq:count-adj}
\begin{aligned}
N^{\rm adj}_q(\nu)&=\sum_r\binom{r+\nu}{\nu}N^{\rm adj}_{q,r}=[x^{q-1}]\big(1-xC\big)^{-\nu-1}\\
&=[x^{q-1}]\,C^{\nu+1}=\frac{\nu+1}{2q+\nu-1}\binom{2q+\nu-1}{q-1}.
\end{aligned}
\end{equation}
For the adjacent configuration \eqref{eq:q3-partition-b} the free arc is $\gamma\cup Q$ with $\nu=1$, so the count is $C_q$: for $q=3$, $r=1$ gives phases I and II and $r=2$ gives phases III, IV and V. Weighting each leg on $Q$ by $w$, the generating function becomes $1/[(1-xC)(1-w\,xC)]$, and the number of webs with $k$ brane-anchored legs is
\begin{equation}
[x^{q-1}]\,C\,(xC)^k=\frac{k+1}{2q-k-1}\binom{2q-k-1}{q-1-k},
\end{equation}
which for $q=3$ gives $2,2,1$ webs with $k=0,1,2$: phases $\{\mathrm{I},\mathrm{III}\}$, $\{\mathrm{II},\mathrm{V}\}$ and $\{\mathrm{IV}\}$.

\paragraph{Disjoint parties.}
Now let every $F_k$ be a free arc. Leaves on a given free arc may belong to different components, and a chamber may touch the boundary in several pieces. Put a vertex in each chamber, labelled by its party, and draw a dual edge across each web edge. A tree component with $\ell$ leaves becomes an $\ell$-gon whose sides are dual to its leaf edges, triangulated by the $\ell-3$ diagonals dual to its internal edges (an edge for $\ell=2$). The dual is therefore a plane cactus whose blocks are triangulated polygons. Walking along $\partial D$ is walking around the outer face of the cactus: each leaf is an outer side, and each stretch of $\partial D$ between consecutive leaves is an outer corner at the vertex of the chamber that contains it. The arc $P_k$ marks one outer corner of vertex $k$, and a vertex in $j$ blocks has exactly $j$ outer corners. Conversely, every plane cactus of triangulated polygons with one marked outer corner per vertex gives a valid web; the labels follow from the cyclic order of the marked corners. 

Rooting at the marked corner of vertex~1, let $V(x)$ count a non-root vertex with everything that hangs from it, with weight $x$ per vertex, and let $Y(x)$ count a block hanging from a vertex. A non-root vertex with $j$ child blocks has $j+1$ outer corners, one of them marked, so
\begin{equation}
V=x\sum_{j\ge0}(j+1)Y^j=\frac{x}{(1-Y)^2},\qquad Y=\sum_{\ell\ge2}C_{\ell-2}V^{\ell-1}=V\,C(V),
\end{equation}
and since $1/(1-VC(V))=C(V)$ we get $V=xC(V)^2$. At the root, the marked corner fixes the starting point of the ordered
sequence of incident blocks, so no additional corner-marking factor is
needed. Including the single-vertex case, the generating function is
therefore $N(x)=x\sum_{j\ge0}Y^j=xC(V)$, with weight $x$ per party. For $q\ge2$, omitting the single-vertex term does not change the count. Writing $A\equiv C(V)$, we have $V=xA^2$ and
\begin{equation}\label{eq:count-disj}
A=1+xA^4,\qquad N^{\rm disj}_q=[x^{q-1}]A=\frac{1}{3q-2}\binom{4q-4}{q-1}.
\end{equation}
For $q=2,3,4,5,6$, this gives $1,4,22,140,969$, respectively.

To refine the count by the number $r$ of leaves on $F_q$, walk
backwards along the outer contour from the marked corner of
vertex~1 until reaching the first marked corner, which belongs
to vertex~$q$. Each contour side traversed corresponds to one
leaf on $F_q$. Assign a weight $u$ to each such side.

Let $H(x,u)$ count the rooted configurations carrying the continuation
of this walk after arriving at a non-root vertex beside its parent
block. If the arrival corner is marked, the walk stops; the remaining
child blocks form an ordered sequence, giving a contribution $xA$.
Otherwise, the walk enters the next child block and crosses
one contour side. The remaining child blocks before and after
the marked corner contribute $A^2$, while the remaining
triangulated part of the entered block contributes another
factor $A$. Hence
\begin{equation}\label{eq:count-disj-walk}
H(x,u)=xA+xuA^3H(x,u)
      =\frac{xA}{1-xuA^3}.
\end{equation}
At the root, the remaining incident blocks contribute $A$,
and the remaining triangulated part of the first block
contributes another factor $A$. Including the initial contour
step and the single-vertex case, the refined generating
function is therefore
\begin{equation}\label{eq:count-disj-bivariate}
N(x,u)=x+xuA^2H(x,u)
      =\frac{x}{1-xuA^3}.
\end{equation}
Thus, for $q\ge2$,
\begin{equation}\label{eq:count-disj-refined}
N^{\rm disj}_{q,r}
=[x^q u^r]N(x,u)
=[x^{q-1}](xA^3)^r.
\end{equation}

Suppose that all $\nu$ RT--brane corners lie on the specified
free arc $F_q$, while the other free arcs have no corners.
Interleaving these corners with the $r$ leaves gives the same
factor $\binom{r+\nu}{\nu}$ as in the adjacent case.
Consequently,
\begin{equation}\label{eq:count-disj-corners}
\begin{aligned}
N^{\rm disj}_q(\nu)
&=\sum_{r\ge0}\binom{r+\nu}{\nu}N^{\rm disj}_{q,r}\\
&=[x^{q-1}](1-xA^3)^{-\nu-1}
=[x^{q-1}]A^{\nu+1},
\end{aligned}
\end{equation}
where the last equality follows from $A=1+xA^4$.
Both the adjacent and disjoint cases are therefore captured by
\begin{equation}\label{eq:count-unified}
\begin{gathered}
X=1+xX^s,\qquad N_{q,r}=[x^{q-1}]\big(xX^{s-1}\big)^r,\\
N_q(\nu)=[x^{q-1}]X^{\nu+1}=\frac{\nu+1}{s(q-1)+\nu+1}\binom{s(q-1)+\nu+1}{q-1},
\end{gathered}
\end{equation}
with $s=2$ for adjacent and $s=4$ for disjoint parties. For the disjoint configuration \eqref{eq:separated-intervals} the free arcs are $\gamma_{12}$, $\gamma_{34}$ and $Q$, with no corners, which gives the four phases of Sec.~\ref{HRME disjoint}. Every web has $k\ge1$ legs on $Q$, and $N_{3,k}=[x^{2}](xA^3)^k$ gives $3$ webs with $k=1$ (phases I--III) and one with $k=2$ (phase IV).

\paragraph{Comparison.}
Table~\ref{tab:counts} collects the counts. For a fixed cyclic
arrangement of party and free arcs, the distinction between RT
and brane endpoints is encoded by their segment assignments.
If corners are distributed among different free arcs, the count
must be determined separately; the total number of corners alone
does not determine the count. For fixed $\nu$, the exponential growth factors are $4$ for adjacent parties and $256/27$ for disjoint parties.
All entries were confirmed by exhaustive enumeration over
non-crossing leaf partitions, triangulations of each block
and corner placements, for $q\le5$.

\begin{table}[t]
\centering\footnotesize\setlength{\tabcolsep}{4pt}
\begin{tabular}{@{}>{\raggedright\arraybackslash}p{6.1cm}p{2.7cm}p{2.9cm}cccc@{}}
\toprule
Configuration (connected wedge) & free arcs & count & $q{=}2$ & 3 & 4 & 5\\
\midrule
AdS/CFT, multi-entropy, pure state & none & $C_{q-2}$ & 1&1&2&5\\
AdS/BCFT, multi-entropy, pure state \cite{Basu:2026yir} & $Q$ & $C_{q-1}$ & 1&2&5&14\\
\midrule
AdS/CFT, $S_R^{(q)}$, adjacent & $\gamma$ & $C_{q-1}$ & 1&2&5&14\\
AdS/BCFT, $S_R^{(q)}$, adjacent, $A_1$ on the boundary & $\gamma\cup Q$ ($\nu{=}1$) & $C_q$ & 2&\textbf{5}&14&42\\
AdS/BCFT, $S_R^{(q)}$, adjacent, RT surface ending on $Q$ & $\gamma\cup Q\cup\gamma$ ($\nu{=}2$) & $[x^{q-1}]C^3$ & 3&9&28&90\\
\midrule
AdS/CFT, $S_R^{(q)}$, disjoint & $q\times\gamma$ & $[x^{q-1}]A$ & 1&4&22&140\\
AdS/BCFT, $S_R^{(q)}$, disjoint, as in Eq.~\eqref{eq:separated-intervals} & $(q{-}1)\times\gamma$, $Q$ & $[x^{q-1}]A$ & 1&\textbf{4}&22&140\\
AdS/BCFT, $S_R^{(q)}$, disjoint, $A_q$ finite & $\dots$, $\gamma\cup Q$ ($\nu{=}1$) & $[x^{q-1}]A^2$ & 2&9&52&340\\
AdS/BCFT, $S_R^{(q)}$, disjoint, outer RT surface ending on $Q$ & $\dots$, $\gamma\cup Q\cup\gamma$ ($\nu{=}2$) & $[x^{q-1}]A^3$ & 3&15&91&612\\
\bottomrule
\end{tabular}
\caption{Numbers of candidate web topologies. Bold entries are the vacuum configurations of Sec.~\ref{sec:zero}. For pure states $S_R^{(q)}=2S^{(q)}$ and the topologies coincide with those of the multi-entropy. In rows with $\nu>0$, all corners lie on the single composite free arc shown.}
\label{tab:counts}
\end{table}

\paragraph{TFD configuration.}
For the reflection-symmetric configuration \eqref{eq:TFD separated-intervals}, one copy of the connected entanglement wedge is a disk with cyclic boundary sequence
\begin{equation}\label{eq:count-tfd-boundary}
 A_L,\gamma_{12,L},B_L,\gamma_{34,L},C,\gamma_{34,R},B_R,\gamma_{12,R},A_R,Q.
\end{equation}
In this disk representation, $C_L$ and $C_R$ form a single boundary arc $C$ through spatial infinity, while the brane forms a single arc through the Einstein--Rosen bridge. The parties $A$ and $B$ now occupy two arcs each. A connected chamber may meet both arcs of the same party, or that party may occupy separate chambers; rule~2 is therefore a genuine restriction. If $F$ denotes the number of connected chambers, the five party arcs imply $3\le F\le5$. For a forest with $L$ leaves and $k$ components, $F=1+L-k$ and $L\ge2k$, hence $L\le2(F-1)\le8$. This gives a finite bound for enumerating non-crossing leaf partitions, their trivalent tree shapes and their chamber labels. Exhaustive enumeration gives $167$ planar topologies satisfying rule~1, of which $49$ also satisfy rule~2. The $167$ topologies split into $1$, $26$ and $140$ cases with $F=3,4,5$, respectively; imposing irreducibility leaves $1$, $14$ and $34$. 

Among the $49$ irreducible web topologies, exactly nine are invariant under left--right reflection, corresponding to the candidate configurations labelled I--IX in Fig.~\ref{fig:tfd-nine-webs}. Under the reflection-symmetric saddle assumption adopted in Sec.~\ref{Sec TFD RME}, the minimization is therefore restricted to these nine candidates.

\bibliographystyle{JHEP}
\begingroup\raggedright
\bibliography{reflected-multi-entropy}

@article{Ryu:2006bv,
  author = {S. Ryu and T. Takayanagi},
  title = {{Holographic derivation of entanglement entropy from AdS/CFT}},
  journal = {Phys. Rev. Lett.},
  volume = {96},
  year = {2006},
  pages = {181602},
  doi = {10.1103/PhysRevLett.96.181602},
  eprint = {hep-th/0603001},
  archivePrefix = {arXiv},
}

@article{Ryu:2006ef,
  author = {S. Ryu and T. Takayanagi},
  title = {{Aspects of Holographic Entanglement Entropy}},
  journal = {JHEP},
  volume = {08},
  year = {2006},
  pages = {045},
  doi = {10.1088/1126-6708/2006/08/045},
  eprint = {hep-th/0605073},
  archivePrefix = {arXiv},
}

@article{Hubeny:2007xt,
  author = {V. E. Hubeny and M. Rangamani and T. Takayanagi},
  title = {{A Covariant holographic entanglement entropy proposal}},
  journal = {JHEP},
  volume = {07},
  year = {2007},
  pages = {062},
  doi = {10.1088/1126-6708/2007/07/062},
  eprint = {0705.0016},
  archivePrefix = {arXiv},
}

@article{Lewkowycz:2013nqa,
  author = {A. Lewkowycz and J. Maldacena},
  title = {{Generalized gravitational entropy}},
  journal = {JHEP},
  volume = {08},
  year = {2013},
  pages = {090},
  doi = {10.1007/JHEP08(2013)090},
  eprint = {1304.4926},
  archivePrefix = {arXiv},
}

@article{Faulkner:2013ana,
  author = {T. Faulkner and A. Lewkowycz and J. Maldacena},
  title = {{Quantum corrections to holographic entanglement entropy}},
  journal = {JHEP},
  volume = {11},
  year = {2013},
  pages = {074},
  doi = {10.1007/JHEP11(2013)074},
  eprint = {1307.2892},
  archivePrefix = {arXiv},
}

@article{Engelhardt:2014gca,
  author = {N. Engelhardt and A. C. Wall},
  title = {{Quantum Extremal Surfaces: Holographic Entanglement Entropy beyond the Classical Regime}},
  journal = {JHEP},
  volume = {01},
  year = {2015},
  pages = {073},
  doi = {10.1007/JHEP01(2015)073},
  eprint = {1408.3203},
  archivePrefix = {arXiv},
}

@article{Dong:2016eik,
  author = {X. Dong and D. Harlow and A. C. Wall},
  title = {{Reconstruction of Bulk Operators within the Entanglement Wedge in Gauge-Gravity Duality}},
  journal = {Phys. Rev. Lett.},
  volume = {117},
  year = {2016},
  pages = {021601},
  doi = {10.1103/PhysRevLett.117.021601},
  eprint = {1601.05416},
  archivePrefix = {arXiv},
}

@article{Penington:2019npb,
  author = {G. Penington},
  title = {{Entanglement Wedge Reconstruction and the Information Paradox}},
  journal = {JHEP},
  volume = {09},
  year = {2020},
  pages = {002},
  doi = {10.1007/JHEP09(2020)002},
  eprint = {1905.08255},
  archivePrefix = {arXiv},
}

@article{Almheiri:2019psf,
  author = {A. Almheiri and N. Engelhardt and D. Marolf and H. Maxfield},
  title = {{The entropy of bulk quantum fields and the entanglement wedge of an evaporating black hole}},
  journal = {JHEP},
  volume = {12},
  year = {2019},
  pages = {063},
  doi = {10.1007/JHEP12(2019)063},
  eprint = {1905.08762},
  archivePrefix = {arXiv},
}

@article{Almheiri:2019hni,
  author = {A. Almheiri and R. Mahajan and J. Maldacena and Y. Zhao},
  title = {{The Page curve of Hawking radiation from semiclassical geometry}},
  journal = {JHEP},
  volume = {03},
  year = {2020},
  pages = {149},
  doi = {10.1007/JHEP03(2020)149},
  eprint = {1908.10996},
  archivePrefix = {arXiv},
}

@article{Balasubramanian:2014hda,
  author = {V. Balasubramanian and P. Hayden and A. Maloney and D. Marolf and S. F. Ross},
  title = {{Multiboundary Wormholes and Holographic Entanglement}},
  journal = {Class. Quant. Grav.},
  volume = {31},
  year = {2014},
  pages = {185015},
  doi = {10.1088/0264-9381/31/18/185015},
  eprint = {1406.2663},
  archivePrefix = {arXiv},
}

@article{Nezami:2016zni,
  author = {S. Nezami and M. Walter},
  title = {{Multipartite Entanglement in Stabilizer Tensor Networks}},
  journal = {Phys. Rev. Lett.},
  volume = {125},
  year = {2020},
  pages = {241602},
  doi = {10.1103/PhysRevLett.125.241602},
  eprint = {1608.02595},
  archivePrefix = {arXiv},
}

@article{Gadde:2022cqi,
  author = {A. Gadde and V. Krishna and T. Sharma},
  title = {{New multipartite entanglement measure and its holographic dual}},
  journal = {Phys. Rev. D},
  volume = {106},
  year = {2022},
  pages = {126001},
  doi = {10.1103/PhysRevD.106.126001},
  eprint = {2206.09723},
  archivePrefix = {arXiv},
}

@article{Gadde:2023zzj,
  author = {A. Gadde and V. Krishna and T. Sharma},
  title = {{Towards a classification of holographic multi-partite entanglement measures}},
  journal = {JHEP},
  volume = {08},
  year = {2023},
  pages = {202},
  doi = {10.1007/JHEP08(2023)202},
  eprint = {2304.06082},
  archivePrefix = {arXiv},
}

@article{Yuan:2024yfg,
  author = {M.-K. Yuan and M. Li and Y. Zhou},
  title = {{Reflected Multientropy and Its Holographic Dual}},
  journal = {Phys. Rev. Lett.},
  volume = {135},
  year = {2025},
  pages = {091604},
  doi = {10.1103/76vs-rxcs},
  eprint = {2410.08546},
  archivePrefix = {arXiv},
}

@article{Dutta:2019gen,
  author = {S. Dutta and T. Faulkner},
  title = {{A canonical purification for the entanglement wedge cross-section}},
  journal = {JHEP},
  volume = {03},
  year = {2021},
  pages = {178},
  doi = {10.1007/JHEP03(2021)178},
  eprint = {1905.00577},
  archivePrefix = {arXiv},
}

@article{Cardy:1984bb,
  author = {J. L. Cardy},
  title = {{Conformal Invariance and Surface Critical Behavior}},
  journal = {Nucl. Phys. B},
  volume = {240},
  year = {1984},
  pages = {514--532},
  doi = {10.1016/0550-3213(84)90241-4},
}

@article{Cardy:1991tv,
  author = {J. L. Cardy and D. C. Lewellen},
  title = {{Bulk and boundary operators in conformal field theory}},
  journal = {Phys. Lett. B},
  volume = {259},
  year = {1991},
  pages = {274--278},
  doi = {10.1016/0370-2693(91)90828-E},
}

@article{McAvity:1995zd,
  author = {D. M. McAvity and H. Osborn},
  title = {{Conformal field theories near a boundary in general dimensions}},
  journal = {Nucl. Phys. B},
  volume = {455},
  year = {1995},
  pages = {522--576},
  doi = {10.1016/0550-3213(95)00476-9},
  eprint = {cond-mat/9505127},
  archivePrefix = {arXiv},
}

@article{Affleck:1991tk,
  author = {I. Affleck and A. W. W. Ludwig},
  title = {{Universal noninteger 'ground state degeneracy' in critical quantum systems}},
  journal = {Phys. Rev. Lett.},
  volume = {67},
  year = {1991},
  pages = {161--164},
  doi = {10.1103/PhysRevLett.67.161},
}

@article{Cardy:2004hm,
  author = {J. L. Cardy},
  title = {{Boundary conformal field theory}},
  year = {2004},
  eprint = {hep-th/0411189},
  archivePrefix = {arXiv},
}

@article{Takayanagi:2011zk,
  author = {T. Takayanagi},
  title = {{Holographic Dual of BCFT}},
  journal = {Phys. Rev. Lett.},
  volume = {107},
  year = {2011},
  pages = {101602},
  doi = {10.1103/PhysRevLett.107.101602},
  eprint = {1105.5165},
  archivePrefix = {arXiv},
}

@article{Fujita:2011fp,
  author = {M. Fujita and T. Takayanagi and E. Tonni},
  title = {{Aspects of AdS/BCFT}},
  journal = {JHEP},
  volume = {11},
  year = {2011},
  pages = {043},
  doi = {10.1007/JHEP11(2011)043},
  eprint = {1108.5152},
  archivePrefix = {arXiv},
}

@article{Karch:2000ct,
  author = {A. Karch and L. Randall},
  title = {{Locally localized gravity}},
  journal = {JHEP},
  volume = {05},
  year = {2001},
  pages = {008},
  doi = {10.1088/1126-6708/2001/05/008},
  eprint = {hep-th/0011156},
  archivePrefix = {arXiv},
}

@article{Karch:2000gx,
  author = {A. Karch and L. Randall},
  title = {{Open and closed string interpretation of SUSY CFT's on branes with boundaries}},
  journal = {JHEP},
  volume = {06},
  year = {2001},
  pages = {063},
  doi = {10.1088/1126-6708/2001/06/063},
  eprint = {hep-th/0105132},
  archivePrefix = {arXiv},
}

@article{Azeyanagi:2007qj,
  author = {T. Azeyanagi and A. Karch and T. Takayanagi and E. G. Thompson},
  title = {{Holographic calculation of boundary entropy}},
  journal = {JHEP},
  volume = {03},
  year = {2008},
  pages = {054},
  doi = {10.1088/1126-6708/2008/03/054},
  eprint = {0712.1850},
  archivePrefix = {arXiv},
}

@article{Cooper:2018cmb,
  author = {S. Cooper and M. Rozali and B. Swingle and Van~Raamsdonk, M. and C. Waddell and D. Wakeham},
  title = {{Black hole microstate cosmology}},
  journal = {JHEP},
  volume = {07},
  year = {2019},
  pages = {065},
  doi = {10.1007/JHEP07(2019)065},
  eprint = {1810.10601},
  archivePrefix = {arXiv},
}

@article{Rozali:2019day,
  author = {M. Rozali and J. Sully and Van~Raamsdonk, M. and C. Waddell and D. Wakeham},
  title = {{Information radiation in BCFT models of black holes}},
  journal = {JHEP},
  volume = {05},
  year = {2020},
  pages = {004},
  doi = {10.1007/JHEP05(2020)004},
  eprint = {1910.12836},
  archivePrefix = {arXiv},
}

@article{Sully:2020pza,
  author = {J. Sully and Van~Raamsdonk, M. and D. Wakeham},
  title = {{BCFT entanglement entropy at large central charge and the black hole interior}},
  journal = {JHEP},
  volume = {03},
  year = {2021},
  pages = {167},
  doi = {10.1007/JHEP03(2021)167},
  eprint = {2004.13088},
  archivePrefix = {arXiv},
}

@article{Almheiri:2019yqk,
  author = {A. Almheiri and R. Mahajan and J. Maldacena},
  title = {{Islands outside the horizon}},
  year = {2019},
  eprint = {1910.11077},
  archivePrefix = {arXiv},
}

@article{Chen:2020uac,
  author = {H. Z. Chen and R. C. Myers and D. Neuenfeld and I. A. Reyes and J. Sandor},
  title = {{Quantum Extremal Islands Made Easy, Part I: Entanglement on the Brane}},
  journal = {JHEP},
  volume = {10},
  year = {2020},
  pages = {166},
  doi = {10.1007/JHEP10(2020)166},
  eprint = {2006.04851},
  archivePrefix = {arXiv},
}

@article{Geng:2020fxl,
  author = {H. Geng and A. Karch and C. Perez-Pardavila and S. Raju and L. Randall and M. Riojas and others},
  title = {{Information Transfer with a Gravitating Bath}},
  journal = {SciPost Phys.},
  volume = {10},
  year = {2021},
  pages = {103},
  doi = {10.21468/SciPostPhys.10.5.103},
  eprint = {2012.04671},
  archivePrefix = {arXiv},
}

@article{Deng:2020ent,
  author = {F. Deng and J. Chu and Y. Zhou},
  title = {{Defect extremal surface as the holographic counterpart of Island formula}},
  journal = {JHEP},
  volume = {03},
  year = {2021},
  pages = {008},
  doi = {10.1007/JHEP03(2021)008},
  eprint = {2012.07612},
  archivePrefix = {arXiv},
}

@article{Suzuki:2022xwv,
  author = {K. Suzuki and T. Takayanagi},
  title = {{BCFT and Islands in two dimensions}},
  journal = {JHEP},
  volume = {06},
  year = {2022},
  pages = {095},
  doi = {10.1007/JHEP06(2022)095},
  eprint = {2202.08462},
  archivePrefix = {arXiv},
}

@article{Kusuki:2022bic,
  author = {Y. Kusuki},
  title = {{Reflected entropy in boundary and interface conformal field theory}},
  journal = {Phys. Rev. D},
  volume = {106},
  year = {2022},
  pages = {066009},
  doi = {10.1103/PhysRevD.106.066009},
  eprint = {2206.04630},
  archivePrefix = {arXiv},
}

@article{Li:2020ceg,
  author = {T. Li and J. Chu and Y. Zhou},
  title = {{Reflected Entropy for an Evaporating Black Hole}},
  journal = {JHEP},
  volume = {11},
  year = {2020},
  pages = {155},
  doi = {10.1007/JHEP11(2020)155},
  eprint = {2006.10846},
  archivePrefix = {arXiv},
}

@article{Basu:2023jtf,
  author = {D. Basu and H. Chourasiya and V. Raj and G. Sengupta},
  title = {{Reflected entropy in a BCFT on a black hole background}},
  journal = {JHEP},
  volume = {05},
  year = {2024},
  pages = {054},
  doi = {10.1007/JHEP05(2024)054},
  eprint = {2311.17023},
  archivePrefix = {arXiv},
}

@article{Basu:2024xjq,
  author = {D. Basu and H. Chourasiya and A. Dey and V. Raj},
  title = {{Bridging boundaries: $ T\overline{T} $, double holography, and reflected entropy}},
  journal = {JHEP},
  volume = {06},
  year = {2025},
  pages = {169},
  doi = {10.1007/JHEP06(2025)169},
  eprint = {2411.12827},
  archivePrefix = {arXiv},
}

@article{Basu:2025sqk,
  author = {D. Basu and A. Chandra and H. Chourasiya},
  title = {{Reflected entropy and islands in a braneworld cosmology}},
  journal = {JHEP},
  volume = {02},
  year = {2026},
  pages = {032},
  doi = {10.1007/JHEP02(2026)032},
  eprint = {2503.17819},
  archivePrefix = {arXiv},
}

@article{Dey:2025dlj,
  author = {A. Dey and G. Sengupta},
  title = {{Holographic reflected entropy: islands and defect phases}},
  journal = {JHEP},
  volume = {12},
  year = {2025},
  pages = {086},
  doi = {10.1007/JHEP12(2025)086},
  eprint = {2509.06551},
  archivePrefix = {arXiv},
}

@article{Basu:2026emp,
  author = {D. Basu and H. Chourasiya},
  title = {{Reflected entropy and islands in JT gravity from partial dimensional reduction}},
  year = {2026},
  eprint = {2610.13900},
  archivePrefix = {arXiv},
}

@article{Basu:2026yir,
  author = {D. Basu and Q. Wen and M. Xu},
  title = {{Multipartite Entanglement Geometry in AdS/BCFT}},
  year = {2026},
  eprint = {2610.11921},
  archivePrefix = {arXiv},
}

@article{Anegawa:2026yee,
  author = {T. Anegawa and A. Miyata and S. Suzuki and K. Tamaoka},
  title = {{Growing Einstein-Rosen Bridge with Multi-partite Entanglement}},
  year = {2026},
  eprint = {2609.18225},
  archivePrefix = {arXiv},
}

@article{Anegawa:2026hjf,
  author = {T. Anegawa and N. Iizuka},
  title = {{A Bound on Wormhole Probing Time from Holographic Multi-Entropy}},
  year = {2026},
  eprint = {2611.19035},
  archivePrefix = {arXiv},
}

@article{Holzhey:1994we,
  author = {C. Holzhey and F. Larsen and F. Wilczek},
  title = {{Geometric and renormalized entropy in conformal field theory}},
  journal = {Nucl. Phys. B},
  volume = {424},
  year = {1994},
  pages = {443--467},
  doi = {10.1016/0550-3213(94)90402-2},
  eprint = {hep-th/9403108},
  archivePrefix = {arXiv},
}

@article{Calabrese:2004eu,
  author = {P. Calabrese and J. L. Cardy},
  title = {{Entanglement entropy and quantum field theory}},
  journal = {J. Stat. Mech.},
  volume = {0406},
  year = {2004},
  pages = {P06002},
  doi = {10.1088/1742-5468/2004/06/P06002},
  eprint = {hep-th/0405152},
  archivePrefix = {arXiv},
}

@article{Penington:2022dhr,
  author = {G. Penington and M. Walter and F. Witteveen},
  title = {{Fun with replicas: tripartitions in tensor networks and gravity}},
  journal = {JHEP},
  volume = {05},
  year = {2023},
  pages = {008},
  doi = {10.1007/JHEP05(2023)008},
  eprint = {2211.16045},
  archivePrefix = {arXiv},
}

@article{Gadde:2024taa,
  author = {A. Gadde and J. Harper and V. Krishna},
  title = {{Multi-invariants and bulk replica symmetry}},
  journal = {JHEP},
  volume = {06},
  year = {2025},
  pages = {116},
  doi = {10.1007/JHEP06(2025)116},
  eprint = {2411.00935},
  archivePrefix = {arXiv},
}

@article{Yuan:2025dgx,
  author = {M.-K. Yuan and M. Li and Y. Zhou},
  title = {{Multi-entropy from linking in Chern-Simons theory}},
  journal = {JHEP},
  volume = {09},
  year = {2026},
  pages = {010},
  doi = {10.1007/JHEP09(2026)010},
  eprint = {2510.18408},
  archivePrefix = {arXiv},
}

@article{Lunin:2000yv,
  author = {O. Lunin and S. D. Mathur},
  title = {{Correlation functions for M**N / S(N) orbifolds}},
  journal = {Commun. Math. Phys.},
  volume = {219},
  year = {2001},
  pages = {399--442},
  doi = {10.1007/s002200100431},
  eprint = {hep-th/0006196},
  archivePrefix = {arXiv},
}

@article{Cardy:2007mb,
  author = {J. L. Cardy and O. A. Castro-Alvaredo and B. Doyon},
  title = {{Form factors of branch-point twist fields in quantum integrable models and entanglement entropy}},
  journal = {J. Statist. Phys.},
  volume = {130},
  year = {2008},
  pages = {129--168},
  doi = {10.1007/s10955-007-9422-x},
  eprint = {0706.3384},
  archivePrefix = {arXiv},
}

@article{Harper:2024ker,
  author = {J. Harper and T. Takayanagi and T. Tsuda},
  title = {{Multi-entropy at low Renyi index in 2d CFTs}},
  journal = {SciPost Phys.},
  volume = {16},
  year = {2024},
  pages = {125},
  doi = {10.21468/SciPostPhys.16.5.125},
  eprint = {2401.04236},
  archivePrefix = {arXiv},
}

@article{Anegawa:2025prn,
  author = {T. Anegawa and S. Suzuki and K. Tamaoka},
  title = {{Black Holes as a Multipartite Entanglers: Multientropy in AdS3/CFT2}},
  journal = {PTEP},
  volume = {2026},
  year = {2026},
  pages = {043B03},
  doi = {10.1093/ptep/ptag047},
  eprint = {2512.21037},
  archivePrefix = {arXiv},
}

@article{Jeong:2019xdr,
  author = {H.-S. Jeong and K.-Y. Kim and M. Nishida},
  title = {{Reflected Entropy and Entanglement Wedge Cross Section with the First Order Correction}},
  journal = {JHEP},
  volume = {12},
  year = {2019},
  pages = {170},
  doi = {10.1007/JHEP12(2019)170},
  eprint = {1909.02806},
  archivePrefix = {arXiv},
}

@article{Czech:2012bh,
  author = {B. Czech and J. L. Karczmarek and F. Nogueira and Van~Raamsdonk, M.},
  title = {{The Gravity Dual of a Density Matrix}},
  journal = {Class. Quant. Grav.},
  volume = {29},
  year = {2012},
  pages = {155009},
  doi = {10.1088/0264-9381/29/15/155009},
  eprint = {1204.1330},
  archivePrefix = {arXiv},
}

@article{Wall:2012uf,
  author = {A. C. Wall},
  title = {{Maximin Surfaces, and the Strong Subadditivity of the Covariant Holographic Entanglement Entropy}},
  journal = {Class. Quant. Grav.},
  volume = {31},
  year = {2014},
  pages = {225007},
  doi = {10.1088/0264-9381/31/22/225007},
  eprint = {1211.3494},
  archivePrefix = {arXiv},
}

@article{Headrick:2014cta,
  author = {M. Headrick and V. E. Hubeny and A. Lawrence and M. Rangamani},
  title = {{Causality {\&} holographic entanglement entropy}},
  journal = {JHEP},
  volume = {12},
  year = {2014},
  pages = {162},
  doi = {10.1007/JHEP12(2014)162},
  eprint = {1408.6300},
  archivePrefix = {arXiv},
}

@article{Takayanagi:2017knl,
  author = {T. Takayanagi and K. Umemoto},
  title = {{Entanglement of purification through holographic duality}},
  journal = {Nature Phys.},
  volume = {14},
  year = {2018},
  pages = {573--577},
  doi = {10.1038/s41567-018-0075-2},
  eprint = {1708.09393},
  archivePrefix = {arXiv},
}

@article{Nguyen:2017yqw,
  author = {P. Nguyen and T. Devakul and M. G. Halbasch and M. P. Zaletel and B. Swingle},
  title = {{Entanglement of purification: from spin chains to holography}},
  journal = {JHEP},
  volume = {01},
  year = {2018},
  pages = {098},
  doi = {10.1007/JHEP01(2018)098},
  eprint = {1709.07424},
  archivePrefix = {arXiv},
}

@article{Cardy:1989ir,
  author = {J. L. Cardy},
  title = {{Boundary Conditions, Fusion Rules and the Verlinde Formula}},
  journal = {Nucl. Phys. B},
  volume = {324},
  year = {1989},
  pages = {581--596},
  doi = {10.1016/0550-3213(89)90521-X},
}

@article{Nozaki:2012qd,
  author = {M. Nozaki and T. Takayanagi and T. Ugajin},
  title = {{Central Charges for BCFTs and Holography}},
  journal = {JHEP},
  volume = {06},
  year = {2012},
  pages = {066},
  doi = {10.1007/JHEP06(2012)066},
  eprint = {1205.1573},
  archivePrefix = {arXiv},
}

@article{Miyaji:2014mca,
  author = {M. Miyaji and S. Ryu and T. Takayanagi and X. Wen},
  title = {{Boundary States as Holographic Duals of Trivial Spacetimes}},
  journal = {JHEP},
  volume = {05},
  year = {2015},
  pages = {152},
  doi = {10.1007/JHEP05(2015)152},
  eprint = {1412.6226},
  archivePrefix = {arXiv},
}

@article{Erdmenger:2014xya,
  author = {J. Erdmenger and M. Flory and M.-N. Newrzella},
  title = {{Bending branes for DCFT in two dimensions}},
  journal = {JHEP},
  volume = {01},
  year = {2015},
  pages = {058},
  doi = {10.1007/JHEP01(2015)058},
  eprint = {1410.7811},
  archivePrefix = {arXiv},
}

@article{Erdmenger:2015spo,
  author = {J. Erdmenger and M. Flory and C. Hoyos and M.-N. Newrzella and J. M. S. Wu},
  title = {{Entanglement Entropy in a Holographic Kondo Model}},
  journal = {Fortsch. Phys.},
  volume = {64},
  year = {2016},
  pages = {109--130},
  doi = {10.1002/prop.201500099},
  eprint = {1511.03666},
  archivePrefix = {arXiv},
}

@article{Kusuki:2022wns,
  author = {Y. Kusuki},
  title = {{Semiclassical gravity from averaged boundaries in two-dimensional boundary conformal field theories}},
  journal = {Phys. Rev. D},
  volume = {106},
  year = {2022},
  pages = {066020},
  doi = {10.1103/PhysRevD.106.066020},
  eprint = {2206.03035},
  archivePrefix = {arXiv},
}

@article{Kanda:2023zse,
  author = {H. Kanda and M. Sato and {Y.-k. Suzuki} and T. Takayanagi and Z. Wei},
  title = {{AdS/BCFT with brane-localized scalar field}},
  journal = {JHEP},
  volume = {03},
  year = {2023},
  pages = {105},
  doi = {10.1007/JHEP03(2023)105},
  eprint = {2302.03895},
  archivePrefix = {arXiv},
}

@article{Calabrese:2009qy,
  author = {P. Calabrese and J. Cardy},
  title = {{Entanglement entropy and conformal field theory}},
  journal = {J. Phys. A},
  volume = {42},
  year = {2009},
  pages = {504005},
  doi = {10.1088/1751-8113/42/50/504005},
  eprint = {0905.4013},
  archivePrefix = {arXiv},
}

@article{Brown:1986nw,
  author = {J. D. Brown and M. Henneaux},
  title = {{Central Charges in the Canonical Realization of Asymptotic Symmetries: An Example from Three-Dimensional Gravity}},
  journal = {Commun. Math. Phys.},
  volume = {104},
  year = {1986},
  pages = {207--226},
  doi = {10.1007/BF01211590},
}

@article{Hartman:2013qma,
  author = {T. Hartman and J. Maldacena},
  title = {{Time Evolution of Entanglement Entropy from Black Hole Interiors}},
  journal = {JHEP},
  volume = {05},
  year = {2013},
  pages = {014},
  doi = {10.1007/JHEP05(2013)014},
  eprint = {1303.1080},
  archivePrefix = {arXiv},
}

@article{Banados:1992wn,
  author = {M. Banados and C. Teitelboim and J. Zanelli},
  title = {{The Black hole in three-dimensional space-time}},
  journal = {Phys. Rev. Lett.},
  volume = {69},
  year = {1992},
  pages = {1849--1851},
  doi = {10.1103/PhysRevLett.69.1849},
  eprint = {hep-th/9204099},
  archivePrefix = {arXiv},
}

@article{Banados:1992gq,
  author = {M. Banados and M. Henneaux and C. Teitelboim and J. Zanelli},
  title = {{Geometry of the (2+1) black hole}},
  journal = {Phys. Rev. D},
  volume = {48},
  year = {1993},
  pages = {1506--1525},
  doi = {10.1103/PhysRevD.48.1506},
  eprint = {gr-qc/9302012},
  archivePrefix = {arXiv},
}

@article{Israel:1976ur,
  author = {W. Israel},
  title = {{Thermo field dynamics of black holes}},
  journal = {Phys. Lett. A},
  volume = {57},
  year = {1976},
  pages = {107--110},
  doi = {10.1016/0375-9601(76)90178-X},
}

@article{Maldacena:2001kr,
  author = {J. M. Maldacena},
  title = {{Eternal black holes in anti-de Sitter}},
  journal = {JHEP},
  volume = {04},
  year = {2003},
  pages = {021},
  doi = {10.1088/1126-6708/2003/04/021},
  eprint = {hep-th/0106112},
  archivePrefix = {arXiv},
}

@article{Iizuka:2026qqg,
  author = {N. Iizuka and A. Miyata},
  title = {{Where multipartite entanglement localizes: The junction law for genuine multientropy}},
  journal = {Phys. Rev. D},
  volume = {114},
  year = {2026},
  pages = {045021},
  doi = {10.1103/jwjk-6tdt},
  eprint = {2602.16331},
  archivePrefix = {arXiv},
}

@article{Zamolodchikov:1987avt,
  author = {A. B. Zamolodchikov},
  title = {{Conformal symmetry in two-dimensional space: Recursion representation of conformal block}},
  journal = {Theor. Math. Phys.},
  volume = {73},
  year = {1987},
  pages = {1088--1093},
  doi = {10.1007/BF01022967},
}

@article{Harlow:2011ny,
  author = {D. Harlow and J. Maltz and E. Witten},
  title = {{Analytic Continuation of Liouville Theory}},
  journal = {JHEP},
  volume = {12},
  year = {2011},
  pages = {071},
  doi = {10.1007/JHEP12(2011)071},
  eprint = {1108.4417},
  archivePrefix = {arXiv},
}

@article{Hartman:2013mia,
  author = {T. Hartman},
  title = {{Entanglement Entropy at Large Central Charge}},
  year = {2013},
  eprint = {1303.6955},
  archivePrefix = {arXiv},
}

@article{Faulkner:2013yia,
  author = {T. Faulkner},
  title = {{The Entanglement Renyi Entropies of Disjoint Intervals in AdS/CFT}},
  year = {2013},
  eprint = {1303.7221},
  archivePrefix = {arXiv},
}

@article{Fitzpatrick:2014vua,
  author = {A. L. Fitzpatrick and J. Kaplan and M. T. Walters},
  title = {{Universality of Long-Distance AdS Physics from the CFT Bootstrap}},
  journal = {JHEP},
  volume = {08},
  year = {2014},
  pages = {145},
  doi = {10.1007/JHEP08(2014)145},
  eprint = {1403.6829},
  archivePrefix = {arXiv},
}

@article{Hijano:2015qja,
  author = {E. Hijano and P. Kraus and E. Perlmutter and R. Snively},
  title = {{Semiclassical Virasoro blocks from AdS$_{3}$ gravity}},
  journal = {JHEP},
  volume = {12},
  year = {2015},
  pages = {077},
  doi = {10.1007/JHEP12(2015)077},
  eprint = {1508.04987},
  archivePrefix = {arXiv},
}

@article{Banerjee:2016qca,
  author = {P. Banerjee and S. Datta and R. Sinha},
  title = {{Higher-point conformal blocks and entanglement entropy in heavy states}},
  journal = {JHEP},
  volume = {05},
  year = {2016},
  pages = {127},
  doi = {10.1007/JHEP05(2016)127},
  eprint = {1601.06794},
  archivePrefix = {arXiv},
}

@article{Anous:2016kss,
  author = {T. Anous and T. Hartman and A. Rovai and J. Sonner},
  title = {{Black Hole Collapse in the 1/c Expansion}},
  journal = {JHEP},
  volume = {07},
  year = {2016},
  pages = {123},
  doi = {10.1007/JHEP07(2016)123},
  eprint = {1603.04856},
  archivePrefix = {arXiv},
}

@article{Belavin:1984vu,
  author = {A. A. Belavin and A. M. Polyakov and A. B. Zamolodchikov},
  title = {{Infinite Conformal Symmetry in Two-Dimensional Quantum Field Theory}},
  journal = {Nucl. Phys. B},
  volume = {241},
  year = {1984},
  pages = {333--380},
  doi = {10.1016/0550-3213(84)90052-X},
}

@article{Zamolodchikov:1984eqp,
  author = {A. B. Zamolodchikov},
  title = {{CONFORMAL SYMMETRY IN TWO-DIMENSIONS: AN EXPLICIT RECURRENCE FORMULA FOR THE CONFORMAL PARTIAL WAVE AMPLITUDE}},
  journal = {Commun. Math. Phys.},
  volume = {96},
  year = {1984},
  pages = {419--422},
  doi = {10.1007/BF01214585},
}

@article{Kulaxizi:2014nma,
  author = {M. Kulaxizi and A. Parnachev and G. Policastro},
  title = {{Conformal Blocks and Negativity at Large Central Charge}},
  journal = {JHEP},
  volume = {09},
  year = {2014},
  pages = {010},
  doi = {10.1007/JHEP09(2014)010},
  eprint = {1407.0324},
  archivePrefix = {arXiv},
}

@article{Iizuka:2025elr,
  author = {N. Iizuka and A. Miyata and M. Nishida},
  title = {{Multipartite Markov gaps and entanglement wedge multiway cuts}},
  journal = {JHEP},
  volume = {10},
  year = {2025},
  pages = {148},
  doi = {10.1007/JHEP10(2025)148},
  eprint = {2507.15262},
  archivePrefix = {arXiv},
}

@article{Iizuka:2024pzm,
  author = {N. Iizuka and S. Lin and M. Nishida},
  title = {{Black hole multi-entropy curves {\textemdash} secret entanglement between Hawking particles}},
  journal = {JHEP},
  volume = {03},
  year = {2025},
  pages = {037},
  doi = {10.1007/JHEP03(2025)037},
  eprint = {2412.07549},
  archivePrefix = {arXiv},
}

@article{Akers:2021pvd,
  author = {C. Akers and T. Faulkner and S. Lin and P. Rath},
  title = {{Reflected entropy in random tensor networks}},
  journal = {JHEP},
  volume = {05},
  year = {2022},
  pages = {162},
  doi = {10.1007/JHEP05(2022)162},
  eprint = {2112.09122},
  archivePrefix = {arXiv},
}

@article{Akers:2022max,
  author = {C. Akers and T. Faulkner and S. Lin and P. Rath},
  title = {{The Page curve for reflected entropy}},
  journal = {JHEP},
  volume = {06},
  year = {2022},
  pages = {089},
  doi = {10.1007/JHEP06(2022)089},
  eprint = {2201.11730},
  archivePrefix = {arXiv},
}

@article{Hu:2026bhg,
  author = {M. Hu and S. Lin and I. Nechita},
  title = {{Multi-entropy in random tensor networks}},
  journal = {JHEP},
  volume = {08},
  year = {2026},
  pages = {136},
  doi = {10.1007/JHEP08(2026)136},
  eprint = {2606.04470},
  archivePrefix = {arXiv},
}

@article{Akella:2026nbc,
  author = {S. Akella and A. Gadde},
  title = {{R{\'e}nyi multi-entropy of graph states and the $n\to1$ limit}},
  year = {2026},
  eprint = {2610.27080},
  archivePrefix = {arXiv},
}

@article{Dong:2016fnf,
  author = {X. Dong},
  title = {{The Gravity Dual of Renyi Entropy}},
  journal = {Nature Commun.},
  volume = {7},
  year = {2016},
  pages = {12472},
  doi = {10.1038/ncomms12472},
  eprint = {1601.06788},
  archivePrefix = {arXiv},
}

@article{Ahn:2024dpc,
  author = {B. Ahn and S.-E. Bak and K.-Y. Kim and M. Nishida},
  title = {{Renyi reflected entropy and entanglement wedge cross section with cosmic branes in AdS/BCFT}},
  journal = {Phys. Rev. D},
  volume = {111},
  year = {2025},
  pages = {126006},
  doi = {10.1103/PhysRevD.111.126006},
  eprint = {2408.14034},
  archivePrefix = {arXiv},
}

@article{Hayden:2016cfa,
  author = {P. Hayden and S. Nezami and X.-L. Qi and N. Thomas and M. Walter and Z. Yang},
  title = {{Holographic duality from random tensor networks}},
  journal = {JHEP},
  volume = {11},
  year = {2016},
  pages = {009},
  doi = {10.1007/JHEP11(2016)009},
  eprint = {1601.01694},
  archivePrefix = {arXiv},
}

@article{Akers:2024pgq,
  author = {C. Akers and T. Faulkner and S. Lin and P. Rath},
  title = {{Reflected entropy in random tensor networks. Part III. Triway cuts}},
  journal = {JHEP},
  volume = {12},
  year = {2024},
  pages = {209},
  doi = {10.1007/JHEP12(2024)209},
  eprint = {2409.17218},
  archivePrefix = {arXiv},
}

@article{Harper:2025uui,
  author = {J. Harper and A. Mollabashi and T. Takayanagi and K. Tasuki},
  title = {{Multientropy and the dihedral measures at quantum critical points}},
  journal = {Phys. Rev. Res.},
  volume = {7},
  year = {2025},
  pages = {043194},
  doi = {10.1103/67k4-vc74},
  eprint = {2506.10396},
  archivePrefix = {arXiv},
}

@article{Tasuki:2026hti,
  author = {K. Tasuki},
  title = {{R{\'e}nyi multi-entropy from Riemann surfaces}},
  year = {2026},
  eprint = {2611.34715},
  archivePrefix = {arXiv},
}

@article{Chandrasekaran:2020qtn,
  author = {V. Chandrasekaran and M. Miyaji and P. Rath},
  title = {{Including contributions from entanglement islands to the reflected entropy}},
  journal = {Phys. Rev. D},
  volume = {102},
  year = {2020},
  pages = {086009},
  doi = {10.1103/PhysRevD.102.086009},
  eprint = {2006.10754},
  archivePrefix = {arXiv},
}

@article{Li:2021dmf,
  author = {T. Li and M.-K. Yuan and Y. Zhou},
  title = {{Defect extremal surface for reflected entropy}},
  journal = {JHEP},
  volume = {01},
  year = {2022},
  pages = {018},
  doi = {10.1007/JHEP01(2022)018},
  eprint = {2108.08544},
  archivePrefix = {arXiv},
}

@article{Afrasiar:2022wzn,
  author = {M. Afrasiar and H. Chourasiya and V. Raj and G. Sengupta},
  title = {{Covariant holographic reflected entropy in AdS3/CFT2}},
  journal = {Phys. Lett. B},
  volume = {835},
  year = {2022},
  pages = {137590},
  doi = {10.1016/j.physletb.2022.137590},
  eprint = {2209.02654},
  archivePrefix = {arXiv},
}

@article{Wen:2022jxr,
  author = {Q. Wen and H. Zhong},
  title = {{Covariant entanglement wedge cross-section, balanced partial entanglement and gravitational anomalies}},
  journal = {SciPost Phys.},
  volume = {13},
  year = {2022},
  pages = {056},
  doi = {10.21468/SciPostPhys.13.3.056},
  eprint = {2205.10858},
  archivePrefix = {arXiv},
}

@article{Calabrese:2005in,
  author = {P. Calabrese and J. L. Cardy},
  title = {{Evolution of entanglement entropy in one-dimensional systems}},
  journal = {J. Stat. Mech.},
  volume = {0504},
  year = {2005},
  pages = {P04010},
  doi = {10.1088/1742-5468/2005/04/P04010},
  eprint = {cond-mat/0503393},
  archivePrefix = {arXiv},
}

@article{Kudler-Flam:2020url,
  author = {J. Kudler-Flam and Y. Kusuki and S. Ryu},
  title = {{Correlation measures and the entanglement wedge cross-section after quantum quenches in two-dimensional conformal field theories}},
  journal = {JHEP},
  volume = {04},
  year = {2020},
  pages = {074},
  doi = {10.1007/JHEP04(2020)074},
  eprint = {2001.05501},
  archivePrefix = {arXiv},
}

@article{Ju:2026lst,
  author = {X.-X. Ju and Y.-W. Sun and Y. Zhao and H.-R. Zhou},
  title = {{Holographic multipartite entanglement dynamics in AdS$_{3}$-Vaidya}},
  journal = {JHEP},
  volume = {10},
  year = {2026},
  pages = {135},
  doi = {10.1007/JHEP10(2026)135},
  eprint = {2608.09304},
  archivePrefix = {arXiv},
}

@article{Fujiki:2026qdt,
  author = {K. Fujiki and K. Tasuki},
  title = {{Saddle Incompatibility Generates Genuine Multientropy in Heavy Local Quenches}},
  year = {2026},
  eprint = {2606.12526},
  archivePrefix = {arXiv},
}

@article{Akal:2020twv,
  author = {I. Akal and Y. Kusuki and N. Shiba and T. Takayanagi and Z. Wei},
  title = {{Entanglement Entropy in a Holographic Moving Mirror and the Page Curve}},
  journal = {Phys. Rev. Lett.},
  volume = {126},
  year = {2021},
  pages = {061604},
  doi = {10.1103/PhysRevLett.126.061604},
  eprint = {2011.12005},
  archivePrefix = {arXiv},
}

@article{BasakKumar:2022stg,
  author = {Basak~Kumar, J. and D. Basu and V. Malvimat and H. Parihar and G. Sengupta},
  title = {{Reflected entropy and entanglement negativity for holographic moving mirrors}},
  journal = {JHEP},
  volume = {09},
  year = {2022},
  pages = {089},
  doi = {10.1007/JHEP09(2022)089},
  eprint = {2204.06015},
  archivePrefix = {arXiv},
}

@article{Basak:2023bnc,
  author = {J. K. Basak and D. Basu and V. Malvimat and H. Parihar and G. Sengupta},
  title = {{Holographic reflected entropy and islands in interface CFTs}},
  journal = {JHEP},
  volume = {05},
  year = {2024},
  pages = {143},
  doi = {10.1007/JHEP05(2024)143},
  eprint = {2312.12512},
  archivePrefix = {arXiv},
}

@article{Akal:2020wfl,
  author = {I. Akal and Y. Kusuki and T. Takayanagi and Z. Wei},
  title = {{Codimension two holography for wedges}},
  journal = {Phys. Rev. D},
  volume = {102},
  year = {2020},
  pages = {126007},
  doi = {10.1103/PhysRevD.102.126007},
  eprint = {2007.06800},
  archivePrefix = {arXiv},
}

@article{Castro:2014tta,
  author = {A. Castro and S. Detournay and N. Iqbal and E. Perlmutter},
  title = {{Holographic entanglement entropy and gravitational anomalies}},
  journal = {JHEP},
  volume = {07},
  year = {2014},
  pages = {114},
  doi = {10.1007/JHEP07(2014)114},
  eprint = {1405.2792},
  archivePrefix = {arXiv},
}

@article{Basu:2022nds,
  author = {D. Basu and H. Parihar and V. Raj and G. Sengupta},
  title = {{Entanglement negativity, reflected entropy, and anomalous gravitation}},
  journal = {Phys. Rev. D},
  volume = {105},
  year = {2022},
  pages = {086013},
  doi = {10.1103/PhysRevD.105.086013},
  eprint = {2202.00683},
  archivePrefix = {arXiv},
}

@article{Ammon:2013hba,
  author = {M. Ammon and A. Castro and N. Iqbal},
  title = {{Wilson Lines and Entanglement Entropy in Higher Spin Gravity}},
  journal = {JHEP},
  volume = {10},
  year = {2013},
  pages = {110},
  doi = {10.1007/JHEP10(2013)110},
  eprint = {1306.4338},
  archivePrefix = {arXiv},
}

@misc{BasuWenXu:ReflectedMultiEntropyIslands,
  author = {Basu, Debarshi and Wen, Qiang and Xu, Mingshuai},
  title = {{Islands and Defect Extremal Webs for Reflected Multi-Entropy}},
  howpublished = {In preparation},
  note = {In preparation},
}

@article{Geng:2021iyq,
    author = {Geng, Hao and L{\"u}st, Severin and Mishra, Rashmish K. and Wakeham, David},
    title = "{Holographic BCFTs and Communicating Black Holes}",
    eprint = "2104.07039",
    archivePrefix = "arXiv",
    primaryClass = "hep-th",
    doi = "10.1007/JHEP08(2021)003",
    journal = "JHEP",
    volume = "08",
    pages = "003",
    year = "2021"
}

@article{Geng:2022dua,
    author = "Geng, Hao and Randall, Lisa and Swanson, Erik",
    title = "{BCFT in a black hole background: an analytical holographic model}",
    eprint = "2209.02074",
    archivePrefix = "arXiv",
    primaryClass = "hep-th",
    doi = "10.1007/JHEP12(2022)056",
    journal = "JHEP",
    volume = "12",
    pages = "056",
    year = "2022"
}

@article{Geng:2024xpj,
    author = "Geng, Hao",
    title = "{Replica wormholes and entanglement islands in the Karch-Randall braneworld}",
    eprint = "2405.14872",
    archivePrefix = "arXiv",
    primaryClass = "hep-th",
    doi = "10.1007/JHEP01(2025)063",
    journal = "JHEP",
    volume = "01",
    pages = "063",
    year = "2025"
}

@article{Geng:2021PhaseStructure,
  author = {Geng, Hao and Karch, Andreas and Perez-Pardavila, Carlos and Raju, Suvrat and Randall, Lisa and Riojas, Marcos and Shashi, Sanjit},
  title = {{Entanglement phase structure of a holographic BCFT in a black hole background}},
  journal = {JHEP},
  volume = {05},
  year = {2022},
  pages = {153},
  doi = {10.1007/JHEP05(2022)153},
  eprint = {2112.09132},
  archivePrefix = {arXiv},
  primaryClass = {hep-th},
}

@article{Geng:2020qvw,
    author = "Geng, Hao and Karch, Andreas",
    title = "{Massive islands}",
    eprint = "2006.02438",
    archivePrefix = "arXiv",
    primaryClass = "hep-th",
    doi = "10.1007/JHEP09(2020)121",
    journal = "JHEP",
    volume = "09",
    pages = "121",
    year = "2020"
}

@article{Bao:2025plr,
    author = "Bao, Ning and Geng, Hao and Jiang, Yikun",
    title = "{Ryu-Takayanagi formula for multi-boundary black holes from 2D large-c CFT ensemble}",
    eprint = "2504.12388",
    archivePrefix = "arXiv",
    primaryClass = "hep-th",
    doi = "10.1007/JHEP10(2025)042",
    journal = "JHEP",
    volume = "10",
    pages = "042",
    year = "2025"
}

@article{Geng:2025efs,
    author = "Geng, Hao and Hung, Ling-Yan and Jiang, Yikun",
    title = "{It from ETH: multi-interval entanglement and replica wormholes from large-c BCFT ensemble}",
    eprint = "2505.20385",
    archivePrefix = "arXiv",
    primaryClass = "hep-th",
    doi = "10.1007/JHEP07(2026)262",
    journal = "JHEP",
    volume = "07",
    pages = "262",
    year = "2026"
}

@article{Geng:2025rov,
    author = "Geng, Hao",
    title = "{The mechanism behind the information encoding for islands}",
    eprint = "2502.08703",
    archivePrefix = "arXiv",
    primaryClass = "hep-th",
    doi = "10.1007/JHEP03(2026)037",
    journal = "JHEP",
    volume = "03",
    pages = "037",
    year = "2026"
}

@article{Geng:2022JT,
  author = {Geng, Hao and Karch, Andreas and Perez-Pardavila, Carlos and Raju, Suvrat and Randall, Lisa and Riojas, Marcos and Shashi, Sanjit},
  title = {{Jackiw-Teitelboim Gravity from the Karch-Randall Braneworld}},
  journal = {Phys. Rev. Lett.},
  volume = {129},
  pages = {231601},
  year = {2022},
  doi = {10.1103/PhysRevLett.129.231601},
  eprint = {2206.04695},
  archivePrefix = {arXiv},
  primaryClass = {hep-th},
}

@article{Geng:2022AdS2,
  author = {Geng, Hao},
  title = {{Aspects of AdS$_2$ quantum gravity and the Karch-Randall braneworld}},
  journal = {JHEP},
  volume = {09},
  pages = {024},
  year = {2022},
  doi = {10.1007/JHEP09(2022)024},
  eprint = {2206.11277},
  archivePrefix = {arXiv},
  primaryClass = {hep-th},
}

@article{Geng:2023Constraints,
  author = {Geng, Hao and Karch, Andreas and Perez-Pardavila, Carlos and Randall, Lisa and Riojas, Marcos and Shashi, Sanjit and Youssef, Merna},
  title = {{Constraining braneworlds with entanglement entropy}},
  journal = {SciPost Phys.},
  volume = {15},
  number = {5},
  pages = {199},
  year = {2023},
  doi = {10.21468/SciPostPhys.15.5.199},
  eprint = {2306.15672},
  archivePrefix = {arXiv},
  primaryClass = {hep-th},
}
\endgroup
\end{document}